\documentclass[final,12pt, onecolumn]{elsarticle}

\usepackage[utf8]{inputenc}
\usepackage[T1]{fontenc}
\usepackage{lmodern}
\usepackage{amsmath,amssymb}
\usepackage{graphicx}
\usepackage{longtable,booktabs,array,calc}
\usepackage{etoolbox}
\usepackage{newunicodechar}
\usepackage[hidelinks]{hyperref}
\usepackage[margin=2.5cm]{geometry}
\AtBeginEnvironment{longtable}{\footnotesize}
\providecommand{\tightlist}{\setlength{\itemsep}{0pt}\setlength{\parskip}{0pt}}

\newunicodechar{≤}{\ensuremath{\leq}}
\newunicodechar{≥}{\ensuremath{\geq}}
\newunicodechar{≈}{\ensuremath{\approx}}
\newunicodechar{≳}{\ensuremath{\gtrsim}}
\newunicodechar{∼}{\ensuremath{\sim}}
\newunicodechar{−}{\ensuremath{-}}
\newunicodechar{∈}{\ensuremath{\in}}
\newunicodechar{√}{\ensuremath{\surd}}
\newunicodechar{∂}{\ensuremath{\partial}}
\newunicodechar{∇}{\ensuremath{\nabla}}
\newunicodechar{→}{\ensuremath{\rightarrow}}
\newunicodechar{∝}{\ensuremath{\propto}}
\newunicodechar{⟨}{\ensuremath{\langle}}
\newunicodechar{⟩}{\ensuremath{\rangle}}
\newunicodechar{·}{\ensuremath{\cdot}}
\newunicodechar{′}{\ensuremath{^{\prime}}}
\newunicodechar{½}{\ensuremath{\tfrac{1}{2}}}
\newunicodechar{✔}{\ensuremath{\checkmark}}
\newunicodechar{ε}{\ensuremath{\varepsilon}}
\newunicodechar{ν}{\ensuremath{\nu}}
\newunicodechar{κ}{\ensuremath{\kappa}}
\newunicodechar{γ}{\ensuremath{\gamma}}
\newunicodechar{β}{\ensuremath{\beta}}
\newunicodechar{τ}{\ensuremath{\tau}}
\newunicodechar{Δ}{\ensuremath{\Delta}}
\newunicodechar{α}{\ensuremath{\alpha}}
\newunicodechar{φ}{\ensuremath{\varphi}}
\newunicodechar{σ}{\ensuremath{\sigma}}
\newunicodechar{π}{\ensuremath{\pi}}
\newunicodechar{η}{\ensuremath{\eta}}
\newunicodechar{µ}{\ensuremath{\mu}}
\newunicodechar{μ}{\ensuremath{\mu}}
\newunicodechar{…}{\ldots{}}
\newunicodechar{∆}{\ensuremath{\Delta}}
\newunicodechar{≲}{\ensuremath{\lesssim}}
\newunicodechar{±}{\ensuremath{\pm}}
\newunicodechar{°}{\ensuremath{^{\circ}}}
\newunicodechar{×}{\ensuremath{\times}}
\journal{Petroleum}
\begin{document}
\begin{frontmatter}
\title{AI-Based, Hybrid and Classical PDE Solvers for Porous-Media Flow in Petroleum Engineering: A Critical Systematic Review with Verified Case Studies}
\author[sp]{Yingchao Huang\corref{cor}}
\ead{huangyi@saskpolytech.ca}
\author[ur]{Mengyuan Peng}
\author[ua]{Shanshan Yao}
\author[ur]{Fanhua Zeng}
\cortext[cor]{Corresponding author.}
\affiliation[sp]{organization={Faculty of Digital Innovation, Arts \& Sciences, Saskatchewan Polytechnic},
  city={Regina}, state={SK}, postcode={S4S 5X1}, country={Canada}}
\affiliation[ua]{organization={Civil and Environmental Engineering, University of Alberta},
  city={Edmonton}, state={AB}, postcode={T6G 2H5}, country={Canada}}
\affiliation[ur]{organization={Energy Systems Engineering, Faculty of Engineering and Applied Science, University of Regina},
  city={Regina}, state={SK}, postcode={S4S 0A2}, country={Canada}}
\begin{abstract}
Machine-learning solvers for the partial differential equations of flow in porous media are spreading through
petroleum engineering and the adjacent subsurface-energy fields, and their reported speed-ups over classical
simulation inform which methods are adopted and where research effort goes. Whether these claims hold
depends on how the solvers were evaluated, and no review has measured that. This review asks when, and under what conditions, AI-based solvers help in these fields, and how that can be
judged. Following PRISMA 2020, we reviewed a random sample
of 394 studies published since 2019 and measured how their claims are evaluated: 56.3 \% compare with no classical
solver, 8.1 \% verify their reference solution, fewer than one speed-up claim in ten counts the training, and none
combines an efficient classical baseline with a comparison at equal accuracy or runtime. We then tested these
claims in 507 runs of ten methods on five cases with verified references: parabolic, hyperbolic and
coupled problems with one to three parameters in one or two dimensions. Standard physics-informed networks missed
every accuracy target, and adding the strong-form residual to a DeepONet, as configured here, degraded it in every family. A
classical reduced-order surrogate built from the same data was more accurate than the default-configured neural
operators in diffusion problems; the operators did
better only on a moving shock and broke even against the cheapest equally accurate classical solver after
5×10\(^{3}\)--9×10\(^{4}\) queries, and a grossly wrong reference reversed the ranking of the methods. Learned
solvers therefore pay off for many-query tasks beyond break-even and where classical surrogates fail, but not for
single forward solves. This is the first review to measure evaluation practice in this literature and to test its
claims on verified problems; its decision framework, reporting checklist and open benchmark suite give a common
basis for judging new solvers.
\end{abstract}
\end{frontmatter}
\hypertarget{introduction}{%
\section{Introduction}\label{introduction}}

The partial differential equations of flow in porous media underlie much of petroleum engineering: reservoir
simulation, well-test and rate-transient analysis, history matching, and the design of injection and production.
The same equations, coupled with transport, heat and deformation, govern CO\(_{2}\) storage, geothermal energy and
underground hydrogen storage. Classical methods for them are mature: analytical and semi-analytical solutions for
idealised problems, and grid-based simulators, whose error can be controlled by refinement, for the rest (Section~\ref{classical-solvers}).

Since 2019, machine-learning methods have been proposed as solvers and surrogates for these equations:
physics-informed neural networks \citep{raissi2019physics}, neural operators \citep{li2021fourier, lu2021learning} and many
data-driven surrogates of reservoir simulators. In our audit, the number of such papers grew about fivefold from
2019 to 2025 (Section~\ref{sec:overview}), and a third of them claim speed-ups over classical simulation, up to six orders of magnitude.
Such claims now inform decisions in practice: which method to use for history matching, well-control optimisation
or CO\(_{2}\)-plume forecasting, and where research funding goes. Whether they hold depends on how the methods were
evaluated: against which classical solver, at what accuracy, with which costs counted, and against which reference
solution.

In fluid mechanics, these claims have been examined. McGreivy and Hakim \citep{mcgreivy2024weak} found that machine-learning papers
on fluid-related PDEs often compare with weak baselines and report selectively, which makes the results look
better than they are. Grossmann et al. \citep{grossmann2024physics} compared physics-informed networks with the finite element method
and found the finite element method ahead in most of their comparisons.

For porous-media flow in petroleum engineering the evidence is scattered. Reviews of the field describe methods and applications \citep{samnioti2023applications, samnioti2023applicationsb, xie2023intelligent, xue2023artificial, latrach2024critical, davoodi2026review, samarkanov2026applications}, and one concludes that physics-informed surrogates are faster and more trustworthy than black-box models
\citep{davoodi2026physics}. Others point to weak validation: proxy models are rarely validated beyond the case they
were built for \citep{motaei2026advancements}; surrogates for CO\(_{2}\) storage rely on synthetic data, lack standard benchmarks and
are rarely tested out of distribution \citep{cruzazuara2026machine}; and evaluation practice in physics-informed
production forecasting is inconsistent \citep{rahaman2027hybrid}. Two systematic reviews code validation or evaluation
practice in adjacent fields: underground hydrogen storage \citep{aleassa2026physics} and carbon capture, utilisation and
storage \citep{balogun2027artificial}; both name baselines, verification against references and cost accounting as open
gaps, but neither measures them. None of these reviews measures, across the porous-media flow literature, how often a learned
solver is compared fairly with a classical one (against an efficient baseline, at equal accuracy or runtime, with
every cost counted and a verified reference), and none tests the claims on problems with verified solutions.

This review does both, and links them. It is organised around one question: \emph{when, and under what
conditions, do AI-based solvers of the porous-media flow equations help in petroleum engineering and the adjacent
subsurface-energy applications, and how should we tell?} CO\(_{2}\) storage, hydrogen storage and geothermal energy
are included because they share the governing equations of petroleum engineering and much of the method
development for them is published there (Section~\ref{eligibility-criteria}). To
answer it, we review the literature critically, by method and by problem class; we measure how its claims are evaluated; and
we test those claims on problems with verified solutions. To our knowledge, this is the first work to measure
evaluation practice across this literature and then test the resulting claims on verified problems.

The question has three parts. The five research questions of the review protocol, set before the search, make
them answerable from the literature (Section~\ref{research-questions}), and the review answers them with five
positions. Whether a learned solver helps
depends on what it is compared with and which costs are counted (P1, P2); the conditions under which it helps
depend on how the physics is built in and on the features of the solution (P3, P5); and how we should tell depends
on the references and the quantities against which it is scored (P4). The positions are argued from the review of
the literature (Sections~\ref{taxonomy}--\ref{effectiveness-and-efficiency-how-to-evaluate-a-solver}), stated here
so that they can be followed through the paper, and tested in
Section~\ref{case-study-a-verified-benchmark-across-pde-types}:

\begin{itemize}
\tightlist
\item
  \textbf{P1.} A speed-up claim is meaningless without an efficient classical baseline, a comparison at equal
  accuracy and full cost accounting.
\item
  \textbf{P2.} A learned surrogate should be judged against a classical surrogate built from the same data, and its
  advantage depends on the regime.
\item
  \textbf{P3.} Adding physics to a learned solver is not automatically beneficial: whether it helps depends on how
  it is built in, and each formulation needs its own test.
\item
  \textbf{P4.} Evaluation must rest on verified references and on the quantities engineers actually read, such as
  the pressure derivative, not on average errors against unverified simulators.
\item
  \textbf{P5.} Failures follow features of the solution (thin moving fronts, shocks, solution scales that
  span many decades, coupling) rather than the application, so findings should transfer by feature.
\end{itemize}

The review makes four contributions, each filling a gap left by the work above. First, it is a critical review of
AI-based and hybrid solvers for porous-media flow
(Sections~\ref{review-method}--\ref{pde-problems-in-porous-media-flow}). Where the existing reviews describe
methods and applications, this one is a PRISMA 2020 review of 394 studies, a random sample of the eligible
literature coded on 42 fields, and it assesses what the evidence supports for each method family and problem class.
Its taxonomy separates a hybrid branch, which builds physics structure into the learned model and has grown to
16 \% of the studies since 2025.

Second, it measures how the field evaluates its claims
(Section~\ref{effectiveness-and-efficiency-how-to-evaluate-a-solver}). The systematic reviews of hydrogen storage and
of carbon capture, utilisation and storage name baselines, verification and cost accounting as gaps but do not
measure them \citep{aleassa2026physics, balogun2027artificial}, and the measurement made for fluid mechanics
\citep{mcgreivy2024weak} has not been made for porous-media flow. Here the studies are measured against explicit
fair-comparison rules, with confidence intervals. This turns a widely voiced concern about weak baselines and
unverified references into a measured one, and shows where the evidence for learned solvers is weakest.

Third, it tests the claims of the literature on problems with verified solutions
(Section~\ref{case-study-a-verified-benchmark-across-pde-types}), which none of the reviews above does. The closest
test, of physics-informed networks against finite elements \citep{grossmann2024physics}, used standard benchmark PDEs
rather than porous-media problems. Here ten established methods are compared on five
cases from three problem families (parabolic with well and fracture singularities, hyperbolic with a shock, and
coupled poroelastic), each with a reference checked against independent solutions, in 507 runs on one machine.
The tests show how much of the claimed advantage survives an efficient baseline, a comparison at equal accuracy and
full cost accounting, and where learned solvers do pay off.

Fourth, it turns this evidence into guidance (Sections~\ref{synthesis-decision-guide-and-reporting-checklist}
and~\ref{sec:future}), for a field in which, for CO\(_{2}\) storage at least, standard benchmarks have been found to
be missing \citep{cruzazuara2026machine}: a decision framework for when learned solvers pay off and when they do not, an account of
why the evidence base looks as it does, a 13-item reporting checklist, five research directions, and an open
benchmark suite with verified references, so that new methods can be tested on the same footing as the classical
ones.

The paper follows this argument. Section~\ref{review-method} describes how the studies were found, sampled and
coded, because the shares reported later are only as good as the sample behind them, and gives an overview of the
included studies. A learned solver is useful only if it does better than the classical methods already available,
so Section~\ref{sec:background} sets out the problem classes, the tasks and the classical solvers that define this
bar. Sections~\ref{taxonomy} and~\ref{pde-problems-in-porous-media-flow} then review the learned solvers
critically, first by method family and then by problem class, since a method that works in one class can fail in
another. Both reviews find that the claims stand or fall with how the methods were evaluated, so
Section~\ref{effectiveness-and-efficiency-how-to-evaluate-a-solver} measures that evaluation against explicit
rules, and Section~\ref{case-study-a-verified-benchmark-across-pde-types} makes the comparisons that the literature
lacks, on problems with verified solutions. Section~\ref{synthesis-decision-guide-and-reporting-checklist} draws the
review and the tests together in a decision framework, Section~\ref{sec:future} sets out the research gaps that
remain, and Section~\ref{conclusions} concludes.

\hypertarget{review-method}{%
\section{Review Methodology}\label{review-method}}

The review follows PRISMA 2020 \citep{page2021prisma} and reports its searches as PRISMA-S asks
\citep{rethlefsen2021prisma}; both checklists are in Supplementary S8. The protocol (research questions,
eligibility criteria, search strings and coding scheme) was written on 12 October 2026, a month before the
searches were run, and was not registered; every later change is dated in the codebook's version log, and all
dated versions are released with the benchmark suite on acceptance (Data and Code Availability; Supplementary
S12). This section gives the design and the reasons for its main choices; the details are in Supplementary
S12--S17.

\hypertarget{research-questions}{%
\subsection{Research questions and eligibility}\label{research-questions}\label{eligibility-criteria}}

The five research questions of the protocol make the three parts of the central question
(Section~\ref{introduction}) answerable from the literature. \textbf{RQ1:} which AI-based and hybrid approaches have been used to solve or
approximate PDE-governed flow in porous media in petroleum engineering and the adjacent subsurface-energy fields,
for which problem classes, forward or inverse, and how has this changed since 2019? \textbf{RQ2:} how are they
evaluated (references and their verification, baselines, metrics, cost accounting, generalisation, uncertainty)? \textbf{RQ3:} where do they outperform classical methods under a fair comparison?
\textbf{RQ4:} what are the recurring failure modes in each problem class? \textbf{RQ5:} what should a fair
evaluation report? RQ1 describes the literature and sets up all five positions (Sections~\ref{sec:overview},
\ref{taxonomy} and~\ref{pde-problems-in-porous-media-flow}). RQ3 asks whether learned solvers help (P1, P2), which
the literature cannot answer and the case studies test (Sections~\ref{baselines-and-fair-comparison-rq2-rq3},
\ref{sec:same-data} and~\ref{case-study-a-verified-benchmark-across-pde-types}); RQ4 asks under what conditions
they fail (P3, P5; Sections~\ref{pde-problems-in-porous-media-flow}, \ref{sec:cs-p3} and~\ref{sec:cs-p5}); and RQ2
and RQ5 ask how we should tell (P4; Sections~\ref{effectiveness-and-efficiency-how-to-evaluate-a-solver}
and~\ref{reporting-checklist}).

A study was eligible if a machine-learning model was part of a method that solves, or stands in for the solution
of, a porous-media flow PDE at continuum (Darcy) scale, or the inverse problem for its parameters, in petroleum
engineering, CO\(_{2}\) storage, H\(_{2}\) storage or geothermal energy, published in English from 2019 as a
journal article, conference paper or preprint. The architecture did not matter: physics-informed networks, neural
operators, graph, convolutional and recurrent surrogates, hybrid solvers and regression surrogates fitted to
simulator runs (response surfaces, polynomial chaos, kriging) all qualify. What the criteria do require is a
governing equation in the loop (the model is trained on simulations of the PDE, constrained by it, or replaces a
step of a PDE solver) and a quantitative result for the learned model. This requirement is the main choice of the
review: it keeps the audit on solvers, whose claims can be checked against a classical method on the same
equations, and excludes models fitted to field data alone (production forecasting, log interpretation), which have
no such reference. Reviews were not audited but seeded the citation searching, and when a conference paper was
later published in a journal, the journal paper was kept. The full criteria, including the excluded physics and
fields, are in Supplementary Table S12.

\hypertarget{selection-process}{%
\subsection{Search, selection and sampling}\label{selection-process}\label{information-sources-and-search}}

Scopus and the Web of Science Core Collection (titles, abstracts and keywords), OnePetro (the SPE, URTeC, IPTC,
OTC and ARMA literature) and arXiv were searched on 13 November 2026. The strings pair specific method terms
(physics-informed networks, neural operators, DeepONet, theory-guided and physics-constrained networks) with a
domain block (reservoirs, porous media, well testing, multiphase flow, poroelasticity, history matching, storage
and geothermal energy). Broad deep-learning terms (graph, convolutional and recurrent networks, ``deep learning'')
also had to match a task block (surrogate and proxy models, PDEs, flow simulation), to keep out data-driven work
without a governing equation. The strings retrieved all 21 in-scope papers known beforehand. They do not name
conventional regression surrogates (networks described only as ``neural networks'', kriging, response surfaces,
polynomial chaos), which are eligible but entered mainly through citation searching; the population the audit
describes is therefore the literature reachable from these strings and one round of citation searching, and it may
under-represent conventional surrogates that neither use these terms nor are cited by or cite the included studies. The searches
identified 5871 records, 3177 after duplicate removal, and one round of backward and forward citation searching (Semantic Scholar
and OpenAlex, 20 November 2026), seeded with the included studies and the 55 reviews found, added 7552 more
(strings, counts and validation in Supplementary S5, S6, S13 and Table S13; citation searching in S15).

Records were screened on title and abstract and then on full text. The second author made a first pass on every
record, with a reason code and a justification, and the first author made every final decision. After
calibration on two pilot samples, agreement on a blind, stratified 10 \% sample of the database records (309 records) was 89.3 \% (Cohen's κ = 0.78), and the systematic errors found
in the disagreements were corrected across all records. For the citation-search records, the first author checked
every inclusion and a random 20 \% sample of the exclusions. After title and abstract screening, 1334 database
records and 787 citation-search records remained (Supplementary S14 and S15).

\begin{figure}[!tbp]
\centering
\includegraphics[width=\textwidth]{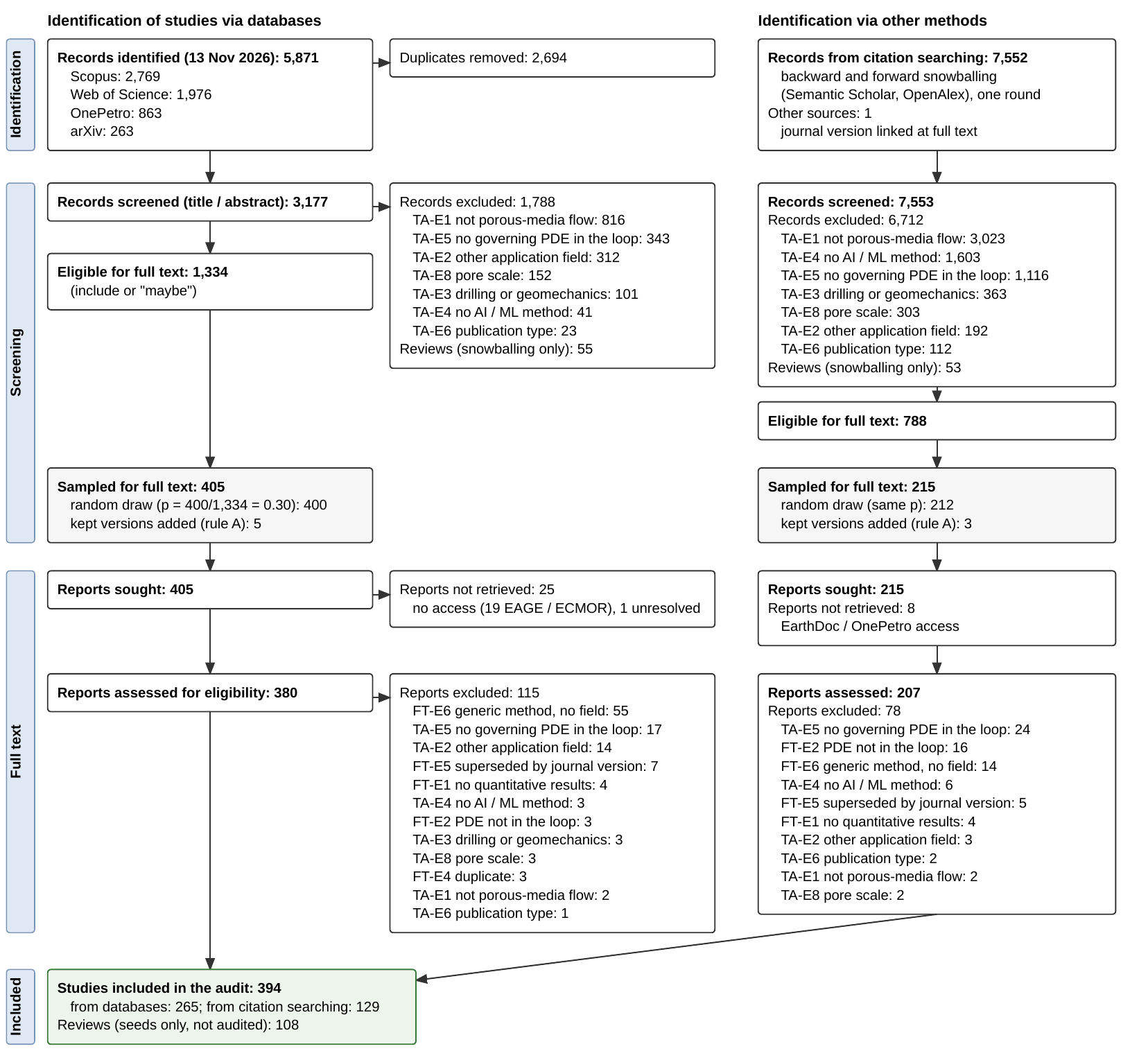}
\caption{PRISMA 2020 flow diagram. Left: database records; right: citation searching (one round of backward and forward snowballing) and one journal version found by linking versions. The full-text stage is a self-weighting random sample (p = 0.30) of the records eligible after title and abstract screening, plus the kept versions of sampled duplicates (rule A). Exclusion codes as in Table S7.}
\label{fig:1}
\end{figure}

Most of these records are behind paywalls, and coding all of them on 42 fields was beyond the means of the review.
Full-text screening and coding were therefore done on a stratified random sample in which every record had the
same probability of selection, 0.30. The 400 database records were drawn with proportional allocation over
publication year and document type; each citation-search record was drawn independently with the same
probability, which selected 212 of 787 (0.27; Supplementary S15); and 8 later versions of sampled records were
added. The two
alternatives would have biased the evidence: a narrower scope would have lost the comparison between problem
classes, and screening only the papers that were easy to obtain would have favoured preprints,
which report differently from journal and conference papers (Section~\ref{differences-between-groups}). Because the
sample is self-weighting and was drawn before any full text was sought, each audit share estimates the share in the
eligible literature directly. Of the 620 sampled records, 587 were retrieved and 394 studies were included, 265 from the databases and 129 from citation searching
(Figure~\ref{fig:1}). They were drawn from the 2122 records that passed title and abstract screening and, scaled
by the sampling fraction, stand for about 1350--1420 eligible studies (the upper value assumes that the records not
retrieved are eligible at the same rate as the others). The 33 records not retrieved are
conference papers, 24 of them from EAGE and ECMOR conferences to which the university library does not subscribe,
so these conferences are under-represented. The deviations from the protocol (Supplementary S17) follow from the
size of the literature, and none of them changed the scope.

\hypertarget{data-items-coding-and-statistics}{%
\subsection{Coding, quality assessment and statistics}\label{data-items-coding-and-statistics}}

Each included study was coded from its full text on 42 fields (Supplementary Table S9) covering the problem and
the method, the reference solution and its verification, the baselines and whether a classical one was an
efficient solver compared at equal accuracy or runtime \citep{mcgreivy2024weak}, the metrics, what a claimed
speed-up includes, generalisation, uncertainty and code availability. Risk-of-bias tools written for clinical
studies do not fit computational studies, so the evaluation fields serve as the quality assessment: they record
how far each study's claims can be checked, and they are the main outcome of the review
(Section~\ref{audit-findings}).

The first author checked every field of a random 20 \% of the coded studies in each batch (74 studies) and every
value this review quotes for a named study. Per audit field, 86.5--100 \% of the checked values were left unchanged. Because the checker saw the original
codes, these are verification rates, not measures of independent agreement, and for rare fields an error would
mostly be a missed positive; a field below 90 \% in a batch had its rule clarified, was recoded and was rechecked on a fresh sample,
so that 121 studies were checked in all (Supplementary S16). The 102 studies discussed by name were chosen by a
fixed rule, so that the examples are not hand-picked: the most-cited studies of each subclass, method group and
taxonomy leaf, the earliest study of each method in each problem class, and every study that shows one of the rare
practices of Section~\ref{audit-findings}. Audit shares are proportions of the 394 coded studies, with 95 \% Wilson
score confidence intervals and a finite-population correction for sampling 620 of the 2122 records that passed title and abstract screening
(f = 0.292); shares within subgroups are descriptive.

\hypertarget{overview-of-the-included-studies}{%
\subsection{Overview of the included studies}\label{sec:overview}}

\begin{figure}[!tbp]
\centering
\includegraphics[width=\textwidth]{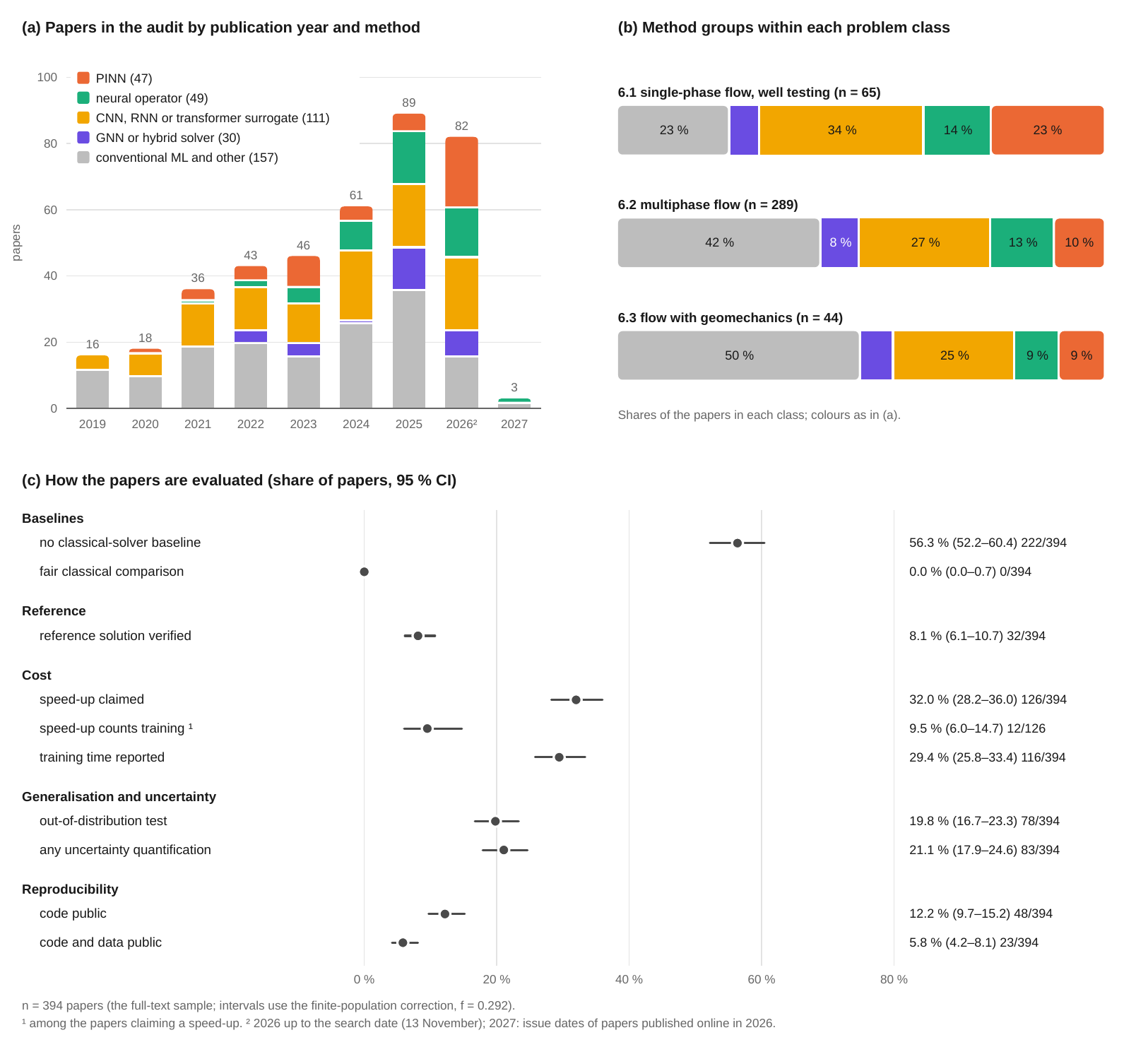}
\caption{The audited papers. (a) Papers per publication year by method group. (b) Method groups within each problem class. (c) The main shares of Table~\ref{tab:audit} with 95 \% confidence intervals. Neural operators: FNO, DeepONet, PINO and others. Conventional ML and other: feed-forward networks, kernel, tree-ensemble and polynomial regressors, reduced-order models with a learned component, generative models and reinforcement learning.}
\label{fig:3}
\end{figure}

The literature is young and has grown about fivefold: from 16 included studies published in 2019 to 89 in 2025,
and 82 in 2026 up to the search date (three more carry 2027 issue dates; Figure~\ref{fig:3}a). Conventional
machine-learning surrogates of simulators (feed-forward networks, kernel, tree-ensemble and polynomial regressors)
were the largest group in every year up to 2025; in 2026 the image and sequence surrogates (CNN, RNN and
transformer; 22 studies) and PINNs (21) outnumber them (16). Neural operators (FNO, DeepONet, PINO and others; 49
studies) appear from 2021 and make up 18 \% of the studies since 2025. Physics-informed networks (47 studies) are
concentrated in single-phase problems and in the Buckley--Leverett problem (Figure~\ref{fig:3}b), and their number
rose sharply in 2026.

By problem class (Table~\ref{tab:classes}), three quarters of the studies (289) address multiphase flow, 65
single-phase flow and well testing, and 44 flow coupled with geomechanics; a few belong to two classes. Most
(87 \%) build a surrogate for many queries; 12 \% solve one problem per training run, and 22 \% address an inverse
problem, alone or with the forward one. Petroleum engineering supplies most studies, followed by CO\(_{2}\) storage,
geothermal energy and hydrogen storage (Table~\ref{tab:classes}).

\hypertarget{background}{%
\section{Porous-Media Flow Problems and Classical Solvers}\label{sec:background}}

A learned solver is useful only if it does better than what petroleum engineers already have. This section sets
out the three things that decide what ``better'' means: the problem class, which fixes the features of the
solution (Section~\ref{sec:classes}); the task, which fixes what a solver is asked to deliver and which costs count
(Section~\ref{forward-and-inverse-problems}); and the classical solvers, which a learned solver has to beat
(Section~\ref{classical-solvers}).

\hypertarget{problem-classes}{%
\subsection{Problem classes}\label{sec:classes}}

The included studies fall into three problem classes (Table~\ref{tab:classes}), defined by the governing equations
rather than by the application. \emph{Single-phase flow and well testing} is governed by the diffusivity
equation, which is parabolic. \emph{Multiphase flow}, which covers two-phase, three-phase, compositional and
thermal displacement, including CO\(_{2}\) plumes, is a mixed system with a hyperbolic saturation part.
\emph{Flow coupled with geomechanics}, which covers fracture propagation with flow, poroelastic consolidation and
stress-sensitive flow, is a coupled elliptic--parabolic system.

We use this classification for three reasons. Each class corresponds to one type of PDE, and the type, more than
the application, decides what makes a problem hard for a learned solver, as the next paragraph shows. Each class
also underlies a core group of petroleum-engineering workflows: single-phase flow underlies well testing and
rate-transient analysis \citep{gringarten1973use, ozkan1991new}; multiphase flow underlies reservoir simulation,
waterflooding, enhanced oil recovery and CO\(_{2}\) injection \citep{peaceman1977fundamentals, aziz1979petroleum};
and flow coupled with geomechanics underlies hydraulic fracturing, compaction and stress-sensitive production.
Finally, the classes cover the literature: every included study falls into at least one of them, and a few into
two, in the shares of Table~\ref{tab:classes}. A classification by application (oil, gas, CO\(_{2}\), geothermal)
would instead split studies that solve the same equations and face the same difficulties.

The three classes differ in what makes them hard for a learned solver: the near-well singularity and the
log-time behaviour that well testing reads in the first, moving saturation fronts and shocks in the second, and the
coupling of an elliptic mechanical problem to a parabolic flow problem in the third. The literature of each class
is reviewed in Sections~\ref{single-phase-flow-and-well-testing}--\ref{flow-coupled-with-geomechanics}, and the case
families of Section~\ref{case-study-a-verified-benchmark-across-pde-types} take one of each (Section~\ref{design}).

\begin{longtable}{@{}
  >{\raggedright\arraybackslash}p{(\columnwidth - 6\tabcolsep) * \real{0.1667}}
  >{\raggedright\arraybackslash}p{(\columnwidth - 6\tabcolsep) * \real{0.2333}}
  >{\raggedright\arraybackslash}p{(\columnwidth - 6\tabcolsep) * \real{0.3000}}
  >{\raggedright\arraybackslash}p{(\columnwidth - 6\tabcolsep) * \real{0.3000}}@{}}
\caption{Problem classes in the audit. ``Other'' methods are mostly feed-forward networks, kernel, tree-ensemble and polynomial regressors, reduced-order models with a learned component, generative models and reinforcement-learning controllers.}\label{tab:classes}\tabularnewline
\toprule\noalign{}
\begin{minipage}[b]{\linewidth}\raggedright
\end{minipage} & \begin{minipage}[b]{\linewidth}\raggedright
single-phase flow, well testing
\end{minipage} & \begin{minipage}[b]{\linewidth}\raggedright
multiphase flow
\end{minipage} & \begin{minipage}[b]{\linewidth}\raggedright
flow with geomechanics
\end{minipage} \\
\midrule\noalign{}
\endfirsthead
\toprule\noalign{}
\begin{minipage}[b]{\linewidth}\raggedright
\end{minipage} & \begin{minipage}[b]{\linewidth}\raggedright
single-phase flow, well testing
\end{minipage} & \begin{minipage}[b]{\linewidth}\raggedright
multiphase flow
\end{minipage} & \begin{minipage}[b]{\linewidth}\raggedright
flow with geomechanics
\end{minipage} \\
\midrule\noalign{}
\endhead
\bottomrule\noalign{}
\endlastfoot
papers (\% of 394) & 65 (16.5 \%) & 289 (73.4 \%) & 44 (11.2 \%) \\
main subclasses & single-phase reservoir flow 41, well testing 15 & two-phase displacement 128, compositional 70, CO\(_{2}\) plume 70, thermal 30 & fracture propagation 25, poroelastic 10, stress-sensitive 4 \\
PDE type as coded & parabolic 44, elliptic (steady) 10, mixed 10 & mixed 262, hyperbolic 23 & coupled elliptic--parabolic 22, mixed 19 \\
fields & petroleum 49, geothermal 13 & petroleum 197, CO\(_{2}\) 108, geothermal 8, H\(_{2}\) 6 & petroleum 27, geothermal 10, CO\(_{2}\) 9 \\
most frequent methods & PINN 15, other 15, RNN 12, CNN 9 & other 121, CNN 37, RNN 31, PINN 29, FNO 22 & other 22, CNN 7, PINN 4 \\
inverse or both & 21 (32 \%) & 58 (20 \%) & 8 (18 \%) \\
physics in the loss or architecture & 43.1 \% & 20.4 \% & 20.5 \% \\
classical baseline & 32.3 \% & 46.4 \% & 43.2 \% \\
verified reference & 7.7 \% & 8.7 \% & 4.5 \% \\
out-of-distribution test & 30.8 \% & 18.7 \% & 13.6 \% \\
\end{longtable}

\hypertarget{forward-and-inverse-problems}{%
\subsection{Tasks: forward and inverse problems}\label{forward-and-inverse-problems}}

Which solver pays off depends less on the PDE than on the task: one forward solve, many forward solves, or an
inverse problem. The task fixes what a learned solver has to beat and which costs count.

A forward problem computes the solution for given parameters,
geometry and controls. When one solution is wanted, for example one simulation of a field-development plan, the
task is a \emph{single query}. A standard physics-informed network belongs here: it trains on the residual of one
problem, and a new parameter set needs a new training run. Its competitor is one classical solve, and its cost per
query includes the training. In the audit, 48 papers (12.2 \%) are single-query, 39 of them PINNs. When the same
model is solved for many parameter sets, as in type-curve libraries, sensitivity studies, optimisation of well
controls and uncertainty propagation, the task is \emph{many queries}. A surrogate pays here: its offline cost
(generating the training simulations and training the model) is spent once and spread over the queries, each of
which is then cheap. The surrogate wins once the number of queries passes the break-even point
(Section~\ref{fair-comparison}). Most audited papers (344, 87.3 \%) build such surrogates, almost all data-driven
(287 of the 288 data-driven papers). The distinction matters for what is counted: speed-ups are mostly quoted per query, with the offline cost left out
(Section~\ref{speed-ups-and-cost-accounting}), and PINNs, which need a new training run for each problem, are rarely
timed against a classical solve (Section~\ref{baselines-and-fair-comparison-rq2-rq3}).

An inverse problem estimates parameters (permeability, fracture properties, boundary and
well parameters) from observations, as in well-test interpretation and history matching. It is ill-posed: several
parameter sets can fit the data, so the result should come with its uncertainty. A learned model can enter in
three ways, which differ in how often the forward problem is solved. As a \emph{surrogate inside a classical
inversion}, it replaces the forward model inside a gradient-based, ensemble or Markov chain Monte Carlo inversion
\citep{oliver2008inverse, emerick2013ensemble}, which makes the inversion a many-query task. As a \emph{direct
inverse map}, a network maps observations to parameters, trained on simulated pairs. As a \emph{physics-informed
fit}, the unknown parameters are trained together with the network, on the PDE residual and the observations,
which makes the inversion one training run. The inverse studies are reviewed across the problem classes in
Section~\ref{inverse-problems}.

\hypertarget{classical-solvers}{%
\subsection{Classical solvers}\label{classical-solvers}}

Classical solvers belong in a review of learned solvers for three reasons. They are the baseline: a learned solver
helps only if it does better than the cheapest classical method adequate for the task. They supply the reference
solutions against which learned solvers are scored, so whether a comparison means anything depends on how those
references were verified. And they are the building blocks of the hybrid branch (Section~\ref{hybrid-solvers}),
which keeps parts of a classical solver. This subsection sets out the four families of classical methods and what
each costs, which fixes the bar used in the rest of the paper.

\emph{Analytical solutions} exist for idealised geometry and properties: the line-source solution of the
diffusivity equation, the Buckley--Leverett solution of one-dimensional displacement \citep{buckley1942mechanism}
and Terzaghi's consolidation solution \citep{terzaghi1923berechnung}. They serve as references for verification.

\emph{Semi-analytical methods} solve linear or linearised problems in transform space, with numerical inversion of
the Laplace transform \citep{stehfest1970algorithm}, source and Green's functions \citep{gringarten1973use, ozkan1991new}
or boundary elements. They are the basis of well-test and rate-transient type curves: one curve costs little
(18 ms after a 7.6 s setup in our Case 1, a multi-fractured horizontal well; Section~\ref{c7-the-many-query-task-a-type-curve-library}), and wells and fractures are represented
exactly. They are limited to homogeneous or piecewise homogeneous media.

\emph{Numerical methods} discretise the PDE on a grid: finite volumes and finite differences in reservoir
simulators \citep{peaceman1977fundamentals, aziz1979petroleum, lie2019introduction}, finite elements mostly in
geomechanics and coupled problems. Their error can be controlled by grid and time-step refinement, which is how a
reference solution is verified (Section~\ref{a-verified-reference}).

\emph{Reduced-order models} project the equations onto a basis of simulation snapshots (proper orthogonal
decomposition, POD; \citep{cardoso2009development}) or interpolate the snapshot coefficients over the input
parameters. The boundary between such models and machine-learning regressors is a convention, which is why
regression surrogates fitted to simulator runs count as machine learning in the audit
(Section~\ref{eligibility-criteria}). In the benchmark
(Section~\ref{case-study-a-verified-benchmark-across-pde-types}), POD with radial-basis-function interpolation stands
for the classical surrogate, against which the neural operators are compared on the same data.

Together, the problem class, the task and the classical toolbox set
the bar. For one forward solve of a diffusion problem around a well, the competitor is a semi-analytical solution
that represents the well exactly and, in our Case 1, produced a library of 1000 type curves in 26 s
(Section~\ref{c7-the-many-query-task-a-type-curve-library}). For many queries of the same model, it is a
reduced-order model built from the same simulations as the learned surrogate. For a displacement with moving
fronts at field scale, it is a grid simulator whose error can be driven down by refinement. Which of these a learned
solver must beat, and at what accuracy, is decided by the task and by the features of the solution
(singularities, fronts and shocks, solution scales that span many decades, coupling), not by the application named
in a paper's title. Two of the positions this review develops follow from this: a learned surrogate has to be
judged against a classical surrogate built from the same data (P2), and its failures follow the features of the
solution rather than the application (P5).

\hypertarget{taxonomy}{%
\section{AI-Based and Hybrid Solvers: A Critical Review}\label{taxonomy}}

\begin{figure}[!tbp]
\centering
\includegraphics[width=\textwidth]{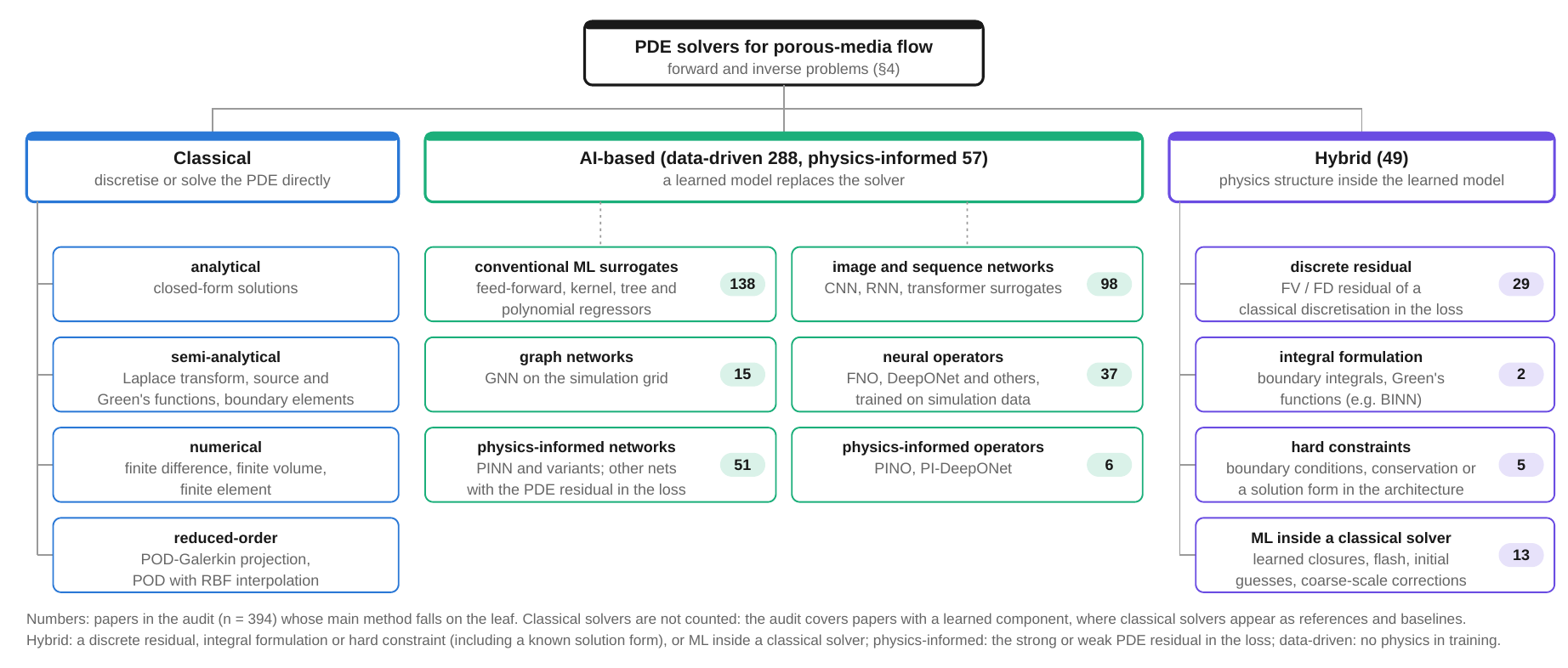}
\caption{Taxonomy of PDE solvers for porous-media flow. Numbers are audited papers per leaf. Classical solvers are not counted: the audit covers papers with a learned component, where classical solvers appear as references and baselines (Section~\ref{baselines-and-fair-comparison-rq2-rq3}, Section~\ref{references-and-their-verification}). A paper is hybrid if its main method is a hybrid solver or if physics enters through a discrete (finite-volume or finite-difference) residual, an integral formulation or a hard constraint; physics-informed if the strong or weak residual of the PDE is in the loss; and data-driven otherwise. Colours as in Section~\ref{case-study-a-verified-benchmark-across-pde-types}: classical blue, AI-based green, hybrid violet.}
\label{fig:2}
\end{figure}

This section reviews the learned solvers against the classical ones of Section~\ref{classical-solvers}: first
what they are and how often each is used (Sections~\ref{ai-based-solvers}--\ref{hybrid-solvers}), then what the
mix of methods means for how far their claims can be trusted (Section~\ref{sec:methods-assessment}).
Figure~\ref{fig:2} sorts PDE solvers by where the PDE enters the solution. Classical solvers discretise or solve
the PDE directly. AI-based solvers replace the solve by a learned model, and the PDE enters only through the
training data or as a residual in the loss. Hybrid solvers sit between the two: they build physics structure into
the learned model (a classical discretisation, an integral formulation or a hard constraint), or put a learned
model inside a classical solver. The usual split into classical and AI methods misses this third branch, which is
small but growing. Of the 394
audited papers, 288 (73.1 \%) use data-driven models, 57 (14.5 \%) physics-informed networks and 49 (12.4 \%) hybrids.
Each paper is placed by its main method; the rules for mixed cases are in the caption of Figure~\ref{fig:2}.

\hypertarget{ai-based-solvers}{%
\subsection{Data-driven surrogates and neural operators}\label{ai-based-solvers}}

In the solvers of this subsection the PDE enters only through the training data. A model learns the map from
inputs (parameters, permeability fields, well controls) to outputs (pressures, rates, saturation fields) from
simulator runs and never sees the equations. This is the largest group of the audit (288 papers;
Figure~\ref{fig:2}), and its four leaves differ mainly in the form of the data they take: scalars and curves,
fields on a grid, fields on an unstructured grid, and functions.

\emph{Data-driven surrogates} in the narrow sense make up the first three leaves. Conventional machine learning
(feed-forward networks, kernel, tree-ensemble and polynomial regressors) maps a few scalar inputs to scalar or
curve outputs and is the largest leaf (138 papers): examples are networks predicting CO\(_{2}\) trapping
\citep{song2020application}, smart proxies for history matching \citep{shahkarami2020applications},
radial-basis-function surrogates inside evolutionary well-control optimisation \citep{chen2019global} and
non-intrusive reduced-basis surrogates \citep{degen2023perspectives}. When the inputs and outputs are fields on a
grid or long time series, convolutional networks, recurrent networks and transformers take over (98 papers), such
as residual U-Nets for CO\(_{2}\) saturation \citep{wen2021predictor}, recurrent residual U-Nets for
three-dimensional waterflooding \citep{tang2021deepb} and sequence-to-sequence LSTMs for well responses
\citep{navratil2019accelerating}. Graph networks carry the same idea to unstructured simulation grids (15 papers;
\citep{pfaff2021learning}), for example on the grid of a field model \citep{maucec2022geodin} and for CO\(_{2}\)
plumes \citep{tariq2025u}.

\emph{Neural operators} are the newest form of the same idea. They learn maps between function spaces rather than
between fixed vectors, as in the Fourier neural operator (FNO; \citep{li2021fourier}), its U-Net variant for
CO\(_{2}\) plumes \citep{wen2022u} and DeepONet \citep{lu2021learning}. Thirty-seven papers train them on
simulation data alone, most of them for CO\(_{2}\) storage: FNO surrogates of plume migration
\citep{yan2022robust}, a nested FNO over local-grid-refinement levels \citep{wen2023real}, a model-parallel FNO
for large three-dimensional models \citep{grady2022large} and multiple-input operators \citep{jiang2024fourier}.
Trained this way, an operator is a data-driven surrogate with a different architecture, which is why it is
reviewed here and counted with them; an operator trained with the PDE residual in its loss belongs to the next
subsection. The concentration of operators in CO\(_{2}\) storage fits what they offer, fast prediction of whole
fields, where the outputs are plume fields over large three-dimensional models; it also means that most of the
evidence for operators comes from one application.

What the four leaves share matters more than how they differ. Each is a regression from simulator inputs to
outputs, so it can be no more accurate than the simulator that trained it and can be trusted only within the range
of its training inputs, and each competes with a classical surrogate built from the same runs
(Section~\ref{classical-solvers}). The solvers of the next subsection loosen the first of these limits by putting
the PDE itself into the training.

\hypertarget{physics-informed-networks-and-operators}{%
\subsection{Physics-informed networks and operators}\label{sec:pinn-family}}

In the solvers of this subsection the PDE enters the training as a residual in the loss.
\emph{Physics-informed networks} put the residual of the PDE at collocation points into the loss
\citep{raissi2019physics}, with variants for domain decomposition \citep{jagtap2020extended} and loss weighting
\citep{wang2021understanding}. In porous media the Buckley--Leverett problem has been their main test
\citep{fuks2020limitations, fraces2021physics, coutinho2023physics}, a telling choice: the problem has an
analytical solution, which makes the reference easy to verify, and a shock, at which the standard PINN fails
without added diffusion \citep{fuks2020limitations}. Theory-guided networks combine the residual with simulation or
observation data \citep{wang2020deep}, also in a weak form \citep{xu2021weak}. The leaf has 51 papers: 41 PINNs and
10 other networks with a residual loss.

Moving the PDE into the loss changes what the solver costs. A data-driven surrogate needs the training
simulations, whose cost is part of its offline cost
(Section~\ref{effectiveness-and-efficiency-how-to-evaluate-a-solver}). A physics-informed network needs no
simulations but, in its standard form, solves one problem per training run, so its competitor is a single
classical solve (Section~\ref{forward-and-inverse-problems}). \emph{Physics-informed operators} were proposed to
combine the two: they add the residual to an operator's training (PINO \citep{li2024physics}; physics-informed
DeepONet \citep{wang2021learning}; 6 papers), so that one trained model serves many inputs, for example over
Buckley--Leverett flux functions \citep{diab2024learning} and for shale-gas production \citep{chen2025deeponet}.
When they are also trained on data, as in our case studies, they raise the question that P3 asks: whether the
residual adds to what the data already provide.

\hypertarget{hybrid-solvers}{%
\subsection{Hybrid solvers}\label{hybrid-solvers}}

Hybrid solvers go one step further along the axis of Figure~\ref{fig:2}: they keep part of a classical solver,
not only its equation. They take four forms, which differ in how much of the classical solver they keep, from its
discretisation alone to the whole solver with one learned part. The largest group trains on a \emph{discrete
residual} (29 papers): the loss is the residual of a finite-volume or finite-difference discretisation, with its
upwinding, well model and conservative fluxes, instead of the residual of the continuous PDE computed by automatic
differentiation. Six of these papers call their method a PINN. Examples are a convolutional network trained on the finite-volume residual of single-phase flow \citep{zhang2022physics}, an attention
  network for Buckley--Leverett displacement \citep{rodrigueztorrado2022physics}, physics-informed Fourier operators with
  a finite-volume residual \citep{etienam2024novel, yan2025finite} and a graph network with a discrete flow residual on
PEBI grids \citep{chen2025physics}.

Two smaller groups keep the analytical structure of the problem rather than its discretisation. In an
\emph{integral formulation} (2 papers) the network represents boundary or source densities, and the solution
follows from boundary integrals with the fundamental solution, so that the singularity at a well is represented
exactly, as in boundary-integral networks (BINN; \citep{liu2025boundary, rao2025boundary})\footnote{The two BINN
papers are the authors' own work. They are not part of the benchmark
(Section~\ref{case-study-a-verified-benchmark-across-pde-types}), and they were coded and checked by the same rules
as every other paper.}. \emph{Hard constraints} (5 papers) build boundary
conditions, conservation or a known solution form into the architecture, for example a differentiable analytical
flow model for reservoir pressure management \citep{harp2021feasibility} and a network that predicts the
parameters of a decline function of the produced temperature \citep{yan2024physics}.

The last group reverses the roles and puts \emph{machine learning inside a classical solver} (13 papers): a
learned model replaces one module of the simulator (phase-stability and flash calculations, the geomechanics
module, upscaled coarse-scale operators, the pressure update of a sequential scheme, slowly varying grid blocks),
speeds up its solvers (initial guesses for the Newton iteration, learned linear solvers), or corrects a coarse
model (model-error correction, downscaling). Examples are learned phase-stability and flash
calculations in compositional simulators \citep{ghorayeb2022integration, sun2023physical, jing2026efficient}, a learned
replacement of the mechanical module of a coupled simulator \citep{wang2022deep}, a learned initial guess for the
Newton iteration \citep{trifonov2025hybrid} and networks that solve the discretised linear or nonlinear equations
\citep{adrianto2025hybrid, adrianto2025backpropagation}. Outside porous media this branch includes
solver-in-the-loop training \citep{um2020solver} and learned corrections in fluid dynamics \citep{kochkov2021machine}.

The hybrid branch grew from 1 paper in 2020 to 28 of the 174 papers since 2025 (16.1 \%, against 9.5 \% before).
Hybrids keep some properties of the classical solver they build on, such as conservation, upwinding or the exact
treatment of wells. Whether they also keep its error control has to be shown by the evaluation of Section~\ref{effectiveness-and-efficiency-how-to-evaluate-a-solver}.

\hypertarget{methods-assessment}{%
\subsection{What the evidence supports for each method family}\label{sec:methods-assessment}}

The counts above show which methods are used; this subsection asks what the way they are used allows the reader
to conclude, family by family, and which of the positions P1--P3 each finding bears on.

The mix of methods is shifting. Three quarters of the studies use data-driven surrogates, but physics-informed
networks, neural operators and hybrids have grown fastest since 2025 (Section~\ref{sec:overview}), and the share of
studies with physics in the loss or the architecture rose from 12.9 \% in 2019--2021 to 38.8 \% in 2026--2027
(Section~\ref{differences-between-groups}). The field is moving from learning a simulator's output towards building
physics into the learned model. Whether this move makes the solvers better cannot be read from the literature,
because each family is compared with a different competitor, and rarely with the one that matters for its task.

Physics-informed networks are used where classical solvers are strongest. A standard PINN solves one
problem per training run, so its competitor is one classical solve (Section~\ref{forward-and-inverse-problems}).
39 of the 48 single-query studies are PINNs, and PINNs concentrate in single-phase flow and the Buckley--Leverett
problem, where analytical or semi-analytical solutions often exist (Section~\ref{classical-solvers}). Yet only 5 of
the 47 PINN studies compare with a classical solver at all
(Section~\ref{baselines-and-fair-comparison-rq2-rq3}). In our view, a PINN proposed for a forward problem that a
semi-analytical method can solve has to show that it is cheaper at equal accuracy; if it is not, its value lies
elsewhere (in inverse problems, or in geometries and properties that the semi-analytical methods cannot handle),
and the study should say so. The case studies test the forward claim directly
(Section~\ref{c1-pinns-are-mesh-free-and-efficient-solvers-solvers-at-equal-accuracy}; P1).

Data-driven surrogates are compared with the wrong baseline. Almost all data-driven studies (287 of 288)
build surrogates for many queries, the setting in which a learned model is most likely to pay. Their natural
competitor is a classical surrogate built from the same simulations, since the line between a reduced-order model
and a machine-learning regressor is a convention (Section~\ref{classical-solvers}). No audited study makes that
comparison. Neural operators are usually timed against the full simulator (32 of 49 have a classical baseline, and
29 claim a speed-up), which shows how much faster the network is than the simulator, not whether it does better
than a classical method could with the same data (P2).

What separates the physics-informed and hybrid families is how they use the PDE, not whether they use it. A strong-form residual computed by automatic differentiation, as in a standard PINN
or PINO, keeps none of the structure of a classical discretisation; a discrete residual keeps upwinding,
conservative fluxes and the well model, and an integral formulation represents the well singularity exactly. The
labels blur this difference: six studies that train on a discrete residual call their method a PINN. Since the
strong-form residual degraded the DeepONet it was added to in every family of our benchmark
(Section~\ref{c3-physics-constraints-improve-accuracy-and-data-efficiency}), we treat ``physics-informed'' as a claim
to be tested for each formulation, not as a property that improves a model by itself (P3).

Where comparisons are fair, the learned component sits inside a classical solver. Of the five audited
comparisons at matched accuracy, three concern machine learning inside a classical solver: a learned initial guess
saved up to 14 \% of the Newton iterations \citep{trifonov2025hybrid}, learned phase-equilibrium calculations sped
up a compositional simulation by more than 40 \% \citep{jing2026efficient}, and a neural-network linear solver was
slower than GMRES at the same residual \citep{adrianto2025hybrid} (Section~\ref{baselines-and-fair-comparison-rq2-rq3}).
The gains are real but modest, and one is negative. One reason is structural: when the learned model sits inside a
solver, the solver's own convergence test sets the accuracy target and the unmodified solver is the baseline, so a
fair comparison comes almost for free. We see this branch as the most credible route to near-term use of machine
learning in reservoir simulation, and return to it among the research directions (Section~\ref{sec:fd-physics}).

\hypertarget{pde-problems-in-porous-media-flow}{%
\section{Critical Review by Problem Class}\label{pde-problems-in-porous-media-flow}}

This section reviews the included studies by problem class (Section~\ref{sec:classes}; Table~\ref{tab:classes}),
and then the inverse problems across the classes.
Each subsection ends with what the evidence supports, where it is weak, and which of the positions of this
review it bears on, in the same way as Section~\ref{sec:methods-assessment} does for the method families.

\hypertarget{single-phase-flow-and-well-testing}{%
\subsection{Single-phase flow and well testing}\label{single-phase-flow-and-well-testing}}

The 65 papers solve or invert the diffusivity equation around wells (60 papers) and fractures (19), mostly for
reservoir pressure and well tests in petroleum reservoirs, and for geothermal reservoirs (13). This is the class
where physics-informed methods are most common: 43 \% of the papers put the PDE into the loss or the architecture,
and 11 train on no data at all; 19 of the 65 are single-query solves (one network per problem). Its solutions
have the features that a learned solver finds hard, a near-well singularity and behaviour over many decades of
time (Section~\ref{sec:classes}), and that semi-analytical methods represent exactly
(Section~\ref{classical-solvers}). The studies are reviewed below by what the learned model is used for: forward
solves, well-test interpretation and geothermal applications.

For forward solves of reservoir pressure and single-phase flow, the physics has moved from the loss into the discretisation. The
early physics-informed studies solve the diffusivity equation with a single source or sink \citep{shen2022surrogate}
or build an asymptotic solution into the network \citep{shen2023physical}; later work uses finite-volume residuals for convolutional networks
\citep{zhang2022physics}, Fourier operators \citep{yan2025finite} and graph networks on PEBI grids \citep{chen2025physics}, and boundary
integrals \citep{liu2025boundary, rao2025boundary}. Data-driven operators are fast: a factorised FNO for underground gas
storage is reported to be ``at least 10\(^{6}\) times faster than a traditional numerical solver'' \citep{sirota2024neural}, and
one FNO has been trained across permeability fields and well configurations \citep{badawi2025neural}. The same
equations also serve pressure management with extraction wells in CO\(_{2}\) storage \citep{harp2021feasibility}, sensitivity
analysis \citep{xue2024efficient} and shale-gas production forecasting \citep{chen2025deeponet}. At the other end of the hybrid
branch, a network solves the discretised gas-flow equations in place of the Newton iteration \citep{adrianto2025backpropagation}.

Well testing (15 papers) has a feature no other class has: the engineer reads the log-derivative of the pressure,
not the pressure itself, and the flow regimes are identified from its shape. Most of the learned models here are
interpreters rather than solvers: networks that classify the reservoir model or estimate its parameters from
pressure and derivative curves, trained on curves generated by analytical well-test models and then applied to
field tests. Convolutional networks map log-log pressure-change and derivative curves to the
parameters of a radial composite model \citep{li2020automatic}, a classifier of horizontal-well derivative curves
reports 98.3 \% accuracy \citep{moosavi2020auto}, and LSTMs trained on rate--pressure curves from an analytical model are
applied to field gauge data \citep{wang2019application}. Fewer studies use a learned solver instead: PINNs solve the diffusivity equation with domain decomposition \citep{badawi2023physics}, and an
attention-enhanced DeepONet serves as the forward model of a fractured-well inversion \citep{zhou2026physics}.

Geothermal studies use the same mix of methods, and show how different the quoted speed-ups can be in what they
compare. An LSTM predicts geothermal productivity \citep{shi2020productivity}, a transformer is
compared with recurrent networks \citep{xue2023deep}, and a PINN constrained by mass and energy conservation infers the
natural state of a geothermal system \citep{ishitsuka2023physics}. A physics-constrained neural operator reports
``approximately 1,400-fold acceleration'' with an average relative error of 1.76 \% \citep{xue2026robust}, while in
optimisation a network with a built-in decline form runs 5,465 times faster than a differential-evolution
optimiser \citep{yan2024physics}, a factor measured against an optimiser rather than a flow solver.

Taken together, these studies sit in the class in which the classical competitor is strongest: for wells and fractures in
homogeneous or piecewise homogeneous media, semi-analytical solutions give a curve cheaply and represent the
singularities exactly (Section~\ref{classical-solvers}). It is also the class in which learned solvers are least
often compared with a classical solver (32.3 \%, against 46.4 \% and 43.2 \% in the other classes;
Table~\ref{tab:classes}). Large speed-up factors, such as $10^{6}$ against ``a traditional numerical solver'', are
therefore hard to interpret. Where the geometry and properties allow a semi-analytical solution, that solution, not
a grid simulator, is the baseline a speed-up has to be measured against (P1). Well testing adds a second
problem. The engineer reads the log-derivative, yet only 4 of the 15 well-test studies report its error, and in our
benchmark low average errors hid spurious ripple in the derivative
(Section~\ref{c5-what-solution-metrics-hide}). The interpreters are trained on curves from analytical models, so
a high classification accuracy on such curves says little about field tests whose behaviour those models do not
generate (P4). The class also shows good practice: it tests out of distribution more often than any other
(30.8 \%), and the move from strong-form residuals to discrete and boundary-integral formulations keeps the
near-well singularity that a classical solver would treat exactly. Cases 1--3 of Section~\ref{case-study-a-verified-benchmark-across-pde-types} test these points with a
multi-fractured well, a pressure-dependent fracture conductivity and a composite reservoir.

\hypertarget{multiphase-flow}{%
\subsection{Multiphase flow}\label{multiphase-flow}}

Three quarters of the papers (289) are in this class. They are dominated by many-query surrogates of reservoir
simulators: 243 train on simulated fields or well responses, 188 are three-dimensional, and 87 use models of real
fields or the benchmarks derived from them (Brugge, Norne, Olympus, PUNQ-S3, SPE10, UNISIM). Two-phase
waterflooding (128), compositional and CO\(_{2}\)-EOR processes (70) and CO\(_{2}\) plumes in saline aquifers (70) are the main
subclasses. Most surrogates predict well rates, saturation and pressure maps, or an objective such as NPV inside
an optimisation or history-matching loop; 58 papers address an inverse task. The studies are reviewed below by
subclass, and then for the problems in which the hyperbolic part of the system, a moving front or shock
(Section~\ref{sec:classes}), is solved explicitly.

Surrogates for waterflooding and well control vary widely in architecture but little in use. Convolutional surrogates predict saturation fields for new geological
realisations: recurrent residual U-Nets in three dimensions \citep{tang2021deepb} and conditional adversarial networks
\citep{zhong2020predicting}; other convolutional networks predict NPV from streamline time-of-flight maps \citep{kim2021efficient}
or estimate fault connectivity \citep{alpak2019simplified}. Transformers \citep{chen2024deep}, DeepONet variants on SPE10 \citep{santos2026hybrid} and graph networks follow, the latter on interwell connectivity \citep{du2022deep} and on the simulation
grid itself, where the oil saturation stays within 5 \% of the full-physics simulation in 90 \% of the cells \citep{maucec2022geodin}. Most of these surrogates serve optimisation: evolutionary search assisted by radial-basis-function
surrogates \citep{chen2019global, ma2021data}, deep reinforcement learning for life-cycle well control \citep{zhang2021training}, robust optimisation with a TransUNet surrogate \citep{liu2025robust} or with multifidelity physics-constrained
surrogates \citep{cui2026efficient}, stacked meta-learners \citep{hatamizadeh2023simulation} and LSTM proxies inside an
integrated production model \citep{fadaei2025optimization}.

Compositional flow, CO\(_{2}\)-EOR and hydrogen storage show both uses of a learned model: as a proxy for the whole
simulator and as a component inside it. Sequence-to-sequence LSTMs report ``a speedup of more than
2000X'' with an average sequence error of about 10 \% \citep{navratil2019accelerating}, and smart proxies replace runs that take
hours to days \citep{shahkarami2020applications}. Proxies drive the optimisation of CO\(_{2}\) water-alternating-gas
injection \citep{almasov2022life} and multi-objective CO\(_{2}\)-EOR \citep{liu2024new}, and forecast CO\(_{2}\) storage in shale
huff-n-puff \citep{chen2025engineering}. For underground hydrogen storage, reduced-order models are ``over 22000 times faster
than physics-based simulations'' \citep{mao2024efficient}, and in a comparison of image surrogates a U-Net was more accurate
than a transformer and an FNO \citep{mao2025deep}. Inside compositional simulators, learned flash and phase-stability
calculations replace the equation-of-state solves \citep{ghorayeb2022integration, sun2023physical, jing2026efficient},
and here, inside a classical solver, one of the few audited comparisons at matched accuracy was made
(Section~\ref{sec:methods-assessment}).

CO\(_{2}\) plumes are the class's most cited line of work, and the one that claims a speed-up (47 \%) and publishes
code (27 \%) most often. Its quoted speed-ups also show why per-query factors cannot be compared across studies:
for the same task they range from about 250 to six orders of magnitude. The line runs from networks predicting trapping \citep{song2020application, khanal2022physics} to image surrogates: a residual U-Net produces a plume in about 0.0003 s, ``6 orders of
magnitude faster'' than ECLIPSE \citep{wen2021predictor}. Neural operators then take over: FNOs with speed-ups of about
1400 \citep{yan2021improving} and 250 \citep{yan2022robust}, a nested FNO ``nearly 700,000 times'' faster than existing methods
\citep{wen2023real}, model-parallel FNOs on the Sleipner model \citep{grady2022large}, FNOs and wavelet operators on
models of more than 200,000 cells \citep{witte2023fast} and multiple-input operators \citep{jiang2024fourier}. Graph
networks \citep{tariq2025u}, history matching with uncertainty in under an hour \citep{tang2021deep}, FNO-driven
well placement and multi-objective optimisation \citep{godlewski2025ai, chan2026multi} and a PINN for the stiff
CO\(_{2}\)--brine interface \citep{estrada2026inferring} complete the picture.

In thermal recovery and geothermal reservoirs the learned models are again surrogates for many-query use.
FNOs bring SAGD simulations ``from hours to seconds'' \citep{kazemi2023novel}, a CNN-LSTM surrogate runs inside data assimilation and optimisation for a geothermal reservoir \citep{wang2023deep},
and non-intrusive reduced-basis methods give surrogates of a geothermal (hydrothermal convection) benchmark \citep{degen2023perspectives}.

The hyperbolic part of the system appears explicitly in 23 papers that solve the Buckley--Leverett problem or a
transport equation with a shock, and 17 of them use PINNs: this is where physics-informed networks have been
tested most carefully. Without added diffusion they fail at the shock \citep{fuks2020limitations}. The remedies proposed are
adaptive loss weights and activations \citep{fraces2021physics}, learnable artificial viscosity \citep{coutinho2023physics}, changes of variables \citep{abbasi2023simulation}, attention mechanisms \citep{rodrigueztorrado2022physics},
adversarial training \citep{ma2024physics} and sequential-in-time training for immiscible and miscible transport \citep{pour2023physics}; a review benchmarks them \citep{abbasi2025challenges}. A physics-informed DeepONet over flux functions
reports more than four orders of magnitude in speed over a numerical solver on the same GPU \citep{diab2024learning}, and
Fourier-feature PINNs have been applied to density-driven flow in CO\(_{2}\) storage \citep{du2023modeling}.

Taken together, multiphase flow is where learned surrogates are most likely to pay: the tasks are
many-query (optimisation, history matching, uncertainty propagation), most models are three-dimensional, many
inputs are high-dimensional permeability fields, and each classical run is expensive. The class also compares
with a classical solver more often than the others (46.4 \%). The evidence, however, does not yet show the gain that the per-query factors
suggest. Factors of six orders of magnitude are measured per prediction against the full simulator, with the
training data and training left out. In the audit, the studies that count the whole workflow report gains between
about 1.7 and 500 times, most of them in single or double digits (Section~\ref{speed-ups-and-cost-accounting}).
This is still worthwhile for optimisation, but far from the headline numbers (P1). No audited study compares a learned
surrogate with a reduced-order model built from the same simulations, so it is not known whether the network or
the data does the work (P2). The Buckley--Leverett studies show the limit of the strong-form approach. Several of
the remedies (added or learnable artificial diffusion) bring back into the loss what classical shock-capturing
schemes have long built in. In our
benchmark (Case 4, a Buckley--Leverett problem with a shock followed by a rarefaction), the standard PINN misplaced the front unless diffusion was added, the linear reduced basis failed at
the shock, and a Fourier neural operator came close to a second-order grid solver
(Section~\ref{sec:cs-shock}). A moving shock is thus the regime in which a learned operator can
do better than a classical surrogate (P2, P5).

\hypertarget{flow-coupled-with-geomechanics}{%
\subsection{Flow coupled with geomechanics}\label{flow-coupled-with-geomechanics}}

The 44 papers in this class couple flow with fracture propagation (25), poroelastic consolidation (10) or
stress-dependent permeability (4), mostly in unconventional petroleum reservoirs, enhanced geothermal systems and
CO\(_{2}\) storage. Many train surrogates on coupled simulators (COMSOL, CMG with geomechanics, fracture simulators) and
use them for fracture design or optimisation. This is the class with the weakest verification: 2 of 44 papers
verify their reference, none of the 25 fracture-propagation papers does, and 6 test outside the training range.
What makes the class hard is the coupling of an elliptic mechanical problem to a parabolic flow problem
(Section~\ref{sec:classes}). The studies are reviewed below by subclass: fracture propagation first, then the
coupling of flow and deformation in CO\(_{2}\) storage and geothermal systems.

In hydraulic fracturing, surrogates replace fracture simulators whose own accuracy the studies do not check. They
predict geometry and production: ensemble learners
\citep{xue2019fast}, neural-network proxies \citep{li2022prediction}, physics-guided convolutional networks for the stimulated
reservoir volume \citep{park2022improved}, recurrent and attention networks that run ``more than 1000 times faster'' than
the GOHFER software \citep{he2025pre}, temporal fusion transformers \citep{wang2026temporal}, autoregressive dense networks
\citep{zhou2026deep}, physics-constrained graph networks that cut a stage from about 150 minutes to less than one
\citep{zhang2026multi} and a backbone network trained on fracturing physics \citep{khan2024physics}. On the inverse side, a
DeepONet recovers elastic properties from phase-field fracture patterns \citep{he2024identifying}, and a control-volume PINN
reconstructs fracture networks in laboratory tests on granite \citep{badjadi2026novel}.

The coupling of flow and deformation in CO\(_{2}\) storage and geothermal systems is modelled mostly by surrogates
of coupled simulators, and one of them shows how much a reported error can depend on the regime: for CO\(_{2}\)
storage, a recurrent FNO reports ``over 100,000x speedup'', with mean relative errors in saturation of 0.610 \%
during injection but 6.588 \% after it \citep{qiao2025coupled}. Convolutional-recurrent networks predict pore
pressure, stress and surface displacement with R2 of 0.97--0.98 \citep{xia2026physics}, proxies enter Bayesian
inversion \citep{saleh2025reducing}, behaviour libraries built from high-fidelity simulators support real-time
reservoir management \citep{mudunuru2020physics}, and a PINN serves a digital twin of injection
\citep{zhu2026digital}. In geothermal systems, regression networks \citep{gudala2021numerical}, graph networks on
fracture-network meshes \citep{gudala2025graph} and time-series surrogates \citep{chen2025time} predict coupled
thermo-hydro-mechanical responses, and reinforcement learning controls injection to limit induced seismicity
\citep{gutierrezoribio2024aidriven}. At the hybrid end, a learned stress predictor cuts the time of the mechanical
module of a coupled simulator by more than 90 \% \citep{wang2022deep}.

Taken together, this class has the weakest evidence base of the three. Most surrogates are trained on
coupled commercial or research simulators whose output is not verified, and a surrogate cannot be more accurate
than the simulator it learns from. In our benchmark an unverified reference was enough to reverse the ranking of
the methods (Section~\ref{c6-unverified-references-distort-the-ranking}), so in a class where 2 of 44 studies verify
their reference, the reported accuracies cannot be compared across studies (P4). Generalisation is the second gap:
6 of 44 studies test outside the training range, and in one CO\(_{2}\)-storage study the saturation error grew about
tenfold once injection stopped \citep{qiao2025coupled}, a change of regime that a surrogate trained mostly on the
injection period does not see. The coupling itself is hard for the strong-form approach. In our consolidation cases
(Cases 5a and 5b, Terzaghi and Mandel consolidation), the coupled Mandel PINN was 30--60 times less accurate at the centre than the pressure-only form of the same
problem, while the classical reduced-order surrogate was the most accurate method (Section~\ref{sec:cs-consolidation}; P5). Two
things would change the picture quickly. The first is to test against the verified analytical solutions that
exist for this class, such as Terzaghi and Mandel consolidation. The second is to look more
closely at the hybrid route, in which a learned model replaces only the mechanical module of a coupled simulator,
which in one study cut that module's time by more than 90 \% \citep{wang2022deep}.

\hypertarget{inverse-problems}{%
\subsection{Inverse problems across the classes}\label{inverse-problems}}

A fifth of the studies address an inverse problem, in every problem class (Table~\ref{tab:classes}): 86 papers
(21.8 \%), alone or with the forward one, including 13 of the 15 well-test papers. 75 of the 86 train on simulated
fields, and 11 solve one inverse problem per training run. Inverse papers report uncertainty more often than
forward papers (50 of 86, 58.1 \%, against 33 of 308, 10.7 \%).

There are examples of each of the three ways a learned model enters an inversion (Section~\ref{forward-and-inverse-problems}): surrogates inside ensemble data assimilation and history matching \citep{tang2021deep, wang2023deep, etienam2024novel}, a Bayesian inversion with a coupled flow--geomechanics proxy \citep{saleh2025reducing}, and surrogate-assisted evolutionary search for multiple history-matching solutions \citep{ma2021data}; direct inverse maps from well-test curves to reservoir parameters \citep{li2020automatic}, classifiers of
pressure-derivative curves \citep{moosavi2020auto}, conditional invertible networks \citep{padmanabha2021solving} and
operators that recover elastic properties from fracture patterns \citep{he2024identifying}; and physics-informed fits for
geothermal systems \citep{ishitsuka2023physics} and well tests \citep{badawi2023physics}. Reinforcement learning has also
been used for history matching \citep{li2021reinforcement}.

In principle, inverse problems are the strongest case for a learned surrogate. An ensemble or
Markov chain Monte Carlo inversion needs thousands of forward runs, over which the offline cost of a surrogate can
be spread. The inverse studies are also the most careful about uncertainty: more than half report
it, five times the share of the forward studies. Two cautions follow from the rest of this review. First, an
uncertainty estimate is only as good as the forward model inside it. Unless the surrogate's own error is counted,
a narrow posterior may reflect a confident surrogate rather than informative data. The audit records whether an
uncertainty is reported, not whether it includes the surrogate's error, so this question remains open. Second,
direct inverse maps and well-test classifiers are trained on simulated pairs, and so they inherit the limits of the
models that generated them (Section~\ref{single-phase-flow-and-well-testing}). The comparison that would show the
value of a learned model in inversion is against a classical inversion that uses the same observations and an
accurate forward model, at a number of forward runs beyond the surrogate's break-even point
(Section~\ref{what-the-task-means-for-evaluation}; P1, P4). None of the five audited comparisons at matched accuracy
concerns an inverse problem (Section~\ref{baselines-and-fair-comparison-rq2-rq3}).

\hypertarget{effectiveness-and-efficiency-how-to-evaluate-a-solver}{%
\section{How the Field Evaluates Its Claims}\label{effectiveness-and-efficiency-how-to-evaluate-a-solver}\label{audit-findings}}

A learned solver is useful only if it is cheaper than the cheapest classical alternative at the accuracy the task
needs, with every cost counted. This section first states what a fair evaluation therefore requires
(Section~\ref{sec:yardstick}), then measures how far the 394 studies meet it
(Sections~\ref{baselines-and-fair-comparison-rq2-rq3}--\ref{differences-between-groups}; Table~\ref{tab:audit},
Figure~\ref{fig:3}c). The measurements are grouped by the positions of this review, and each ends with what it
means for the field.

\hypertarget{the-yardstick}{%
\subsection{The yardstick: what a fair evaluation requires}\label{sec:yardstick}}

The criteria below follow from the test stated at the start of this section (cheaper than the cheapest classical
alternative, at the accuracy the task needs, with every cost counted), and each protects one part of it. They are stated in the order in
which an evaluation applies them; Section~\ref{synthesis-decision-guide-and-reporting-checklist} turns them into a
reporting checklist, and Section~\ref{case-study-a-verified-benchmark-across-pde-types} applies the forward ones on
verified problems.

\subsubsection{The task fixes the competitor}\label{what-the-task-means-for-evaluation}

Whether a learned solver pays depends on how often it is used, so the task
(Section~\ref{forward-and-inverse-problems}) decides what it has to be compared with. A forward problem solved once
is compared with one classical solve at equal accuracy, and the training counts in full, because it buys a single
answer. A forward problem queried many times spreads the training over the queries, so the evaluation counts the
offline cost, compares with a classical surrogate built from the same data, and gives the break-even number of
queries against the cheapest classical solver at equal accuracy. In an inverse problem the result is the recovered
parameters, not the forward fit: they are compared, with their uncertainty, with those of a classical inversion that
uses the same observations and an accurate forward model, and the surrogate's own error is counted in that
uncertainty, because it propagates into the parameters.

\subsubsection{A verified reference}\label{a-verified-reference}

Every error in such a comparison is measured against a reference, so an error in the
reference becomes an error in every comparison. The reference therefore has to be checked itself, by a convergence
study under grid and time-step refinement or against an independent solution (an analytical limit, a material
balance, a second method). In our benchmark the first reference of one case was wrong by up to a factor of about
nine and changed the ranking of the methods (Section~\ref{c6-unverified-references-distort-the-ranking}).

\subsubsection{Accuracy as the engineer reads it}\label{accuracy-what-the-engineer-reads}

Pointwise relative errors (median and maximum) and relative L2 errors
measure the solution itself, on held-out inputs and, where the claim is generalisation, outside the training range;
the maximum is needed because an average can hide a local failure. Engineers, however, act on quantities read off
the solution: the pressure derivative in well testing, the front position in displacement, the settlement in
consolidation. Differentiation amplifies small errors, so the errors in these quantities are reported separately,
together with fluctuations that the reference does not have (extra sign changes of the slope or curvature,
monotonicity violations) and conservation errors. A method can rank among the most accurate by L2 and still show
spurious flow-regime transitions on a derivative plot (Section~\ref{c5-what-solution-metrics-hide}). Because a
learned solver's error also depends on its random initialisation, results are reported over several training
seeds, with the worst seed for maximum errors: one good seed says little about the next training run.

\subsubsection{Every cost counted}\label{cost-offline-and-per-query}

A speed-up is a ratio of costs and is only as informative as what goes into it. The
cost per query is the time for one new solution; for a standard physics-informed network it includes training,
because each new problem needs a new run. The offline cost covers generating the training data, training and
tuning, measured from scratch, since these are what a surrogate has to recover through its queries. All methods
are timed on the same machine, each run as it is normally used (classical solvers on CPUs, networks on GPUs;
\citep{grossmann2024physics}), with the hardware stated so that the reader can judge the comparison, and energy is
reported where it can be measured.

\subsubsection{A fair comparison}\label{fair-comparison}

Two rules from the critique of machine learning for fluid dynamics
\citep{mcgreivy2024weak} carry over. The comparison is made at equal accuracy or at equal runtime: the cost of a
learned solver is compared with that of a classical solver tuned to the same accuracy, or its accuracy with that of
a classical solver given the same time, because a classical solver run to a tighter accuracy than needed makes any
speed-up look larger than it is. And the baseline is efficient: the cheapest classical method adequate for the
problem, such as a semi-analytical solution for type curves or a coarser grid at matched accuracy, not a fine-grid
commercial run, since beating a slow method shows only that the method is slow. Two further rules follow from the
task. A surrogate is compared with a classical surrogate (e.g.~POD with interpolation) trained on the same samples,
so that a gain can be credited to the network rather than to the data, which any surrogate could use. For
many-query use, the evaluation gives the break-even number of queries after which the surrogate is cheaper overall,
\(N^{*} = C_{\mathrm{offline}}/(t_{\mathrm{classical}} - t_{\mathrm{query}})\), where \(C_{\mathrm{offline}}\) is
the data and training cost, \(t_{\mathrm{query}}\) the surrogate's time per query and \(t_{\mathrm{classical}}\) that
of the cheapest classical solver at equal accuracy; a speed-up per query without it does not tell the reader whether
the offline cost is ever recovered. Hyperparameters of every method are tuned only on data that exclude the test
set, so that the test error is not optimistic.

\subsubsection{Generalisation, uncertainty and reproducibility}\label{generalisation-uncertainty-and-reproducibility}

A surrogate claims to work for new inputs, so it is tested
on held-out inputs and, where it is used beyond the training range, out of distribution. Inverse results carry their
uncertainty (Section~\ref{inverse-problems}), because a decision based on a parameter depends on how well the data
constrain it. Code, data and settings are released so that others can repeat the comparison, which is the only way
to check the other criteria from outside.

\hypertarget{baselines-and-fair-comparison-rq2-rq3}{%
\subsection{Baselines, speed-ups and cost accounting}\label{baselines-and-fair-comparison-rq2-rq3}\label{speed-ups-and-cost-accounting}}

Table~\ref{tab:audit} and Figure~\ref{fig:3}c summarise how far the audited studies meet these criteria.
This subsection and the next three take them in turn, starting with the comparison against classical solvers,
which decides whether a speed-up means anything.

\begin{longtable}{@{}
  >{\raggedright\arraybackslash}p{(\columnwidth - 8\tabcolsep) * \real{0.5082}}
  >{\raggedright\arraybackslash}p{(\columnwidth - 8\tabcolsep) * \real{0.2787}}
  >{\raggedright\arraybackslash}p{(\columnwidth - 8\tabcolsep) * \real{0.0820}}
  >{\raggedright\arraybackslash}p{(\columnwidth - 8\tabcolsep) * \real{0.0492}}
  >{\raggedright\arraybackslash}p{(\columnwidth - 8\tabcolsep) * \real{0.0820}}@{}}
\caption{How the papers are evaluated (n = 394; codebook Section 5).}\label{tab:audit}\tabularnewline
\toprule\noalign{}
\begin{minipage}[b]{\linewidth}\raggedright
statistic
\end{minipage} & \begin{minipage}[b]{\linewidth}\raggedright
among
\end{minipage} & \begin{minipage}[b]{\linewidth}\raggedright
k / n
\end{minipage} & \begin{minipage}[b]{\linewidth}\raggedright
share
\end{minipage} & \begin{minipage}[b]{\linewidth}\raggedright
95 \% CI
\end{minipage} \\
\midrule\noalign{}
\endfirsthead
\toprule\noalign{}
\begin{minipage}[b]{\linewidth}\raggedright
statistic
\end{minipage} & \begin{minipage}[b]{\linewidth}\raggedright
among
\end{minipage} & \begin{minipage}[b]{\linewidth}\raggedright
k / n
\end{minipage} & \begin{minipage}[b]{\linewidth}\raggedright
share
\end{minipage} & \begin{minipage}[b]{\linewidth}\raggedright
95 \% CI
\end{minipage} \\
\midrule\noalign{}
\endhead
\bottomrule\noalign{}
\endlastfoot
no classical-solver baseline (none or ML only) & all & 222 / 394 & 56.3 \% & 52.2--60.4 \\
no baseline at all & all & 74 / 394 & 18.8 \% & 15.8--22.2 \\
cost compared at matched accuracy & papers with a classical baseline & 5 / 172 & 2.9 \% & 1.4--5.9 \\
accuracy compared at matched cost & papers with a classical baseline & 3 / 172 & 1.7 \% & 0.7--4.3 \\
classical baseline argued to be efficient & papers with a classical baseline & 1 / 172 & 0.6 \% & 0.1--2.6 \\
fair classical comparison (efficient baseline and matched accuracy or cost) & all & 0 / 394 & 0.0 \% & 0.0--0.7 \\
reference solution verified & all & 32 / 394 & 8.1 \% & 6.1--10.7 \\
speed-up claimed & all & 126 / 394 & 32.0 \% & 28.2--36.0 \\
speed-up counts training & papers claiming a speed-up & 12 / 126 & 9.5 \% & 6.0--14.7 \\
speed-up counts training-data generation & papers claiming a speed-up & 9 / 126 & 7.1 \% & 4.2--11.9 \\
training time reported & all & 116 / 394 & 29.4 \% & 25.8--33.4 \\
energy reported & all & 0 / 394 & 0.0 \% & 0.0--0.7 \\
pressure-derivative error reported & well-test papers & 4 / 15 & 26.7 \% & 12.5--48.2 \\
mass-conservation error reported & all & 15 / 394 & 3.8 \% & 2.5--5.7 \\
out-of-distribution test & all & 78 / 394 & 19.8 \% & 16.7--23.3 \\
no held-out test & all & 19 / 394 & 4.8 \% & 3.3--6.9 \\
any uncertainty quantification & all & 83 / 394 & 21.1 \% & 17.9--24.6 \\
code public & all & 48 / 394 & 12.2 \% & 9.7--15.2 \\
data public & all & 40 / 394 & 10.2 \% & 7.9--12.9 \\
code and data public & all & 23 / 394 & 5.8 \% & 4.2--8.1 \\
\end{longtable}

More than half of the papers (56.3 \%) compare with no classical solver: 18.8 \% compare with
nothing, and 37.6 \% only with other learned models. Where a classical method is compared (172 papers), it is most
often the reference simulator itself, run at the setting that produced the training data and timed against the
trained model; the others are classical optimisers or history-matching methods run with the simulator, and
analytical or capacitance-resistance models. The comparison is at matched accuracy in 5 papers and at matched cost
in 3; one paper argues that its classical baseline is an efficient solver for the problem (OPM tuned for minimum
run time on price-matched hardware; \citep{witte2023fast}); and no paper combines an efficient classical baseline
with a comparison at matched accuracy or cost (0 of 394, 95 \% CI 0--0.7 \%). This is a reporting criterion: it
counts studies that both argue that their baseline is efficient and compare at matched accuracy or cost, not a
judgement that every baseline was weak.

The few comparisons at matched accuracy are instructive, because they show how modest the gains become. In
them, a
PINN for spontaneous imbibition was faster than MRST only at the lowest accuracy tested and slower at higher
accuracy \citep{abbasi2023simulation}; a neural-network linear solver reached the same residual as GMRES but took
longer, 9.96 s against 2.85 s in one case \citep{adrianto2025hybrid}; a learned initial guess saved up to 14 \% of
the Newton iterations at the same tolerance \citep{trifonov2025hybrid}; learned phase-equilibrium calculations sped
up a compositional simulation by more than 40 \% \citep{jing2026efficient}; and a proxy-based optimisation reached
about the same net present value as a simulator-based one \citep{almasov2022life}. In two of the five the classical
method is faster at the higher accuracies tested, and the two gains that are quantified are 14 \% and more than
40 \%, not orders of magnitude. The three comparisons at matched cost compare optimisers at the same number of
simulator runs \citep{chen2019global, zhang2021training, liu2024new}.

The baselines also differ by method, and this shapes the speed-up claims. Physics-informed networks are seldom
compared with a classical solver (5 of 47), although 39 of them solve a single problem per training run, the setting
in which a classical solver is the natural competitor. Neural operators are usually timed against the simulator
(32 of 49 have a classical baseline), and most of them (29) claim a speed-up.

A third of the papers (32.0 \%) claim a speed-up. The claimed factors are large and spread over six
orders of magnitude: median 300×, interquartile range 20--10\(^{4}\)×, and 11 papers claim 10\(^{5}\)× or more. They
are almost all per-prediction factors: 9.5 \% of the claims count the training time and 7.1 \% the generation of
the training data. The median claim is 735× when neither is counted (112 papers) and 13× when either is (14 papers).
The costs behind the claims are reported unevenly: 29.4 \% of the papers report the training time and 36.5 \% the
inference time, 2.5 \% the memory, and none the energy.

The studies that count training and data show what is left of the gain. A proxy-based optimisation took 21.0 \% and
8.6 \% of the time of the simulator-based one in two and three dimensions, training included \citep{kim2021efficient}; a
robust optimisation was about 500 times faster overall \citep{kim2023neural}; a TransUNet workflow cut the total
time by 40.2 \% \citep{liu2025robust}; and an autoregressive operator that is about 2500 times faster per call is ``single
digits end-to-end once the training and reference-run budget is included'' \citep{etienam2026autoregressive}. The other studies
with full accounting report factors between about 10 and 55 for whole optimisation workflows \citep{godlewski2025ai, chan2026multi, cui2026efficient}.

The literature therefore cannot yet say how much faster learned solvers are than classical ones,
because almost no study measures it in a way that would answer the question. The typical comparison, a trained
network against the simulator that produced its training data, per prediction, shows how expensive that
simulator is to run, not how good the network is. The median claim is 735× in the studies that count neither training
nor data generation and 13× in the few that count either, before the question of which classical solver should be
the baseline is even asked. This does not make the claimed factors false: per prediction, a trained network is
often much faster than a simulator, and for a many-query task that matters. It means that they answer a different
question from the one a user asks, and we therefore read them as upper bounds.

The likely reason, which we offer as interpretation rather than finding, is convenience. A study that trains a
surrogate on simulator runs already has the simulator and its run time, so timing the network against it, per
prediction, costs nothing; an efficient classical baseline or a comparison at equal accuracy needs extra work, and
often expertise from the numerical-methods community rather than the machine-learning one. The same pattern has
been documented for fluid-related PDEs, where 79 \% (60 of 76) of the papers that claim to outperform a standard
numerical method compare with a weak baseline \citep{mcgreivy2024weak}. The two measures differ, since that study
judged each baseline whereas we code whether a paper argues that its baseline is efficient, so the shares are not
directly comparable. The finding is the same, however, and in porous-media flow it is starker: one paper in 172
makes that argument. The problem is therefore not specific to this field, and better networks alone will not solve
it. A speed-up should be reported only together with its baseline, the accuracy at which it was measured and the
break-even number of queries (P1). The case studies
measure what remains of the speed-ups under these conditions
(Sections~\ref{c1-pinns-are-mesh-free-and-efficient-solvers-solvers-at-equal-accuracy}
and~\ref{c4-ai-gives-large-speed-ups-break-even-training-included}).

\hypertarget{same-data-comparison}{%
\subsection{Comparisons within machine learning: same-data surrogates and physics in the
loss}\label{sec:same-data}\label{sec:physics-compared}}

Two of the field's central claims are tested almost only against other learned models: that a learned surrogate is
the best use of a set of simulations, and that physics in the loss makes a network better.

The first claim is tested against nothing classical. Most studies (87 \%) build surrogates for many queries, and regression surrogates in
the classical tradition (response surfaces, kriging, polynomial chaos) are part of the audited literature
(Section~\ref{eligibility-criteria}). Yet no audited study (0 of 394; 95 \% CI 0--0.7 \%) uses a classical reduced-order surrogate (POD, reduced basis)
built from the same simulations as the baseline for a learned surrogate. The comparisons with classical methods
therefore answer ``how much faster is the network than the full simulator'' and not ``is the network better than
what a classical method could do with the same budget''.

The second claim is often tested only against other networks. In all, 94 papers add physics to the loss or the architecture, and their share rose from
12.9 \% in 2019--2021 to 38.8 \% in 2026--2027 (Section~\ref{differences-between-groups}). Nearly half of them (44)
compare only with other learned models. Physics-informed networks concentrate in single-phase flow and the
Buckley--Leverett problem, where analytical or semi-analytical solutions often exist
(Section~\ref{sec:methods-assessment}), and only 6 papers add the residual to the training of an operator.

A comparison with another network is the natural experiment for a machine-learning
paper, because it isolates the contribution of the new component. It is the wrong experiment for a user, who wants
to know whether to replace a classical method, and in both cases it can credit the network with a gain that
belongs to something else. For surrogates, the training simulations are usually the expensive part, and they are
the same whichever model is fitted to them. If a reduced-order model built from the same runs is as accurate, the
network adds an interpolation method, not information, and the cheaper and better-understood interpolator should
be preferred. In our benchmark this was the case in every diffusion-dominated family, but not with a moving shock
(Section~\ref{c2-neural-operators-are-accurate-fast-surrogates-surrogates-on-the-same-data}). Which surrogate wins
is therefore a matter of the regime, not of the method, and the question to ask of a learned surrogate is whether
it beats what a classical method could do with the same runs (P2).

For physics in the loss, a comparison within machine learning can show that a constraint helps a particular
network. It cannot show that the network is then competitive with a classical solver, and it does not tell one
formulation of the physics from another, although the formulations differ in how much of the classical structure
they keep (Section~\ref{sec:methods-assessment}). In our benchmark the strong-form residual made the DeepONet it was
added to worse in every family (Section~\ref{c3-physics-constraints-improve-accuracy-and-data-efficiency}); a
physics-informed FNO was not tested. The sign of the
effect therefore depends on the formulation, and each formulation has to be tested against a classical baseline
(P3). This does not make physics in the loss useless: its value may lie where classical solvers are weak, in inverse
problems or in geometries and properties that semi-analytical methods cannot handle
(Section~\ref{sec:methods-assessment}), and there too the test is a classical baseline.

\hypertarget{references-and-their-verification}{%
\subsection{References, metrics and generalisation}\label{references-and-their-verification}\label{metrics}\label{generalisation-uncertainty-and-reproducibility-1}}

Few studies check the reference they are scored against. A verified reference (an exact solution, a grid-convergence study, or an independent code) is
reported in 8.1 \% of the papers. Most of these are analytical solutions (20 of the 32); among the 367 papers whose
reference is not analytical, 12 verify it (3.3 \%). The verified analytical references are mostly Buckley--Leverett
solutions, used to test physics-informed networks at the shock \citep{fuks2020limitations,
rodrigueztorrado2022physics, coutinho2023physics}. Commercial simulators produce the reference in 41.6 \% of the
papers and research simulators in 18.8 \%. In 25.4 \% the reference simulator is not named anywhere in the paper.

Errors are reported almost only as averages: an L2-type error (RMSE, MSE, relative L2) in 70.1 \% of
the papers, a mean absolute or relative error in 45.4 \%, R\(^{2}\) in 41.1 \%. A maximum error is reported in
5.3 \%, a derivative or gradient error in 1.8 \% (7 papers) and a conservation error in 3.8 \%. In 35 papers accuracy
is shown only in figures or as a classification accuracy. In well testing, where the derivative is what the
engineer reads, 4 of 15 papers report its error.

Tests beyond the training data and releases of code are also rare. One paper in five (19.8 \%) tests the model outside its training
distribution: on later times, new wells, new configurations or field data. 4.8 \% report no held-out test at all.
21.1 \% quantify uncertainty, usually through ensembles of realizations or Bayesian inversion with the surrogate.
Code is public for 12.2 \% of the papers and data for 10.2 \%; both are public for 5.8 \% (95 \% CI 4.2--8.1 \%).
Among the most cited studies that release both are CO\(_{2}\)-plume surrogates and operators
\citep{wen2021predictor, wen2023real, jiang2024fourier}. Data are ``available on request'' in 21 \% of the papers.

Taken together, more than nine in ten studies score their method against a reference that is not
verified, most report only average errors, four in five do not test the model outside the training range, and only
5.8 \% release both code and data. Each of these habits hides errors rather than revealing them. An error in the
reference enters every comparison and can reorder the methods
(Section~\ref{c6-unverified-references-distort-the-ranking}); an average error can be small while the derivative
shows spurious flow regimes (Section~\ref{c5-what-solution-metrics-hide}); and a surrogate built to be queried on
inputs it has not seen is rarely tested on them.

The audit suggests why, although it cannot show it. The reference is taken on trust: it comes from a commercial
simulator in 41.6 \% of the studies, and in a quarter the simulator is not named. A reference from an established
simulator is easy to treat as exact, yet a converged result depends on the grid, the time step and the solver
settings, and these are part of what has to be verified. Average errors are what a network is trained to minimise,
so they are the metric at hand, whereas the quantities an engineer reads have to be computed separately. For
practitioners, the consequence is that reported accuracies cannot be compared across studies, that a low L2 error
is not evidence that a surrogate can replace the simulator in, for example, well-test interpretation, and that most
claims cannot be checked independently. These are also the practices that have not improved: the share verifying
the reference has stayed at 5.6--10.6 \% and the share testing out of distribution at 18--21 \% in every period
(Section~\ref{differences-between-groups}). Verification, engineer-relevant metrics and generalisation are where the
field's claims are least tested (P4).

\hypertarget{differences-between-groups}{%
\subsection{Differences between groups and robustness}\label{differences-between-groups}\label{sensitivity-analyses}}

The shares changed unevenly over time. The share with a classical baseline rose from 32.9 \% (2019--2021) to
50.6 \% (2026--2027), and the share with physics in the loss from 12.9 \% to 38.8 \%; the share with a verified
reference did not change (5.6--10.6 \% in every period), nor did the share testing out of distribution
(18.0--21.2 \%). The shares also differ by venue and field, above all in openness. SPE conference papers report the
training time less often than journal papers (14.5 \% and 33.0 \%) and publish code less often (5.3 \% and
14.0 \%); preprints claim speed-ups most often (68.8 \%) and publish code most often (31.2 \%); and
CO\(_{2}\)-storage papers verify their reference least often (2.5 \%) but publish code more often than petroleum
papers (16.9 \% and 7.8 \%).

The main shares are robust: they change by a few points at most under the sensitivity analyses planned in the
protocol (Supplementary S18): without the 43 borderline papers, with bounds for the papers that may be missing (no
classical baseline 52.1--59.6 \%, verified reference 7.5--15.0 \%), by period, and by source. Papers found by citation
searching report less than the database papers, but the direction of every finding is the same in both groups.

The field is improving where improvement is easy to see. Classical baselines have become
more common. It is not improving where the problem is invisible in a
paper's figures: verification of the reference and tests outside the training range have not changed since
2019. Openness and strong claims go together, as preprints claim speed-ups most often and also publish code most
often, which at least makes their claims checkable. One reason the invisible practices do not improve, in our
interpretation, is that there is no shared, verified benchmark for porous-media flow. Without common problems with
verified solutions, every study builds its own case, with its own reference and metrics, so a missing verification
or an unreported maximum error is not visible to a reviewer, and results cannot be compared across studies. Earlier
reviews of the field note the same lack \citep{cruzazuara2026machine}; the suite released with this review is one
attempt to provide such a benchmark (Section~\ref{sec:cs-limits}). The reporting checklist of
Section~\ref{synthesis-decision-guide-and-reporting-checklist} targets precisely the practices that have not
improved on their own.

\hypertarget{case-study-a-verified-benchmark-across-pde-types}{%
\section{Case Studies: Testing the Positions on Verified Benchmarks}\label{case-study-a-verified-benchmark-across-pde-types}}

Sections~\ref{taxonomy}--\ref{effectiveness-and-efficiency-how-to-evaluate-a-solver} drew five positions from the
literature. The literature itself cannot test them, because the comparisons they call for are almost never made
(Section~\ref{effectiveness-and-efficiency-how-to-evaluate-a-solver}). This section makes those comparisons, on
problems with verified solutions and under the conditions of the yardstick (Section~\ref{sec:yardstick}): verified
references, every cost counted on one machine, comparisons at equal accuracy and equal runtime, surrogates compared
on the same data, and metrics that include the derivative an engineer reads and the fluctuations that L2 averages
away.

The cases form three families, one for each PDE type in the review's scope (Section~\ref{sec:classes}) and for each
problem class of Section~\ref{pde-problems-in-porous-media-flow}: parabolic flow with well and fracture
singularities, hyperbolic two-phase displacement with a shock, and coupled elliptic--parabolic poroelasticity. The
results are reported family by family, because the PDE type turned out to decide most of them: a method that wins
on one family can lose on the next, and a reader interested in one class of problems can go straight to its family.
After the design (Section~\ref{design}), Sections~\ref{sec:cs-wells}--\ref{sec:cs-consolidation} take the families
in turn, and Section~\ref{which-review-claims-hold} reads the results across the families, position by position.

\hypertarget{design}{%
\subsection{Design}\label{design}}

\hypertarget{cases}{%
\subsubsection{Why these cases}\label{cases}}

\begin{figure}[!tbp]
\centering
\includegraphics[width=\textwidth]{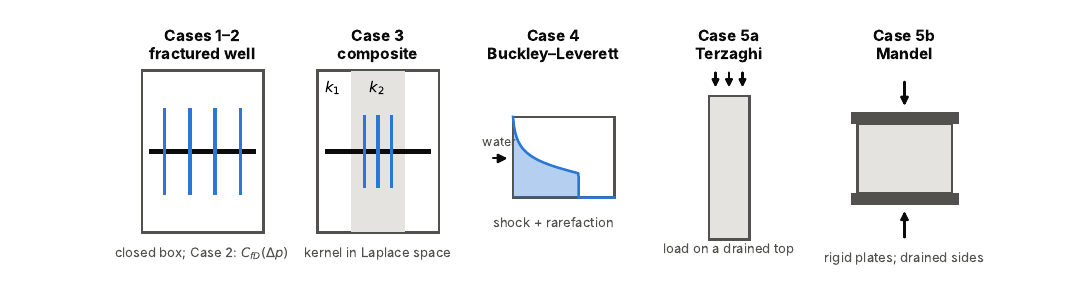}
\caption{The three case families and their five cases. Cases 1--2: a multi-fractured horizontal well in a closed box; in Case 2 the fracture conductivity depends on the pressure drop. Case 3: a composite reservoir, with a stimulated inner zone of permeability k$_{2}$ around the fractures. Case 4: Buckley--Leverett water displacement, with a shock followed by a rarefaction. Case 5a: Terzaghi consolidation of a column under a load, drained at the top. Case 5b: Mandel consolidation of a slab between rigid plates, drained at the sides.}
\label{fig:4}
\end{figure}

Each family was chosen because it isolates a feature that the review found to matter and has a solution that can
be verified independently (Table~\ref{tab:cases}, Fig.~\ref{fig:4}). The fractured-well transients (Cases 1--3) are
the setting in which the classical competitor is strongest: semi-analytical solutions exist and are used in
practice for type curves, so these cases test whether a learned solver can beat a good classical method rather
than a slow one, and the pressure derivative on which well-test interpretation relies tests what average errors
hide. Within the family, Case 2 adds a coefficient that depends on the solution (stress-sensitive fractures) and
Case 3 adds heterogeneity, with a kernel known only in Laplace space. Buckley--Leverett displacement (Case 4) is the
problem on which physics-informed networks have been tested most (Section~\ref{sec:pinn-family}), and its moving
shock is the feature on which both a linear reduced basis and a strong-form residual are expected to struggle.
Terzaghi and Mandel consolidation (Case 5) represent flow coupled with geomechanics, the least verified class of the
review (Section~\ref{flow-coupled-with-geomechanics}), and Mandel's non-monotonic centre pressure is a coupling
effect that a method has to reproduce.

\begin{longtable}{@{}
  >{\raggedright\arraybackslash}p{(\columnwidth - 10\tabcolsep) * \real{0.0833}}
  >{\raggedright\arraybackslash}p{(\columnwidth - 10\tabcolsep) * \real{0.2000}}
  >{\raggedright\arraybackslash}p{(\columnwidth - 10\tabcolsep) * \real{0.1333}}
  >{\raggedright\arraybackslash}p{(\columnwidth - 10\tabcolsep) * \real{0.1500}}
  >{\raggedright\arraybackslash}p{(\columnwidth - 10\tabcolsep) * \real{0.2167}}
  >{\raggedright\arraybackslash}p{(\columnwidth - 10\tabcolsep) * \real{0.2167}}@{}}
\caption{The three case families and their five cases.}\label{tab:cases}\tabularnewline
\toprule\noalign{}
\begin{minipage}[b]{\linewidth}\raggedright
family
\end{minipage} & \begin{minipage}[b]{\linewidth}\raggedright
case
\end{minipage} & \begin{minipage}[b]{\linewidth}\raggedright
PDE type
\end{minipage} & \begin{minipage}[b]{\linewidth}\raggedright
review class (Section~\ref{sec:classes})
\end{minipage} & \begin{minipage}[b]{\linewidth}\raggedright
features
\end{minipage} & \begin{minipage}[b]{\linewidth}\raggedright
parameters of the operator problem
\end{minipage} \\
\midrule\noalign{}
\endfirsthead
\toprule\noalign{}
\begin{minipage}[b]{\linewidth}\raggedright
family
\end{minipage} & \begin{minipage}[b]{\linewidth}\raggedright
case
\end{minipage} & \begin{minipage}[b]{\linewidth}\raggedright
PDE type
\end{minipage} & \begin{minipage}[b]{\linewidth}\raggedright
review class (Section~\ref{sec:classes})
\end{minipage} & \begin{minipage}[b]{\linewidth}\raggedright
features
\end{minipage} & \begin{minipage}[b]{\linewidth}\raggedright
parameters of the operator problem
\end{minipage} \\
\midrule\noalign{}
\endhead
\bottomrule\noalign{}
\endlastfoot
fractured-well transients & 1: multi-fractured horizontal well, constant rate & parabolic & single-phase flow, well testing & 4 finite-conductivity fractures (\(C_{fD}\) ≈ 3×10\(^{4}\)); well and fracture singularities; 6 decades of time & log \(C_{fD}\), number of fractures \\
& 2: stress-sensitive fractures, constant bottomhole pressure & parabolic, nonlinear & single-phase flow, with stress-dependent properties (as in flow with geomechanics) & 10 fractures whose conductivity falls with drawdown; rate over 1--6000 d & log \(d_{fi}\), log β \\
& 3: composite reservoir (layouts A, B, B-low) & parabolic, heterogeneous & single-phase flow, well testing & two permeability zones (contrast 10 or 0.1); kernel known only in Laplace space & log \(k_{2}\)/\(k_{1}\), log \(C_{fD}\) \\
two-phase displacement & 4: Buckley--Leverett & hyperbolic, with shock and rarefaction & multiphase flow & non-convex fractional flow, moving saturation shock & log viscosity ratio, Corey exponents \(n_{w}\), \(n_{o}\) \\
poroelastic consolidation & 5a: Terzaghi; 5b: Mandel & coupled elliptic--parabolic & flow coupled with geomechanics & displacement--pressure coupling; early-time boundary layer; Mandel's non-monotonic centre pressure (Mandel--Cryer effect) & drained and undrained Poisson's ratios, consolidation time scale \\
\end{longtable}

Cases 1--3 come from the semi-analytical literature on fractured wells \citep{yao2013modeling, yao2019modeling,
yao2013semi, yao2013semib, yao2020production}; their geometries, settings and parameter ranges are in Table S1a,
and those of Cases 4--5 in Table S1b. The operator problems have one to three physical parameters. This keeps the
exact or semi-analytical references affordable over the whole parameter range, so that every method can be scored
against a verified solution, and it makes the classical reduced-order surrogate a strong competitor;
Section~\ref{sec:cs-limits} discusses what this choice means for problems with many parameters.
Table~\ref{tab:case-positions} shows which positions each family tests, and why.

\begin{longtable}{@{}
  >{\raggedright\arraybackslash}p{(\columnwidth - 4\tabcolsep) * \real{0.24}}
  >{\raggedright\arraybackslash}p{(\columnwidth - 4\tabcolsep) * \real{0.14}}
  >{\raggedright\arraybackslash}p{(\columnwidth - 4\tabcolsep) * \real{0.62}}@{}}
\caption{What each family tests.}\label{tab:case-positions}\tabularnewline
\toprule\noalign{}
family & positions & why this family tests them \\
\midrule\noalign{}
\endfirsthead
\toprule\noalign{}
family & positions & why this family tests them \\
\midrule\noalign{}
\endhead
\bottomrule\noalign{}
\endlastfoot
fractured-well transients (Cases 1--3) & P1, P2, P4 (also P3, P5) & semi-analytical solutions make the classical
baseline strong and cheap (P1); diffusion-dominated solutions favour reduced bases built from the same data (P2);
the log-derivative is what the engineer reads, and a verified reference can be set against a faulty one (P4) \\
two-phase displacement (Case 4) & P2, P3, P5 & a moving shock defeats a linear reduced basis (P2) and is the
documented failure of strong-form physics-informed networks (P3, P5) \\
poroelastic consolidation (Cases 5a, 5b) & P2, P3, P5 & diffusion-dominated fields test the same-data comparison
again (P2); a thin early-time front and two-way coupling test physics-only and coupled training (P3, P5) \\
\end{longtable}

\hypertarget{outputs-and-accuracy-measures}{%
\subsubsection{Outputs and accuracy measures}\label{sec:cs-measures}}

The outputs and accuracy measures were chosen per family for what an engineer reads. In Cases 1--3 the output is
the wellbore curve on 100 log-spaced times (dimensionless pressure \(p_{D}\)(\(t_{D}\)), or the rate q(t) in Case
2). It is scored by the pointwise relative error (median and maximum), the relative L2 error, the maximum error of
the log-derivative d ln y / d ln t, and three fluctuation measures: excess total variation of the log-slope,
monotonicity violations, and extra curvature-sign changes of the log-slope. The log-slope is taken by central
differences in ln t (two points dropped at each end). A curvature-sign change is counted only where the second
difference exceeds τ = 10\(^{-4}\) times the local log-slope, a level above the reference's own discretisation
noise (≤ 1.3×10\(^{-5}\)) and below its physical curvature (median 5×10\(^{-4}\)); ``extra'' is the method's count
minus the reference's. In Case 4 the output is the saturation profile at six times (0.1--1.2 pore volumes
injected), as cell averages on 200 cells, scored by the L1 profile error (the standard norm with a shock) and the
front-position error. In Case 5 it is the pressure field p/p\(_{0}\) on 101 nodes × 21 times, scored by its
maximum error, the pressure at the no-flow end (the Terzaghi base or the Mandel centre), the settlement and, for
Mandel, the Mandel--Cryer peak.

\hypertarget{reference-solutions-and-their-verification}{%
\subsubsection{Reference solutions and their verification}\label{reference-solutions-and-their-verification}}

Every reference was checked against independent solutions before any method was scored
(Table~\ref{tab:verification}). This step changed the study: our first Case 2 reference was wrong by about a factor
of nine (Section~\ref{c6-unverified-references-distort-the-ranking}).

\begin{longtable}{@{}
  >{\raggedright\arraybackslash}p{(\columnwidth - 4\tabcolsep) * \real{0.0492}}
  >{\raggedright\arraybackslash}p{(\columnwidth - 4\tabcolsep) * \real{0.4754}}
  >{\raggedright\arraybackslash}p{(\columnwidth - 4\tabcolsep) * \real{0.4754}}@{}}
\caption{Verification of the references.}\label{tab:verification}\tabularnewline
\toprule\noalign{}
\begin{minipage}[b]{\linewidth}\raggedright
case
\end{minipage} & \begin{minipage}[b]{\linewidth}\raggedright
reference
\end{minipage} & \begin{minipage}[b]{\linewidth}\raggedright
independent checks
\end{minipage} \\
\midrule\noalign{}
\endfirsthead
\toprule\noalign{}
\begin{minipage}[b]{\linewidth}\raggedright
case
\end{minipage} & \begin{minipage}[b]{\linewidth}\raggedright
reference
\end{minipage} & \begin{minipage}[b]{\linewidth}\raggedright
independent checks
\end{minipage} \\
\midrule\noalign{}
\endhead
\bottomrule\noalign{}
\endlastfoot
1 & semi-analytical (SA): Laplace-domain source functions, tip-clustered segments, Stehfest inversion & early-time linear-flow limit; material balance 1.000001; Stehfest vs exact time-domain integral ≤ 5×10\(^{-5}\); three-grid 2-D finite volume with Richardson extrapolation ≤ 0.58 \% for \(t_{D}\) ≥ 0.1 \\
2 & SA: time-domain Green's-function convolution, Kirchhoff transform, Newton per step, Richardson in steps and segments & linear limit vs exact Laplace solution 1.1×10\(^{-4}\); material balance within 0.2 \%; nonlinear 2-D finite volume, extrapolated: ≤ 0.05 \% to 1000 d, ≤ 0.17 \% after \\
3 & SA: exact layered Laplace-domain Green's function, near-field kernel, Richardson over 80/160 segments & independent FDM and FVM bracket the SA (FDM ≤ SA ≤ FVM at every time); segment error 1.4--4.6×10\(^{-5}\) \\
4 & exact entropy solution (Welge tangent, rarefaction x/t = f′(S)) & textbook shock saturation S* = 1/√2 (R = 1, n = 2) to 10\(^{-12}\); tangent condition 10\(^{-15}\); mass balance ≤ 2×10\(^{-5}\); admissible (entropy) shock; at the reference point and box corners \\
5 & exact series solutions \citep{terzaghi1923berechnung, mandel1953consolidation} of one non-local diffusion equation & series vs numerically inverted Laplace-domain solution ≤ 1.5×10\(^{-12}\); Terzaghi vs short-time erfc series ≤ 2×10\(^{-15}\); term-wise PDE residual ≤ 1.5×10\(^{-15}\); short-time asymptote; at the reference point and box corners \\
\end{longtable}

\hypertarget{methods}{%
\subsubsection{Methods and protocol}\label{methods}}

Ten established methods, in four families, were compared (Table~\ref{tab:methods}). None is new; each is
implemented as its literature describes, and tuned only on data or controls that exclude the test set
\citep{mcgreivy2024weak}. Because the inputs are one to three scalar parameters, broadcast over the output grid
(Supplementary S4), the FNO is used here as a parametric regressor; the operators' defining use, a function input
such as a permeability field, is not tested (Section~\ref{sec:cs-limits}). Tuning effort was not equal: POD+RBF had
its number of modes, kernel and smoothing chosen on a validation split, whereas the FNO and DeepONet were trained in
one fixed configuration, checked only for capacity by doubling the FNO's width (Supplementary S4). The neural
operators are therefore default-configured, and tuned operators may do better than reported here.

\begin{longtable}{@{}
  >{\raggedright\arraybackslash}p{(\columnwidth - 8\tabcolsep) * \real{0.1186}}
  >{\raggedright\arraybackslash}p{(\columnwidth - 8\tabcolsep) * \real{0.1695}}
  >{\raggedright\arraybackslash}p{(\columnwidth - 8\tabcolsep) * \real{0.2373}}
  >{\raggedright\arraybackslash}p{(\columnwidth - 8\tabcolsep) * \real{0.2373}}
  >{\raggedright\arraybackslash}p{(\columnwidth - 8\tabcolsep) * \real{0.2373}}@{}}
\caption{Methods.}\label{tab:methods}\tabularnewline
\toprule\noalign{}
\begin{minipage}[b]{\linewidth}\raggedright
family
\end{minipage} & \begin{minipage}[b]{\linewidth}\raggedright
method
\end{minipage} & \begin{minipage}[b]{\linewidth}\raggedright
Cases 1--3
\end{minipage} & \begin{minipage}[b]{\linewidth}\raggedright
Case 4
\end{minipage} & \begin{minipage}[b]{\linewidth}\raggedright
Case 5
\end{minipage} \\
\midrule\noalign{}
\endfirsthead
\toprule\noalign{}
\begin{minipage}[b]{\linewidth}\raggedright
family
\end{minipage} & \begin{minipage}[b]{\linewidth}\raggedright
method
\end{minipage} & \begin{minipage}[b]{\linewidth}\raggedright
Cases 1--3
\end{minipage} & \begin{minipage}[b]{\linewidth}\raggedright
Case 4
\end{minipage} & \begin{minipage}[b]{\linewidth}\raggedright
Case 5
\end{minipage} \\
\midrule\noalign{}
\endhead
\bottomrule\noalign{}
\endlastfoot
classical solvers & analytical / semi-analytical & SA at the training-data resolution & exact solution & exact series \\
& grid solvers, 3 resolutions (0.5×, 1×, 2×) & FDM, FVM, FEM (Case 2: FDM, FEM) & first-order upwind and second-order MUSCL finite volumes (100/200/400 cells) & FEM (coupled displacement--pressure, P2/P1) and FVM (pressure form), 50/100/200 elements \\
& boundary-integral direct solve & BIE direct (the SA's equations marched in time) & --- & --- \\
classical surrogate & POD + RBF & on the SA training curves & on the exact training profiles & on the exact training fields \\
data-driven neural operators & FNO, DeepONet & same training data as POD+RBF & same & same \\
physics-informed networks & standard PINN & strong form, XPINN domain decomposition, physics only & strong form, without and with vanishing viscosity (ε = 0, 0.0025, 0.01) & coupled (displacement and pressure) and pressure-only forms \\
& standard physics-informed operator & PI-DeepONet: strong-form residual plus the same training data & same & same (pressure form) \\
\end{longtable}

All runs were made on one machine, one job at a time (Intel i7-12700K with 12 cores, NVIDIA RTX 3090, 125 GB), with
the same software throughout (507 runs in five batches; the environment was checked identical before each batch).
Classical solvers ran on the CPU and networks on the GPU, as each is normally used \citep{grossmann2024physics}.
Cheap classical solves were repeated three times (median), and the learned methods were trained with three seeds,
with the worst seed reported for maximum errors. POD+RBF, FNO, DeepONet and PI-DeepONet share the training samples
and the held-out split; scores are on held-out parameters (Cases 4--5: 100 test samples) or at the reference point
(Cases 1--3). Costs are measured per query (one new curve or field; for a PINN this includes training, since each
new parameter set needs a new run) and offline (training data, operators and training), each from scratch, with
GPU energy from the board sensor. The neural operators and PI-DeepONet were trained for 20 000 Adam steps, and the
standard PINN for 50 000 Adam steps plus 1000 L-BFGS iterations in Cases 1--3 and 20 000 in Cases 4--5. In the
figures, colour encodes the method family: blue for classical methods (SA or exact solution, grid solvers, BIE and
the POD+RBF reduced-order surrogate), green for data-driven neural operators and orange for the standard
physics-informed networks; marker or line style separates the methods within a family.

\hypertarget{cs-wells}{%
\subsection{Fractured-well transients (Cases 1--3)}\label{sec:cs-wells}}

This family tests the positions where the classical competitor is strongest. More than half of the audited studies
compare with no classical solver, none compares with an efficient one at equal accuracy, and fewer than one
speed-up claim in ten counts the training (Section~\ref{baselines-and-fair-comparison-rq2-rq3}); no audited study compares a
learned surrogate with a classical one built from the same simulations (Section~\ref{sec:same-data}); and more than
nine in ten score their methods against an unverified reference, mostly with average errors
(Section~\ref{references-and-their-verification}). The claims tested here are that PINNs are efficient, mesh-free
solvers and that AI gives large speed-ups (P1), that neural operators are accurate, fast surrogates that pay off in
many-query tasks (P2), and, as our own questions, what average errors hide and what an unverified reference does to
a ranking of methods (P4).

\hypertarget{c1-pinns-are-mesh-free-and-efficient-solvers-solvers-at-equal-accuracy}{%
\subsubsection{Solvers at equal accuracy}\label{c1-pinns-are-mesh-free-and-efficient-solvers-solvers-at-equal-accuracy}}

\begin{figure}[!tbp]
\centering
\includegraphics[width=\textwidth]{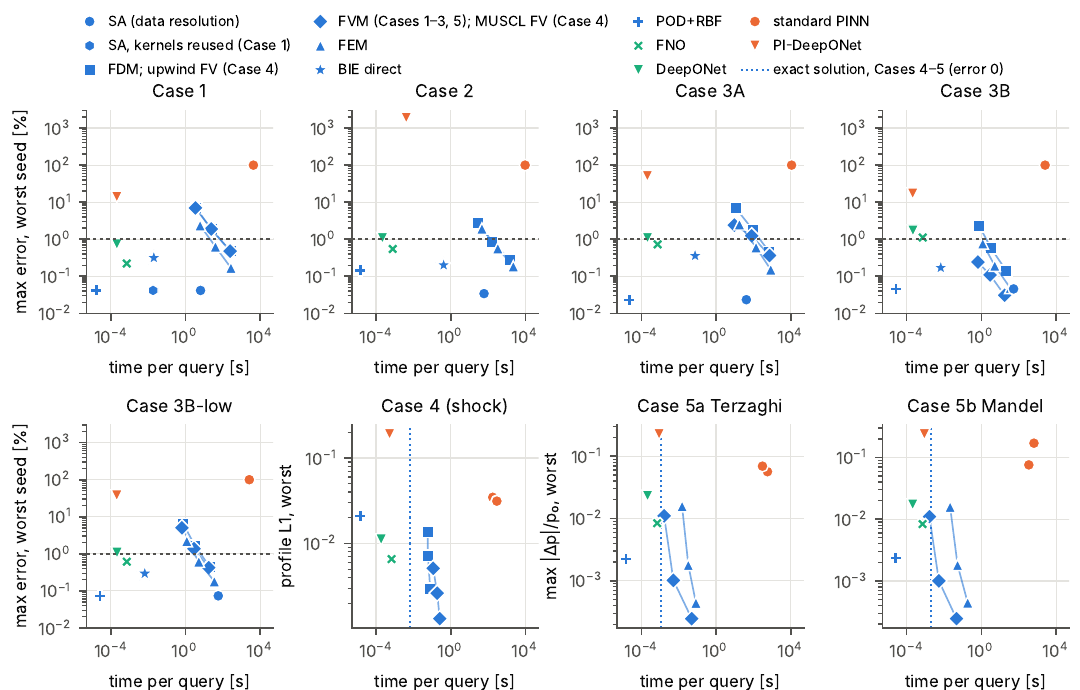}
\caption{Cost per query against worst-seed error, all families. Cases 1--3: maximum relative error (\%), with the 1 \% target dashed. Case 4: profile L1 error. Cases 5a--5b: maximum \textbar Δp\textbar/p$_{0}$ over the space--time grid. Both are for the worst test sample. The exact solution of Cases 4--5 (error 0) is marked by its cost per query (dotted). Grid solvers are joined across resolutions. Case 1 also shows the SA with its Laplace-domain kernels reused across queries (hexagon): 18 ms per query at the SA's accuracy. For the standard PINN, the time per query is its training time and the error is at the reference point. Learned surrogates are cheap per query. This plot leaves out their offline cost; Figs.~\ref{fig:7}--\ref{fig:8} add it.}
\label{fig:6}
\end{figure}

For a single forward solve, the question is which method reaches a given accuracy at the lowest cost.
Fig.~\ref{fig:5} shows the solutions at the reference point and Fig.~\ref{fig:6} the cost of each method against its
error; Table~\ref{tab:accuracy} gives the errors.

\begin{longtable}{@{}
  >{\raggedright\arraybackslash}p{(\columnwidth - 10\tabcolsep) * \real{0.1803}}
  >{\raggedright\arraybackslash}p{(\columnwidth - 10\tabcolsep) * \real{0.1967}}
  >{\raggedright\arraybackslash}p{(\columnwidth - 10\tabcolsep) * \real{0.1639}}
  >{\raggedright\arraybackslash}p{(\columnwidth - 10\tabcolsep) * \real{0.1475}}
  >{\raggedright\arraybackslash}p{(\columnwidth - 10\tabcolsep) * \real{0.1475}}
  >{\raggedright\arraybackslash}p{(\columnwidth - 10\tabcolsep) * \real{0.1639}}@{}}
\caption{Accuracy and fluctuation, Cases 1--3 (maximum relative error against the verified SA; learned methods: mean over seeds / worst seed; in brackets, extra curvature-sign changes of the log-slope at τ = 10\(^{-4}\), worst seed).}\label{tab:accuracy}\tabularnewline
\toprule\noalign{}
\begin{minipage}[b]{\linewidth}\raggedright
\end{minipage} & \begin{minipage}[b]{\linewidth}\raggedright
Case 1
\end{minipage} & \begin{minipage}[b]{\linewidth}\raggedright
Case 2
\end{minipage} & \begin{minipage}[b]{\linewidth}\raggedright
Case 3A
\end{minipage} & \begin{minipage}[b]{\linewidth}\raggedright
Case 3B
\end{minipage} & \begin{minipage}[b]{\linewidth}\raggedright
Case 3B-low
\end{minipage} \\
\midrule\noalign{}
\endfirsthead
\toprule\noalign{}
\begin{minipage}[b]{\linewidth}\raggedright
\end{minipage} & \begin{minipage}[b]{\linewidth}\raggedright
Case 1
\end{minipage} & \begin{minipage}[b]{\linewidth}\raggedright
Case 2
\end{minipage} & \begin{minipage}[b]{\linewidth}\raggedright
Case 3A
\end{minipage} & \begin{minipage}[b]{\linewidth}\raggedright
Case 3B
\end{minipage} & \begin{minipage}[b]{\linewidth}\raggedright
Case 3B-low
\end{minipage} \\
\midrule\noalign{}
\endhead
\bottomrule\noalign{}
\endlastfoot
SA (data resolution) & 0.04 \% & 0.03 \% & 0.02 \% & 0.05 \% & 0.07 \% \\
best grid solver, 2× & FEM 0.17 \% & FEM 0.19 \% & FEM 0.15 \% & FVM 0.03 \% & FEM 0.18 \% \\
BIE direct & 0.31 \% & 0.20 \% & 0.36 \% & 0.17 \% & 0.29 \% \\
POD+RBF & 0.04 \% & 0.14 \% & 0.02 \% & 0.05 \% & 0.07 \% \\
FNO & 0.19 / 0.22 \% (4 flips) & 0.41 / 0.55 \% (17) & 0.68 / 0.73 \% (1) & 0.90 / 1.12 \% (4) & 0.43 / 0.61 \% (10) \\
DeepONet & 0.58 / 0.73 \% (1) & 0.80 / 1.07 \% (2) & 0.87 / 1.08 \% (0) & 1.51 / 1.70 \% (4) & 0.94 / 1.07 \% (2) \\
standard PINN & 98.6 / 99.9 \% & 100 / 100 \% & 99.9 / 99.9 \% & 99.8 / 100 \% & 99.9 / 100 \% \\
PI-DeepONet & 9.1 / 13.9 \% & 1170 / 1900 \% & 29 / 51 \% & 12 / 17 \% & 27 / 37 \% \\
\end{longtable}

No classical solver shows a monotonicity violation. The converged classical solvers (grid solvers at 2×, the BIE
direct solve) show no extra curvature-sign change. Coarse grids show up to 7, and in Case 2 the SA at training
resolution and POD+RBF built from it show 2. Table~\ref{tab:equal-accuracy} gives the cheapest setting of each
classical solver that reaches 0.5 \% maximum error.

\begin{longtable}{@{}
  >{\raggedright\arraybackslash}p{(\columnwidth - 10\tabcolsep) * \real{0.1639}}
  >{\raggedright\arraybackslash}p{(\columnwidth - 10\tabcolsep) * \real{0.4262}}
  >{\raggedright\arraybackslash}p{(\columnwidth - 10\tabcolsep) * \real{0.0984}}
  >{\raggedright\arraybackslash}p{(\columnwidth - 10\tabcolsep) * \real{0.0984}}
  >{\raggedright\arraybackslash}p{(\columnwidth - 10\tabcolsep) * \real{0.1148}}
  >{\raggedright\arraybackslash}p{(\columnwidth - 10\tabcolsep) * \real{0.0984}}@{}}
\caption{Classical solvers at equal accuracy, Cases 1--3: time per query of the cheapest setting of each solver that reaches 0.5 \% maximum error (resolution in brackets).}\label{tab:equal-accuracy}\tabularnewline
\toprule\noalign{}
\begin{minipage}[b]{\linewidth}\raggedright
\end{minipage} & \begin{minipage}[b]{\linewidth}\raggedright
Case 1
\end{minipage} & \begin{minipage}[b]{\linewidth}\raggedright
Case 2
\end{minipage} & \begin{minipage}[b]{\linewidth}\raggedright
Case 3A
\end{minipage} & \begin{minipage}[b]{\linewidth}\raggedright
Case 3B
\end{minipage} & \begin{minipage}[b]{\linewidth}\raggedright
Case 3B-low
\end{minipage} \\
\midrule\noalign{}
\endfirsthead
\toprule\noalign{}
\begin{minipage}[b]{\linewidth}\raggedright
\end{minipage} & \begin{minipage}[b]{\linewidth}\raggedright
Case 1
\end{minipage} & \begin{minipage}[b]{\linewidth}\raggedright
Case 2
\end{minipage} & \begin{minipage}[b]{\linewidth}\raggedright
Case 3A
\end{minipage} & \begin{minipage}[b]{\linewidth}\raggedright
Case 3B
\end{minipage} & \begin{minipage}[b]{\linewidth}\raggedright
Case 3B-low
\end{minipage} \\
\midrule\noalign{}
\endhead
\bottomrule\noalign{}
\endlastfoot
SA (data resolution) & 6.4 s; \textbf{0.018 s} with kernels reused (7.6 s setup) & 60 s & 42 s & 53 s & 57 s \\
FDM & 262 s (2×) & 1460 s (2×) & 719 s (2×) & 21 s (2×) & 21 s (2×) \\
FVM & 245 s (2×) & --- & 726 s (2×) & 0.65 s (0.5×) & 18 s (2×) \\
FEM & 271 s (2×) & 2230 s (2×) & 842 s (2×) & 5.2 s (1×) & 35 s (2×) \\
BIE direct & \textbf{0.020 s} & \textbf{0.42 s} & \textbf{0.075 s} & \textbf{0.0067 s} & \textbf{0.0066 s} \\
\end{longtable}

Among classical solvers, the cost to equal accuracy therefore spans five orders of magnitude. The direct
boundary-integral solve of the semi-analytical equations, used at its base resolution (its behaviour under
refinement is in Supplementary S3), is 100--12 000× faster than the grid solvers, and
150--9000× faster than the SA solved from scratch. How the SA is run matters as much. In Case 1 only the fracture
conductivity changes between queries, so the SA can reuse its Laplace-domain kernels: a query then takes 18 ms, as
fast as the BIE solve and more accurate. In Cases 2 and 3 the parameters enter a nonlinear time march or the kernel
itself, and no such reuse exists. A comparison against ``a numerical simulator'' without saying which one, at which
resolution and in which mode can therefore mean almost anything, and every comparison below uses the fastest
classical mode that is at least as accurate.

The standard PINN, by contrast, does not reach 1 \% in any case (time to 1 \% accuracy: never, in all 15 runs),
despite 0.7--3 h of training per case and a verified implementation (S2). Its failure mode is the documented one:
the √t diffusion fronts over six decades of time. Its adaptive loss weights diverge (to 10\(^{19}\)--10\(^{65}\)),
but they are not the cause: with fixed or capped weights, which cannot diverge, the same PINN still reaches only
65--99 \% (Table S2). As a solver it is 2×10\(^{4}\)--4×10\(^{5}\)× slower than the BIE direct solve and does not
reach its accuracy.

\emph{The claim that PINNs are efficient, mesh-free solvers does not hold} for these problems: the strong-form PINN
is neither efficient nor accurate, and the mesh-free argument is moot when an integral formulation removes the mesh
as well.

\hypertarget{c4-ai-gives-large-speed-ups-break-even-training-included}{%
\subsubsection{Break-even, training included}\label{c4-ai-gives-large-speed-ups-break-even-training-included}}

\begin{figure}[!tbp]
\centering
\includegraphics[width=\textwidth]{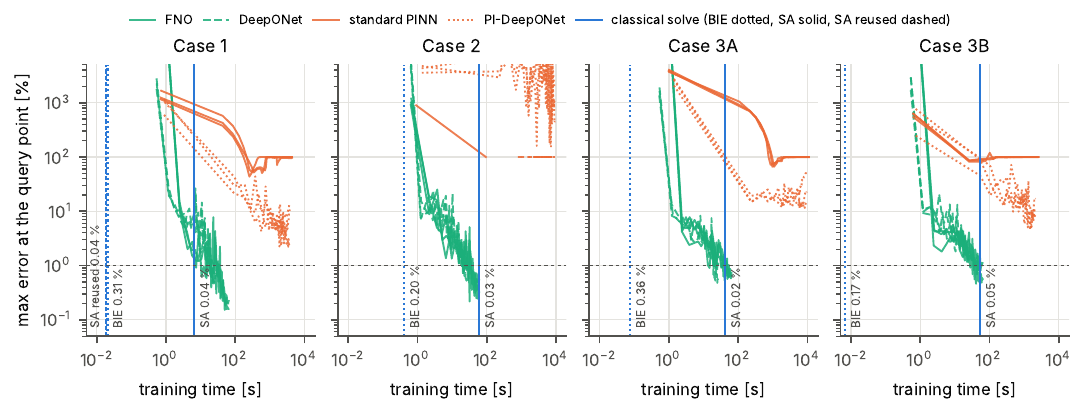}
\caption{Error at the reference point against training time (learned methods, Cases 1--3, three seeds). Vertical lines: the time of one classical solve (BIE dotted, SA solid; in Case 1 also the SA with its kernels reused, dashed), labelled with its error. FNO and DeepONet reach 1 \% only around or after the time of one SA solve, and long after one BIE solve. Their SA training data is not included here; Table~\ref{tab:cost} includes it. The standard PINN plateaus at 100 \%; PI-DeepONet ends between a few \% and several thousand \%. Case 3B-low is not shown: its operators are those trained for Case 3B.}
\label{fig:7}
\end{figure}

Fig.~\ref{fig:7} sets the training of each learned method against the time of one classical solve. Against the
converged reference solver solved from scratch (the comparison most papers make), every learned surrogate breaks
even quickly: POD+RBF after 1--23 queries, FNO and DeepONet after 1--23, PI-DeepONet after 4--126 (training and its
SA data included). In Case 1, where the converged SA can reuse its kernels (69 ms per query), the same surrogates
need 5×10\(^{2}\)--1.5×10\(^{3}\) queries (PI-DeepONet 6×10\(^{4}\)). Against the cheapest classical solver at
least as accurate, break-even comes much later (Table~\ref{tab:breakeven}).

\begin{longtable}{@{}
  >{\raggedright\arraybackslash}p{(\columnwidth - 4\tabcolsep) * \real{0.1167}}
  >{\raggedright\arraybackslash}p{(\columnwidth - 4\tabcolsep) * \real{0.4333}}
  >{\raggedright\arraybackslash}p{(\columnwidth - 4\tabcolsep) * \real{0.4500}}@{}}
\caption{Break-even against the cheapest classical solver at least as accurate, Cases 1--3 (training and its SA data included).}\label{tab:breakeven}\tabularnewline
\toprule\noalign{}
\begin{minipage}[b]{\linewidth}\raggedright
surrogate
\end{minipage} & \begin{minipage}[b]{\linewidth}\raggedright
break-even (queries)
\end{minipage} & \begin{minipage}[b]{\linewidth}\raggedright
the classical solver
\end{minipage} \\
\midrule\noalign{}
\endfirsthead
\toprule\noalign{}
\begin{minipage}[b]{\linewidth}\raggedright
surrogate
\end{minipage} & \begin{minipage}[b]{\linewidth}\raggedright
break-even (queries)
\end{minipage} & \begin{minipage}[b]{\linewidth}\raggedright
the classical solver
\end{minipage} \\
\midrule\noalign{}
\endhead
\bottomrule\noalign{}
\endlastfoot
POD+RBF & 1--77 (Cases 2--3); 3×10\(^{3}\) (Case 1) & SA or FVM; SA with kernels reused (Case 1) \\
FNO & 7×10\(^{3}\) (Case 1); 1.1×10\(^{4}\)--9×10\(^{4}\) (Cases 2--3) & SA with kernels reused (Case 1), BIE direct \\
DeepONet & 5×10\(^{3}\) -- 8×10\(^{4}\) & SA with kernels reused (Case 1), BIE direct \\
PI-DeepONet & 3×10\(^{4}\) -- 4×10\(^{5}\) & SA with kernels reused (Case 1), BIE direct \\
\end{longtable}

At equal runtime the picture is different. No classical solver answers a query as fast as the learned surrogates
(0.02 ms -- 4 ms against 6.6 ms for the fastest BIE solve), so at equal runtime the surrogates have no classical
competitor. This is the one comparison in which neural operators win outright, and it is only relevant once their
offline cost has been paid back. Energy points the other way: training on the GPU takes 3--9 kJ for DeepONet and
FNO, and 0.3--1.7 MJ for the standard PINN and PI-DeepONet per case and seed, 40--500 times more, for results that
miss the accuracy target. CPU energy could not be read on this machine (no RAPL access), so classical solvers are
compared by time only.

\emph{The size of the speed-up depends entirely on the baseline.} Per-query speed-ups of 10\(^{4}\)--10\(^{8}\)
against a converged simulator solved from scratch shrink to break-even points of 5×10\(^{3}\)--9×10\(^{4}\) queries
for FNO and DeepONet against the cheapest classical solver of equal accuracy (PI-DeepONet, which never reached the
accuracy target, 3×10\(^{4}\)--4×10\(^{5}\)), and to none against POD+RBF. Even
the reference solver can be a weak baseline: run with its kernels reused, the Case 1 SA moves every break-even up by
two to three orders of magnitude.

\hypertarget{c2-neural-operators-are-accurate-fast-surrogates-surrogates-on-the-same-data}{%
\subsubsection{Surrogates on the same data}\label{c2-neural-operators-are-accurate-fast-surrogates-surrogates-on-the-same-data}}

From the same SA training curves (Table~\ref{tab:accuracy}; per query and offline in Table~\ref{tab:cost}), POD+RBF
reproduces the SA at its training resolution: its interpolation error on held-out curves, median
10\(^{-8}\)--10\(^{-6}\), is below the SA's own discretisation error, although one Case 2 held-out sample at the
edge of the parameter box reaches 8.9 \%. The FNO is 4--31× less accurate than POD+RBF (worst seed), and DeepONet
7--46×. Doubling the FNO's width to 64 (and its parameters to 0.22--0.28 M) changes this little: 0.20--0.68 \%
worst seed, still 3.5--29× less accurate than POD+RBF, with 1--14 extra curvature-sign changes. Per query, POD+RBF
takes 15--26 µs, the FNO 0.7 ms and DeepONet 0.2 ms.

\begin{longtable}{@{}
  >{\raggedright\arraybackslash}p{(\columnwidth - 8\tabcolsep) * \real{0.3000}}
  >{\raggedright\arraybackslash}p{(\columnwidth - 8\tabcolsep) * \real{0.1833}}
  >{\raggedright\arraybackslash}p{(\columnwidth - 8\tabcolsep) * \real{0.1833}}
  >{\raggedright\arraybackslash}p{(\columnwidth - 8\tabcolsep) * \real{0.1333}}
  >{\raggedright\arraybackslash}p{(\columnwidth - 8\tabcolsep) * \real{0.2000}}@{}}
\caption{Cost, Cases 1--3 (per query: one curve; offline: SA training data plus training).}\label{tab:cost}\tabularnewline
\toprule\noalign{}
\begin{minipage}[b]{\linewidth}\raggedright
\end{minipage} & \begin{minipage}[b]{\linewidth}\raggedright
per query
\end{minipage} & \begin{minipage}[b]{\linewidth}\raggedright
offline
\end{minipage} & \begin{minipage}[b]{\linewidth}\raggedright
peak GPU memory
\end{minipage} & \begin{minipage}[b]{\linewidth}\raggedright
training energy (GPU)
\end{minipage} \\
\midrule\noalign{}
\endfirsthead
\toprule\noalign{}
\begin{minipage}[b]{\linewidth}\raggedright
\end{minipage} & \begin{minipage}[b]{\linewidth}\raggedright
per query
\end{minipage} & \begin{minipage}[b]{\linewidth}\raggedright
offline
\end{minipage} & \begin{minipage}[b]{\linewidth}\raggedright
peak GPU memory
\end{minipage} & \begin{minipage}[b]{\linewidth}\raggedright
training energy (GPU)
\end{minipage} \\
\midrule\noalign{}
\endhead
\bottomrule\noalign{}
\endlastfoot
SA (data resolution) & 6--60 s & --- & --- & --- \\
SA, kernels reused (Case 1 only) & 18 ms & 7.6 s (kernels) & --- & --- \\
grid solvers, 2× & 17--2230 s & --- & --- & --- \\
BIE direct & 0.007--0.42 s & 7--95 s (operator) & --- & --- \\
POD+RBF & 15--26 µs & 1--77 min (SA data) & --- & --- \\
FNO & 0.7 ms & SA data + 1 min & 31--59 MB & 8.5--9.4 kJ \\
DeepONet & 0.2 ms & SA data + 0.5 min & 20 MB & 3.2--3.3 kJ \\
standard PINN & 0.7--3.0 h (training) & --- & 0.17--0.62 GB & 0.41--1.7 MJ \\
PI-DeepONet & 0.2--4 ms & SA data + 0.75--3.9 h & 0.12--0.42 GB & 0.33--1.5 MJ \\
\end{longtable}

For these diffusion-dominated problems the classical reduced-order surrogate therefore wins on the same data: it is
more accurate than every neural operator, as configured here, and faster per query. This is the weak-baseline finding of McGreivy and
Hakim \citep{mcgreivy2024weak}, here for porous-media flow: a neural operator compared only with a slow simulator,
and not with a reduced-order model built from the same simulations, looks better than it is.

\hypertarget{c7-the-many-query-task-a-type-curve-library}{%
\subsubsection{The many-query task: a type-curve library}\label{c7-the-many-query-task-a-type-curve-library}}

\begin{figure}[!tbp]
\centering
\includegraphics[width=\textwidth]{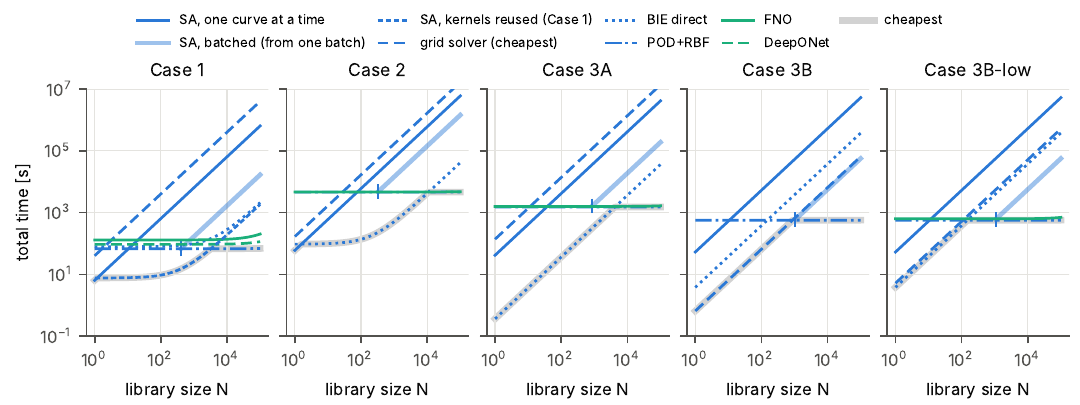}
\caption{Total time to build a library of N type curves, against N (methods meeting ≤ 1 \% worst-seed error; Table~\ref{tab:library}). Offline costs include the SA training data. The best grid solver is shown as one curve. SA is shown two ways: one curve at a time, and batched (pale) from one full batch upward. In Case 1 a third: one process with its kernels reused (dashed), the cheapest option up to about 10$^{3}$ curves. In Case 3 the BIE operator cost is amortised per contrast. The grey band is the cheapest option. It is a classical solver (SA or BIE) up to about 10--10$^{4}$ curves, depending on the case, and POD+RBF beyond; it is never a neural operator.}
\label{fig:9}
\end{figure}

A practical many-query task in well testing is to build a library of N type curves over a parameter range, for
matching (Fig.~\ref{fig:9}). For each method that meets the accuracy target (worst seed), the total time is its
offline cost plus N times its cost per curve. In batched use, the SA reuses every parameter-independent kernel
across curves: its cost per curve is 4--93× lower than for a single query (0.17 s in Case 1, 14 s in Case 2, 1.9 s
in Case 3A and 0.57 s in Case 3B, against 6--60 s; measured on the benchmark's pools with 12 workers). Timed as one
process with its kernels reused, a Case 1 curve costs 18 ms after a 7.6 s setup. In Case 3 the BIE operator depends
on the contrast and is rebuilt per contrast. Table~\ref{tab:library} gives the cheapest route to a library of each
size.

\begin{longtable}{@{}
  >{\raggedright\arraybackslash}p{(\columnwidth - 10\tabcolsep) * \real{0.0833}}
  >{\raggedright\arraybackslash}p{(\columnwidth - 10\tabcolsep) * \real{0.2500}}
  >{\raggedright\arraybackslash}p{(\columnwidth - 10\tabcolsep) * \real{0.1500}}
  >{\raggedright\arraybackslash}p{(\columnwidth - 10\tabcolsep) * \real{0.1500}}
  >{\raggedright\arraybackslash}p{(\columnwidth - 10\tabcolsep) * \real{0.1833}}
  >{\raggedright\arraybackslash}p{(\columnwidth - 10\tabcolsep) * \real{0.1833}}@{}}
\caption{The cheapest way to a type-curve library at ≤ 1 \% maximum error (total wall-clock time).}\label{tab:library}\tabularnewline
\toprule\noalign{}
\begin{minipage}[b]{\linewidth}\raggedright
N curves
\end{minipage} & \begin{minipage}[b]{\linewidth}\raggedright
Case 1
\end{minipage} & \begin{minipage}[b]{\linewidth}\raggedright
Case 2
\end{minipage} & \begin{minipage}[b]{\linewidth}\raggedright
Case 3A
\end{minipage} & \begin{minipage}[b]{\linewidth}\raggedright
Case 3B
\end{minipage} & \begin{minipage}[b]{\linewidth}\raggedright
Case 3B-low
\end{minipage} \\
\midrule\noalign{}
\endfirsthead
\toprule\noalign{}
\begin{minipage}[b]{\linewidth}\raggedright
N curves
\end{minipage} & \begin{minipage}[b]{\linewidth}\raggedright
Case 1
\end{minipage} & \begin{minipage}[b]{\linewidth}\raggedright
Case 2
\end{minipage} & \begin{minipage}[b]{\linewidth}\raggedright
Case 3A
\end{minipage} & \begin{minipage}[b]{\linewidth}\raggedright
Case 3B
\end{minipage} & \begin{minipage}[b]{\linewidth}\raggedright
Case 3B-low
\end{minipage} \\
\midrule\noalign{}
\endhead
\bottomrule\noalign{}
\endlastfoot
10 & SA, kernels reused, 7.8 s & BIE, 99 s & BIE, 3.6 s & FVM 0.5×, 6.5 s & BIE, 38 s \\
1000 & SA, kernels reused, 26 s & BIE, 510 s & BIE, 365 s & SA batched, 567 s & SA batched, 567 s \\
100 000 & POD+RBF, 69 s & POD+RBF, 77 min & POD+RBF, 25 min & POD+RBF, 9.5 min & POD+RBF, 9.5 min \\
\end{longtable}

The result is the same at ≤ 0.5 \%. No neural operator is the cheapest route to a type-curve library, at any
library size in any case: a classical solver is cheapest up to about 10\(^{3}\) curves (in Case 2 up to
10\(^{4}\)), and POD+RBF beyond. The neural operators' offline cost is the SA data plus training, the same data that
POD+RBF needs, and their lower accuracy then disqualifies them at the stricter target in several cases. Batching
also matters for fair accounting: timing a classical solver one query at a time overstates its many-query cost by
up to two orders of magnitude (350× for the Case 1 SA with its kernels reused).

\hypertarget{c5-what-solution-metrics-hide}{%
\subsubsection{What solution metrics hide}\label{c5-what-solution-metrics-hide}}

\begin{figure}[!tbp]
\centering
\includegraphics[width=\textwidth]{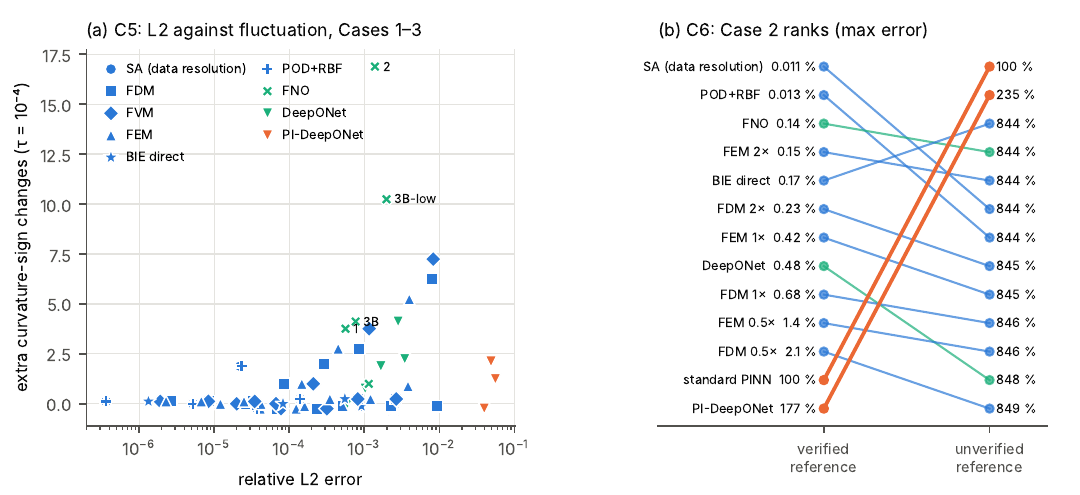}
\caption{Metrics and references. (a) Relative L2 error against extra curvature-sign changes of the log-slope (threshold τ = 10$^{-4}$, Section~\ref{sec:cs-measures}), for all methods below 50 \% error in Cases 1--3 (cases offset slightly in the vertical). Similar L2 can hide very different fluctuation. The FNO has 4--17 extra sign changes in four of the five variants of Cases 1--3 at L2 ≈ 10$^{-3}$. The BIE, at similar or larger L2, has none; coarse (0.5×) grids have up to 7. POD+RBF has no more than the SA it was trained on. (b) The Case 2 ranking by maximum error over 73--3650 d (Table~\ref{tab:reference}), against the verified reference (left) and the unverified reference (right). Against the unverified reference every correct method is about 845 \% off, with the order scrambled. The two failed physics-informed networks (orange) rise from last to first.}
\label{fig:8}
\end{figure}

Fig.~\ref{fig:8}a plots the L2 error against the fluctuation of the log-derivative. The rankings that different
metrics give agree to very different degrees (Table~\ref{tab:rank-agreement}).

\begin{longtable}{@{}
  >{\raggedright\arraybackslash}p{(\columnwidth - 10\tabcolsep) * \real{0.5517}}
  >{\raggedright\arraybackslash}p{(\columnwidth - 10\tabcolsep) * \real{0.0690}}
  >{\raggedright\arraybackslash}p{(\columnwidth - 10\tabcolsep) * \real{0.0690}}
  >{\raggedright\arraybackslash}p{(\columnwidth - 10\tabcolsep) * \real{0.0862}}
  >{\raggedright\arraybackslash}p{(\columnwidth - 10\tabcolsep) * \real{0.0862}}
  >{\raggedright\arraybackslash}p{(\columnwidth - 10\tabcolsep) * \real{0.1379}}@{}}
\caption{Rank agreement between metrics, Cases 1--3 (Spearman correlation of the rankings; methods with less than 50 \% error).}\label{tab:rank-agreement}\tabularnewline
\toprule\noalign{}
\begin{minipage}[b]{\linewidth}\raggedright
\end{minipage} & \begin{minipage}[b]{\linewidth}\raggedright
Case 1
\end{minipage} & \begin{minipage}[b]{\linewidth}\raggedright
Case 2
\end{minipage} & \begin{minipage}[b]{\linewidth}\raggedright
Case 3A
\end{minipage} & \begin{minipage}[b]{\linewidth}\raggedright
Case 3B
\end{minipage} & \begin{minipage}[b]{\linewidth}\raggedright
Case 3B-low
\end{minipage} \\
\midrule\noalign{}
\endfirsthead
\toprule\noalign{}
\begin{minipage}[b]{\linewidth}\raggedright
\end{minipage} & \begin{minipage}[b]{\linewidth}\raggedright
Case 1
\end{minipage} & \begin{minipage}[b]{\linewidth}\raggedright
Case 2
\end{minipage} & \begin{minipage}[b]{\linewidth}\raggedright
Case 3A
\end{minipage} & \begin{minipage}[b]{\linewidth}\raggedright
Case 3B
\end{minipage} & \begin{minipage}[b]{\linewidth}\raggedright
Case 3B-low
\end{minipage} \\
\midrule\noalign{}
\endhead
\bottomrule\noalign{}
\endlastfoot
relative L2 vs log-derivative error & 0.89 & 0.86 & 0.94 & 0.96 & 0.99 \\
relative L2 vs extra curvature-sign changes & 0.48 & −0.17 & 0.68 & 0.68 & 0.71 \\
relative L2 vs excess total variation & 0.62 & 0.65 & 0.92 & 0.86 & 0.87 \\
\end{longtable}

L2 and the derivative error broadly agree; L2 and fluctuation do not. The L2 ranking says little about whether a
curve is smooth enough to interpret, and in Case 2 the two rankings are unrelated. The FNO is the clearest case. By
relative L2 it is among the most accurate methods (5.6×10\(^{-4}\) in Case 1, below the BIE direct solve's
2.5×10\(^{-3}\)), yet its log-slope shows 4--17 extra curvature-sign changes in four of the five variants of Cases 1--3, where the
converged classical solvers show none. On a derivative plot these are spurious flow-regime transitions. The maximum
log-derivative error tells the same story: 0.8--2.9 \% for the FNO against 0.01--0.5 \% for the classical solvers.
Any well-test or rate-transient surrogate should therefore report the log-derivative error and a fluctuation
measure alongside L2 (Section~\ref{synthesis-decision-guide-and-reporting-checklist}).

\hypertarget{c6-unverified-references-distort-the-ranking}{%
\subsubsection{Unverified references distort the ranking}\label{c6-unverified-references-distort-the-ranking}}

Fig.~\ref{fig:8}b shows how the Case 2 ranking changes with the reference. Our first Case 2 reference, an SA built
from a mis-specified stress coupling (the whole fracture degraded by the full drawdown from the first instant), was
about 9.4× too low at 73 days and 6.6× too high at 10 years. It was found only by the verification of
Section~\ref{reference-solutions-and-their-verification}. The Case 2 methods scored against both references are
compared in Table~\ref{tab:reference}.

\begin{longtable}{@{}lll@{}}
\caption{Case 2 against the verified and the unverified reference (maximum relative error over 73--3650 d; rank among 13 method variants).}\label{tab:reference}\tabularnewline
\toprule\noalign{}
method & verified: error (rank) & unverified: error (rank) \\
\midrule\noalign{}
\endfirsthead
\toprule\noalign{}
method & verified: error (rank) & unverified: error (rank) \\
\midrule\noalign{}
\endhead
\bottomrule\noalign{}
\endlastfoot
SA (data resolution) & 0.011 \% (1) & 844 \% (6) \\
POD+RBF & 0.013 \% (2) & 844 \% (7) \\
FNO & 0.14 \% (3) & 844 \% (4) \\
FEM 2× & 0.15 \% (4) & 844 \% (5) \\
BIE direct & 0.17 \% (5) & 844 \% (3) \\
FDM 2× & 0.23 \% (6) & 845 \% (8) \\
FEM 1× & 0.42 \% (7) & 845 \% (9) \\
DeepONet & 0.48 \% (8) & 848 \% (12) \\
FDM 1× & 0.68 \% (9) & 846 \% (10) \\
FEM 0.5× & 1.4 \% (10) & 846 \% (11) \\
FDM 0.5× & 2.1 \% (11) & 849 \% (13) \\
standard PINN & 100 \% (12) & \textbf{100 \% (1)} \\
PI-DeepONet & 177 \% (13) & \textbf{235 \% (2)} \\
\end{longtable}

Against the unverified reference, every method that solves the problem correctly appears to be off by about
845 \%. The two methods that actually failed rank first and second, because their wrong answers happen to lie
closer to the wrong reference. The rankings are unrelated (Spearman correlation 0.10), so a study scored against
that reference would have drawn the opposite conclusion about which methods work. A data-driven surrogate trained on
the faulty reference would have matched it closely and appeared the most accurate method of all: an unverified
reference cannot tell a method that learned the wrong answer from one that solves the problem. This is a single
illustration, from a specification error of about a factor of nine; it shows what an unverified reference can do,
not how often realistic, smaller reference errors reorder methods.

\emph{Every benchmark reference needs an independent check before use}
(Section~\ref{synthesis-decision-guide-and-reporting-checklist}): a limit, a conservation law and an independent
solver.

\hypertarget{what-the-well-transients-show}{%
\subsubsection{What the well transients show}\label{sec:cs-wells-summary}}

On the problems where the classical competitor is strongest, no learned method was the best choice. Against the
cheapest classical solver at equal accuracy, with training and data counted, the neural operators needed thousands
of queries or more to break even, and the standard PINN never reached the accuracy target (P1). From the same data,
the classical reduced-order surrogate was more accurate and faster than every neural operator, and no neural
operator was the cheapest route to a type-curve library at any size (P2). The two evaluation failures compound: the
FNO looks best by L2 while its derivative shows spurious flow regimes, and a grossly wrong reference reversed the ranking (P4). The physics-informed methods fared worst, the standard PINN at 99--100 \% error and PI-DeepONet at
13.9--1900 \%; Section~\ref{which-review-claims-hold} reads these results with those of the other families (P3, P5).

\hypertarget{cs-shock}{%
\subsection{Two-phase displacement with a shock (Case 4)}\label{sec:cs-shock}}

Buckley--Leverett displacement is the problem on which physics-informed networks have been tested most, and 17 of
the 23 audited studies of hyperbolic problems use PINNs (Sections~\ref{sec:pinn-family} and~\ref{multiphase-flow}).
This family tests whether the ranking of surrogates found for the well transients survives a moving shock (P2), and
the claims that physics constraints improve accuracy (P3) and that PINNs fail on shocks (P5). Fig.~\ref{fig:5}
(bottom left) shows the profiles at the reference point.

\subsubsection{Surrogates on the same data}\label{sec:cs-shock-surrogates}

The first question is whether the ranking of the surrogates found for the well transients survives a
moving shock. Table~\ref{tab:case4} gives the profile L1 error over 100 held-out
parameter sets and the worst front-position error.

\begin{longtable}{@{}
  >{\raggedright\arraybackslash}p{(\columnwidth - 8\tabcolsep) * \real{0.3279}}
  >{\raggedright\arraybackslash}p{(\columnwidth - 8\tabcolsep) * \real{0.3279}}
  >{\raggedright\arraybackslash}p{(\columnwidth - 8\tabcolsep) * \real{0.1639}}
  >{\raggedright\arraybackslash}p{(\columnwidth - 8\tabcolsep) * \real{0.1148}}
  >{\raggedright\arraybackslash}p{(\columnwidth - 8\tabcolsep) * \real{0.0656}}@{}}
\caption{Case 4 (shock): profile L1 error over 100 held-out parameter sets (mean, worst sample), worst front-position error and cost.}\label{tab:case4}\tabularnewline
\toprule\noalign{}
\begin{minipage}[b]{\linewidth}\raggedright
\end{minipage} & \begin{minipage}[b]{\linewidth}\raggedright
profile L1, mean (worst)
\end{minipage} & \begin{minipage}[b]{\linewidth}\raggedright
front error, worst
\end{minipage} & \begin{minipage}[b]{\linewidth}\raggedright
per query
\end{minipage} & \begin{minipage}[b]{\linewidth}\raggedright
offline
\end{minipage} \\
\midrule\noalign{}
\endfirsthead
\toprule\noalign{}
\begin{minipage}[b]{\linewidth}\raggedright
\end{minipage} & \begin{minipage}[b]{\linewidth}\raggedright
profile L1, mean (worst)
\end{minipage} & \begin{minipage}[b]{\linewidth}\raggedright
front error, worst
\end{minipage} & \begin{minipage}[b]{\linewidth}\raggedright
per query
\end{minipage} & \begin{minipage}[b]{\linewidth}\raggedright
offline
\end{minipage} \\
\midrule\noalign{}
\endhead
\bottomrule\noalign{}
\endlastfoot
MUSCL finite volume, 200 / 400 cells & 1.4×10\(^{-3}\) / 6.9×10\(^{-4}\) (2.6 / 1.3×10\(^{-3}\)) & 1.0 / 0.57 \% & 0.19 / 0.26 s & --- \\
upwind finite volume, 400 cells & 1.7×10\(^{-3}\) (3.0×10\(^{-3}\)) & 1.0 \% & 0.08 s & --- \\
POD+RBF & 1.1×10\(^{-2}\) (2.1×10\(^{-2}\)) & 12.5 \% & 0.01 ms & 14 s \\
FNO & \textbf{1.7×10\(^{-3}\)} (6.6×10\(^{-3}\)) & 4.5 \% & 0.7 ms & 61 s \\
DeepONet & 6.7×10\(^{-3}\) (1.1×10\(^{-2}\)) & 9.5 \% & 0.2 ms & 33 s \\
PI-DeepONet & 8.0×10\(^{-2}\) (1.9×10\(^{-1}\)) & 50 \% & 0.5 ms & 18 min \\
\end{longtable}

With a shock, the ranking of the well transients reverses. The linear reduced basis cannot represent a moving
discontinuity: POD+RBF is 6.5× less accurate than the FNO and misplaces the front by up to 12.5 \%. The FNO
approaches MUSCL on 200 cells in mean L1 (1.7 against 1.4×10\(^{-3}\)), at 0.7 ms against 0.19 s per query, but
its worst front error (4.5 \%) is 4.5× MUSCL's.

\subsubsection{Physics-informed networks at the shock}\label{sec:cs-shock-pinn}

The documented shock failure is confirmed
(\citep{fuks2020limitations}; Abbasi et al. \citep{abbasi2025challenges} review and benchmark the remedies on the
Buckley--Leverett problem). Without diffusion the PINN places the front wrongly in every seed, by 21 \%
(Table~\ref{tab:pinn}); vanishing viscosity (ε = 0.01) corrects the front position to 5--6 \% but the profile error
stays at 3×10\(^{-2}\), 20 times MUSCL's, and the outcome at ε = 0.0025 depends on the seed. Adding the strong-form
residual to the data does not help either: PI-DeepONet, trained on the same data as DeepONet, misplaces the front by
50 \%, and its profile error is about 12 times larger (8.0×10\(^{-2}\) against 6.7×10\(^{-3}\)).

\subsubsection{What Case 4 shows}\label{sec:cs-shock-summary}

A moving shock is the regime in which a learned operator can beat the classical
reduced-order surrogate, because a linear basis cannot follow the front. It is not a regime in which it beats a
good grid solver, which remains more accurate at the front for a fraction of a second per query. Strong-form
physics fails at the shock, whether it is used alone or added to data.

\hypertarget{cs-consolidation}{%
\subsection{Poroelastic consolidation (Case 5)}\label{sec:cs-consolidation}}

Flow coupled with geomechanics is the least verified class of the review
(Section~\ref{flow-coupled-with-geomechanics}), and coupled physics is reported to be hard for simultaneous
training \citep{haghighat2022physics}. Terzaghi (Case 5a) and Mandel (Case 5b) consolidation test the same-data
comparison again, on a problem that is diffusion-dominated but coupled (P2), and the physics-informed networks on a
thin early-time front and two-way coupling (P3, P5). Fig.~\ref{fig:5} (bottom middle and right) shows the solutions
at the reference point.

\subsubsection{Surrogates on the same data}\label{sec:cs-consolidation-surrogates}

Consolidation repeats the same-data comparison on a problem that is coupled but, like the well transients,
diffusion-dominated. Table~\ref{tab:case5} gives the maximum error of p/p\(_{0}\) over the
space--time grid for 100 held-out parameter sets.

\begin{longtable}{@{}
  >{\raggedright\arraybackslash}p{(\columnwidth - 8\tabcolsep) * \real{0.2131}}
  >{\raggedright\arraybackslash}p{(\columnwidth - 8\tabcolsep) * \real{0.3279}}
  >{\raggedright\arraybackslash}p{(\columnwidth - 8\tabcolsep) * \real{0.2623}}
  >{\raggedright\arraybackslash}p{(\columnwidth - 8\tabcolsep) * \real{0.1148}}
  >{\raggedright\arraybackslash}p{(\columnwidth - 8\tabcolsep) * \real{0.0820}}@{}}
\caption{Case 5 (consolidation): maximum error of p/p\(_{0}\) over the space--time grid (mean, worst over 100 held-out parameter sets) and cost.}\label{tab:case5}\tabularnewline
\toprule\noalign{}
\begin{minipage}[b]{\linewidth}\raggedright
\end{minipage} & \begin{minipage}[b]{\linewidth}\raggedright
Terzaghi
\end{minipage} & \begin{minipage}[b]{\linewidth}\raggedright
Mandel
\end{minipage} & \begin{minipage}[b]{\linewidth}\raggedright
per query
\end{minipage} & \begin{minipage}[b]{\linewidth}\raggedright
offline
\end{minipage} \\
\midrule\noalign{}
\endfirsthead
\toprule\noalign{}
\begin{minipage}[b]{\linewidth}\raggedright
\end{minipage} & \begin{minipage}[b]{\linewidth}\raggedright
Terzaghi
\end{minipage} & \begin{minipage}[b]{\linewidth}\raggedright
Mandel
\end{minipage} & \begin{minipage}[b]{\linewidth}\raggedright
per query
\end{minipage} & \begin{minipage}[b]{\linewidth}\raggedright
offline
\end{minipage} \\
\midrule\noalign{}
\endhead
\bottomrule\noalign{}
\endlastfoot
FVM / FEM, 100 elements & 9.0×10\(^{-4}\) / 1.2×10\(^{-3}\) (worst 1.8×10\(^{-3}\)) & 9.0×10\(^{-4}\) / 1.2×10\(^{-3}\) (1.8×10\(^{-3}\)) & 5 / 33--53 ms & --- \\
POD+RBF & \textbf{3.2×10\(^{-4}\)} (2.3×10\(^{-3}\)) & \textbf{3.2×10\(^{-4}\)} (2.3×10\(^{-3}\)) & 0.02--0.03 ms & 2 s \\
FNO & 2.4×10\(^{-3}\) (8.4×10\(^{-3}\)) & 3.2×10\(^{-3}\) (8.4×10\(^{-3}\)) & 0.7 ms & 51 s \\
DeepONet & 7.0×10\(^{-3}\) (2.3×10\(^{-2}\)) & 6.2×10\(^{-3}\) (1.7×10\(^{-2}\)) & 0.2 ms & 21 s \\
PI-DeepONet & 0.18 (0.23) & 0.18 (0.24) & 0.9 ms & 19--23 min \\
\end{longtable}

As in the well transients, the classical reduced-order surrogate is the most accurate on the same data, 7--22×
more accurate than the neural operators in mean error and faster per query; in mean error it is also more accurate
than the grid solvers at 100 elements.

\subsubsection{Physics-informed networks}\label{sec:cs-consolidation-pinn}

Physics-only training fails at the early-time consolidation front near the
drained boundary, where the pressure-only PINN reaches its field maximum error of 6.5--8.3 \%
(Table~\ref{tab:pinn}). Away from the front it can be accurate: the pressure-only Mandel PINN resolves the
non-monotonic Mandel--Cryer peak to 0.1--0.25 \%. Coupled physics is harder for simultaneous training, as reported
for poroelasticity by Haghighat et al. \citep{haghighat2022physics}, who found simultaneous training unstable and
trained the coupled equations sequentially: the coupled Mandel PINN is 30--60× worse at the centre than the
pressure-only form of the same problem. PI-DeepONet, given both the data and the residual, ends at a mean field
maximum error of 0.18, against 6.2--7.0×10\(^{-3}\) for DeepONet trained on the same data alone.

\subsubsection{What Case 5 shows}\label{sec:cs-consolidation-summary}

Coupling does not change the ranking of the surrogates: the problem is
diffusion-dominated, and the classical reduced-order surrogate wins as it did for the well transients. What
coupling changes is the difficulty of physics-informed training, which suffers a further loss on top of the failure
at the thin front.

\hypertarget{which-review-claims-hold}{%
\subsection{What the cases show for the five positions}\label{which-review-claims-hold}}

Table~\ref{tab:summary} brings together, for each position, the evidence from the review, the claim of the
literature that the case studies tested, and the result on the verified benchmark. The subsections below read the
results across the families, position by position, and then state where they may not transfer.

\begin{longtable}{@{}
  >{\raggedright\arraybackslash}p{(\columnwidth - 6\tabcolsep) * \real{0.12}}
  >{\raggedright\arraybackslash}p{(\columnwidth - 6\tabcolsep) * \real{0.26}}
  >{\raggedright\arraybackslash}p{(\columnwidth - 6\tabcolsep) * \real{0.22}}
  >{\raggedright\arraybackslash}p{(\columnwidth - 6\tabcolsep) * \real{0.40}}@{}}
\caption{Positions, review evidence and case evidence.}\label{tab:summary}\tabularnewline
\toprule\noalign{}
position & evidence from the review & literature claim tested & result on the verified benchmark \\
\midrule\noalign{}
\endfirsthead
\toprule\noalign{}
position & evidence from the review & literature claim tested & result on the verified benchmark \\
\midrule\noalign{}
\endhead
\bottomrule\noalign{}
\endlastfoot
P1: the baseline decides the speed-up & 56.3 \% compare with no classical solver; 0 of 394 report a fair comparison; 9.5 \% of speed-up claims count the training (Section~\ref{baselines-and-fair-comparison-rq2-rq3}) & PINNs are efficient, mesh-free solvers; AI gives large speed-ups & \textbf{No, and baseline-dependent.} The strong-form PINN missed every accuracy target; classical solvers span 10\(^{5}\) in cost at equal accuracy; break-even after 1--23 queries against a converged simulator solved from scratch, 5×10\(^{3}\)--9×10\(^{4}\) for FNO and DeepONet against the cheapest equally accurate classical mode (PI-DeepONet, which missed the target, up to 4×10\(^{5}\)), never against POD+RBF (Sections~\ref{c1-pinns-are-mesh-free-and-efficient-solvers-solvers-at-equal-accuracy}, \ref{c4-ai-gives-large-speed-ups-break-even-training-included}) \\
P2: same-data surrogates; the regime decides & no audited study (0 of 394) compares with a reduced-order surrogate built from the same simulations (Section~\ref{sec:same-data}) & neural operators are accurate, fast surrogates; surrogates pay off in many-query tasks & \textbf{Conditional.} Operators (default-configured) are fast (0.2--0.7 ms) but less accurate and slower than POD+RBF from the same data in diffusion problems, and better with a shock; for a type-curve library, a classical solver is cheapest up to about 10\(^{3}\) curves and POD+RBF beyond (Sections~\ref{sec:cs-wells}--\ref{sec:cs-consolidation}) \\
P3: physics in the loss is not automatically beneficial & 94 studies add physics; 44 compare only with learned models (Section~\ref{sec:physics-compared}) & physics constraints improve accuracy and data efficiency & \textbf{No, for strong-form physics as configured here} (not a controlled ablation). Adding the residual degraded the DeepONet by 1--3 orders of magnitude in every family; a physics-informed FNO and better-conditioned formulations are not tested (Sections~\ref{sec:cs-shock}, \ref{sec:cs-consolidation}, \ref{sec:cs-p3}) \\
P4: verified references and engineer-relevant metrics & 8.1 \% verify the reference; 1.8 \% report a derivative error; 4 of 15 well-test studies report it (Section~\ref{references-and-their-verification}) & (our own questions) do average errors hide derivative errors; do unverified references distort conclusions & \textbf{Yes, both} (the reference result is one illustration). L2 and fluctuation rankings are weakly or not correlated; the FNO's low L2 hides 4--17 spurious curvature changes; against the faulty Case 2 reference the two failed methods ranked best (rank correlation 0.10) (Sections~\ref{c5-what-solution-metrics-hide}, \ref{c6-unverified-references-distort-the-ranking}) \\
P5: failures follow features of the solution & 17 of 23 hyperbolic studies use PINNs; the coupled class is the least verified (Sections~\ref{multiphase-flow}, \ref{flow-coupled-with-geomechanics}) & PINNs fail on shocks; coupling is hard & \textbf{Partly.} Confirmed for the shock and the coupling, and the errors sit at thin moving features (shocks, √t fronts, consolidation fronts); that these features cause them is a hypothesis; the coupled form adds a further loss (Sections~\ref{sec:cs-shock}, \ref{sec:cs-consolidation}, \ref{sec:cs-p5}) \\
\end{longtable}

\hypertarget{cs-p1}{%
\subsubsection{The baseline decides the speed-up (P1)}\label{sec:cs-p1}}

The speed-ups were measured on the well transients
(Sections~\ref{c1-pinns-are-mesh-free-and-efficient-solvers-solvers-at-equal-accuracy}
and~\ref{c4-ai-gives-large-speed-ups-break-even-training-included}). Measured the way most studies measure them,
against a converged simulator solved from scratch and per query, every learned surrogate there would report a
speed-up of $10^{4}$--$10^{8}$. Measured against the cheapest classical solver at equal accuracy, with training and
data counted, FNO and DeepONet need $5\times10^{3}$--$9\times10^{4}$ queries to break even, while the
physics-informed DeepONet and the standard PINN never reach the accuracy target. The networks are the same in both cases; only the baseline changes. This is
why a speed-up has to be reported with its baseline, its accuracy and its break-even point. The result holds for
problems with few parameters and low-dimensional domains; at field scale a classical solve costs more and
break-even comes sooner (Section~\ref{sec:cs-limits}).

\hypertarget{cs-p2}{%
\subsubsection{Same-data surrogates: the regime decides (P2)}\label{sec:cs-p2}}

On the same data, the classical reduced-order surrogate was the better choice in every diffusion-dominated family,
against neural operators in a default configuration.
POD+RBF is more accurate than every neural operator (4--46× in Cases 1--3, 7--22× in Case 5) and 7--40× faster per
query, and no neural operator was the cheapest route to a type-curve library at any size
(Sections~\ref{c2-neural-operators-are-accurate-fast-surrogates-surrogates-on-the-same-data},
\ref{c7-the-many-query-task-a-type-curve-library} and~\ref{sec:cs-consolidation}). The neural operator was the
better surrogate only with a moving shock, where a linear reduced basis fails (Section~\ref{sec:cs-shock}). The PDE
type, not the network class, decided the ranking, and this is the main transferable lesson of the comparison
(Section~\ref{transferability}). \emph{The claim that neural operators are accurate, fast surrogates holds only
conditionally:} they are fast, but in diffusion-dominated problems a classical reduced-order model built from the
same data is faster and more accurate, and their advantage appears with transport-dominated features (shocks). The
limit is the number of parameters: with 1--3 parameters, interpolation-based reduced bases are at their strongest,
and with high-dimensional inputs such as permeability fields the standing of the operators may improve
(Section~\ref{sec:cs-limits}).

\hypertarget{cs-p3}{%
\subsubsection{Strong-form physics in the loss (P3)}\label{sec:cs-p3}\label{c3-physics-constraints-improve-accuracy-and-data-efficiency}}

Of the 94 audited studies that add physics to the loss or the architecture, 44 compare only with other learned
models (Section~\ref{sec:physics-compared}). The claim of the literature tested here is that physics constraints
improve accuracy and data efficiency. Across the three families, the standard physics-informed variants compare
with their data-driven counterparts on the same data as Table~\ref{tab:p3} shows.

\begin{longtable}{@{}
  >{\raggedright\arraybackslash}p{(\columnwidth - 6\tabcolsep) * \real{0.1864}}
  >{\raggedright\arraybackslash}p{(\columnwidth - 6\tabcolsep) * \real{0.2203}}
  >{\raggedright\arraybackslash}p{(\columnwidth - 6\tabcolsep) * \real{0.4068}}
  >{\raggedright\arraybackslash}p{(\columnwidth - 6\tabcolsep) * \real{0.1864}}@{}}
\caption{Standard physics-informed variants against their data-driven counterparts on the same data, all families.}\label{tab:p3}\tabularnewline
\toprule\noalign{}
\begin{minipage}[b]{\linewidth}\raggedright
case
\end{minipage} & \begin{minipage}[b]{\linewidth}\raggedright
data-driven (FNO / DeepONet)
\end{minipage} & \begin{minipage}[b]{\linewidth}\raggedright
physics-informed operator (PI-DeepONet: same data + strong-form residual)
\end{minipage} & \begin{minipage}[b]{\linewidth}\raggedright
standard PINN (physics only)
\end{minipage} \\
\midrule\noalign{}
\endfirsthead
\toprule\noalign{}
\begin{minipage}[b]{\linewidth}\raggedright
case
\end{minipage} & \begin{minipage}[b]{\linewidth}\raggedright
data-driven (FNO / DeepONet)
\end{minipage} & \begin{minipage}[b]{\linewidth}\raggedright
physics-informed operator (PI-DeepONet: same data + strong-form residual)
\end{minipage} & \begin{minipage}[b]{\linewidth}\raggedright
standard PINN (physics only)
\end{minipage} \\
\midrule\noalign{}
\endhead
\bottomrule\noalign{}
\endlastfoot
1--3 (max error, worst seed) & 0.22--1.12 \% / 0.73--1.70 \% & 13.9--1900 \% & 99.9--100 \% \\
4 (profile L1; front) & 1.7×10\(^{-3}\); 4.5 \% / 6.7×10\(^{-3}\); 9.5 \% & 8.0×10\(^{-2}\); 50 \% & 3.1--3.5×10\(^{-2}\); 5--22 \% \\
5 (field max) & 2.4--3.2×10\(^{-3}\) / 6.2--7.0×10\(^{-3}\) & 0.18 & 0.05--0.20 \\
\end{longtable}

Adding the strong-form residual made the DeepONet worse, in every case family, by one to three orders of
magnitude. The residual was added to this one architecture only; a physics-informed FNO (PINO) was not run. The residual term competes with the data term; where the strong form is ill-conditioned (wells,
fractures, shocks, thin boundary layers), it pulls the operator away from the data it would otherwise fit.

The comparison is not a controlled ablation, and the result holds for this configuration. PI-DeepONet differs from
DeepONet in more than the residual: it saw 4 data curves per step in Cases 1--3 and 8 samples per step in Cases 4--5,
against DeepONet's batch of 32; its residual weight was not tuned; it was scored at the end of training, without
checkpointing on validation data (in Case 1 it reached 3.6 \% maximum error at step 9500 and drifted to 13.9 \% by
the end); and in Case 4 its residual carries a small viscosity (ε = 0.0025) while the training data are the inviscid
solution (Supplementary S4). It shows that adding the residual is not automatically beneficial, not how large the
effect of the residual alone would be. Physics-only
training (the standard PINN) fails wherever the solution has a thin, moving feature: the √t fronts of the well
transients, the saturation shock and the early-time consolidation front (Section~\ref{sec:cs-p5}). These are
\emph{standard} physics-informed methods, with the physics in strong form, and we attribute their failures,
as a hypothesis, to the conditioning of the strong-form residual where the solution has thin moving features.

\emph{The claim that physics constraints improve accuracy and data efficiency does not hold} for the standard
strong-form formulations on these problems, in the configuration tested. The result concerns the strong form, and we do not extend it to physics
in learned solvers as a whole. What it does show is that ``physics-informed'' is not a guarantee: a constraint that
is ill-conditioned where the solution has thin features can make a good data-driven model worse. Whether the
better-conditioned formulations of the hybrid branch (discrete residuals, integral formulations, hard constraints;
Section~\ref{hybrid-solvers}) behave differently is not tested here and remains open (Section~\ref{sec:fd-physics}).

\hypertarget{cs-p4}{%
\subsubsection{Verified references and the quantities engineers read (P4)}\label{sec:cs-p4}}

The evidence for P4 comes from the well transients, where the derivative is what the engineer reads
(Sections~\ref{c5-what-solution-metrics-hide} and~\ref{c6-unverified-references-distort-the-ranking}). The two
failures compound. A method can look best by L2 against an unverified reference while its derivative shows
spurious flow regimes and the reference itself is off by an order of magnitude, and none of this would be visible
in a typical paper. In this study, the verification step caught an error that would otherwise have reversed the
conclusions. We regard an independent check of the reference, and errors in the quantities the engineer reads, as
conditions for a claim to count as evidence.

\hypertarget{cs-p5}{%
\subsubsection{Failures follow features of the solution (P5)}\label{sec:cs-p5}\label{c8-failure-modes-across-pde-types}}

\begin{figure}[!tbp]
\centering
\includegraphics[width=\textwidth]{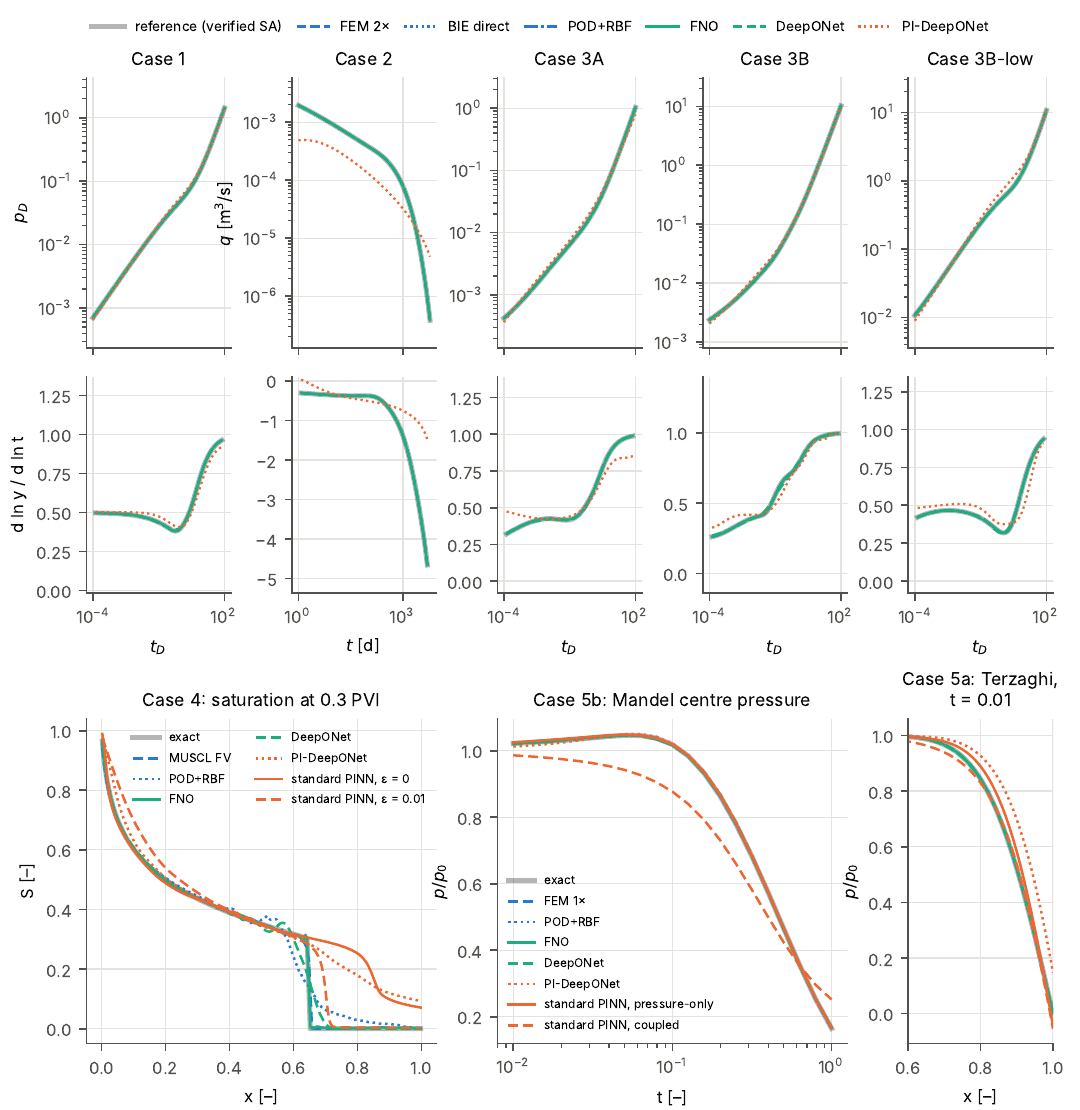}
\caption{Solutions at the reference point (seed 0 for the learned methods). Top two rows, Cases 1--3: the type curve and its log-derivative d ln y/d ln t. Methods: the verified SA (wide grey), FEM at 2× resolution, BIE direct, POD+RBF, FNO, DeepONet and PI-DeepONet. The classical methods, POD+RBF and the FNO lie on the reference at this scale. PI-DeepONet deviates at early and late time; in Case 2 it is more than 1000 \% off. The standard PINN (99--100 \% error, Table~\ref{tab:accuracy}) is off scale and not shown. Bottom left, Case 4: water saturation at 0.3 pore volumes injected, against the exact cell averages. The FNO and MUSCL (200 cells) hold the shock. POD+RBF and DeepONet smear and oscillate ahead of it. The standard PINN puts the front at x ≈ 0.85, against 0.65, without diffusion (ε = 0); with ε = 0.01 the front is close but smeared. Bottom middle, Case 5b: Mandel centre pressure, with the Mandel--Cryer rise above p$_{0}$. The coupled PINN misses the rise and is 14--20 \% off. The pressure-only PINN follows the exact solution. Bottom right, Case 5a: the Terzaghi profile near the drained top at t = 0.01, where both PINN formulations and PI-DeepONet miss the early front.}
\label{fig:5}
\end{figure}

Two claims of the literature are tested here: that PINNs fail on shocks, and that coupled physics is hard for
them to train (Sections~\ref{multiphase-flow} and~\ref{flow-coupled-with-geomechanics}). Table~\ref{tab:pinn} sets the errors of the standard
physics-informed networks side by side for the three PDE types, and Fig.~\ref{fig:5} (bottom row) shows the
failure modes of Cases 4--5 at the reference point.

\begin{longtable}{@{}
  >{\raggedright\arraybackslash}p{(\columnwidth - 6\tabcolsep) * \real{0.2712}}
  >{\raggedright\arraybackslash}p{(\columnwidth - 6\tabcolsep) * \real{0.3220}}
  >{\raggedright\arraybackslash}p{(\columnwidth - 6\tabcolsep) * \real{0.3220}}
  >{\raggedright\arraybackslash}p{(\columnwidth - 6\tabcolsep) * \real{0.0847}}@{}}
\caption{The standard physics-informed networks per PDE type (worst seed; reference point for the PINN).}\label{tab:pinn}\tabularnewline
\toprule\noalign{}
\begin{minipage}[b]{\linewidth}\raggedright
PDE type (case)
\end{minipage} & \begin{minipage}[b]{\linewidth}\raggedright
standard PINN
\end{minipage} & \begin{minipage}[b]{\linewidth}\raggedright
where the error sits
\end{minipage} & \begin{minipage}[b]{\linewidth}\raggedright
PI-DeepONet
\end{minipage} \\
\midrule\noalign{}
\endfirsthead
\toprule\noalign{}
\begin{minipage}[b]{\linewidth}\raggedright
PDE type (case)
\end{minipage} & \begin{minipage}[b]{\linewidth}\raggedright
standard PINN
\end{minipage} & \begin{minipage}[b]{\linewidth}\raggedright
where the error sits
\end{minipage} & \begin{minipage}[b]{\linewidth}\raggedright
PI-DeepONet
\end{minipage} \\
\midrule\noalign{}
\endhead
\bottomrule\noalign{}
\endlastfoot
parabolic, well and fracture singularities (1--3) & 99--100 \%: collapses to a near-trivial solution; 68--99 \% with fixed loss weights & everywhere; best checkpoint during training 5.9 \% median, 59 \% max (Case 1) & 13.9--1900 \% \\
hyperbolic, shock (4) & front off by 21 \% (ε = 0); 9--20 \% (ε = 0.0025, seed-dependent); 5--6 \% (ε = 0.01); profile L1 3.1--3.5×10\(^{-2}\), 20× MUSCL & at the shock; vanishing viscosity moves the front but not the profile error & front off by 50 \% \\
coupled elliptic--parabolic (5), pressure-only form & field max 6.5--8.3 \%; end pressure ≤ 0.5 \%; Mandel--Cryer peak 0.1--0.25 \% & the early-time consolidation front near the drained boundary & 18--24 \% \\
coupled elliptic--parabolic (5), coupled form & Terzaghi field max 4.8--6.2 \%; Mandel centre pressure 14--20 \%, peak 6 \% & the front, plus the coupling (Mandel) & --- \\
\end{longtable}

The results confirm both claims and suggest a generalisation of the first. Across the three PDE types, most
errors sit at a thin feature that moves through the domain (a √t diffusion front, a shock, a consolidation front);
away from it the PINN can be accurate, as the Mandel--Cryer peak shows (Section~\ref{sec:cs-consolidation}). We
state the common mechanism as a hypothesis: the cases show where the errors sit, but an ablation that removes the
feature would be needed to show that it causes them. The coupled form adds a further loss, and the physics-informed operator inherits the PINN's failure in every family,
despite having the training data.

\phantomsection\label{transferability}%
If the failures follow features of the solution, as P5 holds, the findings should transfer by feature rather than
by application. Each case family isolates one or two features that make a porous-media PDE hard for a
learned solver. The same features recur across the problem classes of
Section~\ref{pde-problems-in-porous-media-flow} (Table~\ref{tab:transfer}). For the problem classes the benchmark does not cover, this is a hypothesis to be
tested.

\begin{longtable}{@{}
  >{\raggedright\arraybackslash}p{(\columnwidth - 6\tabcolsep) * \real{0.3115}}
  >{\raggedright\arraybackslash}p{(\columnwidth - 6\tabcolsep) * \real{0.0656}}
  >{\raggedright\arraybackslash}p{(\columnwidth - 6\tabcolsep) * \real{0.3115}}
  >{\raggedright\arraybackslash}p{(\columnwidth - 6\tabcolsep) * \real{0.3115}}@{}}
\caption{Hard features of the benchmark and where they recur. The third column is what the benchmark tested; the fourth lists problem classes that share the feature, where the same behaviour is expected but not tested.}\label{tab:transfer}\tabularnewline
\toprule\noalign{}
\begin{minipage}[b]{\linewidth}\raggedright
feature
\end{minipage} & \begin{minipage}[b]{\linewidth}\raggedright
benchmark case
\end{minipage} & \begin{minipage}[b]{\linewidth}\raggedright
what the benchmark showed
\end{minipage} & \begin{minipage}[b]{\linewidth}\raggedright
problem classes with the same feature
\end{minipage} \\
\midrule\noalign{}
\endfirsthead
\toprule\noalign{}
\begin{minipage}[b]{\linewidth}\raggedright
feature
\end{minipage} & \begin{minipage}[b]{\linewidth}\raggedright
benchmark case
\end{minipage} & \begin{minipage}[b]{\linewidth}\raggedright
what the benchmark showed
\end{minipage} & \begin{minipage}[b]{\linewidth}\raggedright
problem classes with the same feature
\end{minipage} \\
\midrule\noalign{}
\endhead
\bottomrule\noalign{}
\endlastfoot
point or line sources, with √t fronts over many decades of time & 1--3 & the strong-form PINN fails (99--100 \%); classical solvers and POD+RBF are best; neural operators reach 0.2--1.7 \% with spurious derivative ripple & well testing and rate-transient analysis; production forecasting for fractured wells; injection-well pressure in CO\(_{2}\) storage, geothermal and hydrogen storage \\
a coefficient that depends on the solution & 2 & the physics-informed operator fails (above 1000 \%); the residual-based loss is badly scaled where the driving pressure is small & stress-sensitive permeability; gas flow (pseudo-pressure); non-Darcy flow \\
heterogeneity, with a kernel known only in Laplace space & 3 & conclusions hold across contrasts; the low-contrast variant is the hardest for the operators & composite, dual-porosity and layered reservoirs; stimulated zones \\
a moving shock & 4 & the linear reduced basis fails; the FNO comes close to a second-order grid solver; the PINN misplaces the front unless diffusion is added & waterflooding; gas and CO\(_{2}\) injection; chemical and polymer flooding \\
two-way coupling of flow and deformation & 5 & simultaneous training of the coupled PINN is markedly worse; POD+RBF is best & subsidence and compaction; caprock integrity in CO\(_{2}\) storage; injection-induced stress changes \\
\end{longtable}

Two features occur in every class, and most of the errors sit at them: a thin feature that moves through the
domain (a diffusion front, a shock or a consolidation front), and solution scales that span many orders of magnitude
in time. Where a problem has them, the failures reported here should be expected, and a method claimed to overcome
them should be tested on a case that contains them, whatever its application.

\hypertarget{cs-limits}{%
\subsubsection{Where the findings may not transfer}\label{sec:cs-limits}}

Three limits apply. Our families have 1--3 physical parameters; with a heterogeneous permeability field as input,
interpolation-based reduced bases lose accuracy as the number of parameters grows, and the relative standing of the
neural operators may improve, a regime that needs its own verified benchmark. In three dimensions and at field
scale a classical solve costs much more, so break-even moves to fewer queries, but the baseline rule still applies:
compare against the cheapest classical solver at equal accuracy
(Section~\ref{c1-pinns-are-mesh-free-and-efficient-solvers-solvers-at-equal-accuracy}). And compositional, thermal
and reactive transport, faults and discrete fracture networks are not covered; each adds features (phase
behaviour, stiff source terms, internal discontinuities) that this benchmark does not test.

The benchmark suite is released, so a new problem class can be added without new tooling, in the same five steps:
verify the reference independently (a limit, a conservation law and an independent solver); converge two classical
solvers on the same hardware; train every surrogate on the same data, with a reduced-order surrogate among them;
report the worst seed, the derivative error and a fluctuation measure; and count every offline cost (data, operator
assembly and training). The checklist of Section~\ref{synthesis-decision-guide-and-reporting-checklist} lists the
items to report.

\hypertarget{synthesis-decision-guide-and-reporting-checklist}{%
\section{Towards Fair and Useful AI-Based Solvers: A Decision Framework}\label{synthesis-decision-guide-and-reporting-checklist}}

This section brings the review and the case studies together. It answers the central question of the review, when
AI-based solvers of the porous-media flow equations help in petroleum engineering and the adjacent
subsurface-energy applications (Section~\ref{decision-guide}), asks why the evidence base looks
as it does (Section~\ref{sec:why-evidence}), sets out what follows for those who use, develop and review these
methods (Section~\ref{reporting-checklist}), and states the limits of our own evidence
(Section~\ref{sec:limitations}).

\hypertarget{decision-guide}{%
\subsection{When AI-based solvers pay off}\label{decision-guide}}

On the evidence of this review, a learned solver pays off under three conditions, and the task decides which of
them can be met. The first is \emph{many queries}: the offline cost of data and training has to be spread over
enough queries to pass the break-even point against the cheapest classical solver of equal accuracy, which in our
case studies took thousands to tens of thousands of queries (Section~\ref{sec:cs-p1}). The second is \emph{a
regime in which classical surrogates fail}: with a moving shock, the linear reduced basis failed and a neural
operator came close to a second-order grid solver, whereas in every diffusion-dominated family a reduced-order
model built from the same data was more accurate and faster (Section~\ref{sec:cs-p2}). The third, not tested here
but likely, is \emph{scale}: with high-dimensional inputs and three-dimensional field models, reduced bases degrade
and a classical solve costs more, so break-even comes sooner. None of the three holds for a single forward solve
that a classical solver can do, and there a learned solver does not pay off: the standard PINN missed every
accuracy target in our cases (Section~\ref{sec:cs-p1}). Beyond these conditions, the few comparisons at matched
accuracy in the literature point to a different route, a learned component inside a classical solver, where the
gains are modest but the solver keeps its error control (Section~\ref{sec:methods-assessment}).

\begin{figure}[!tbp]
\centering
\includegraphics[width=\textwidth]{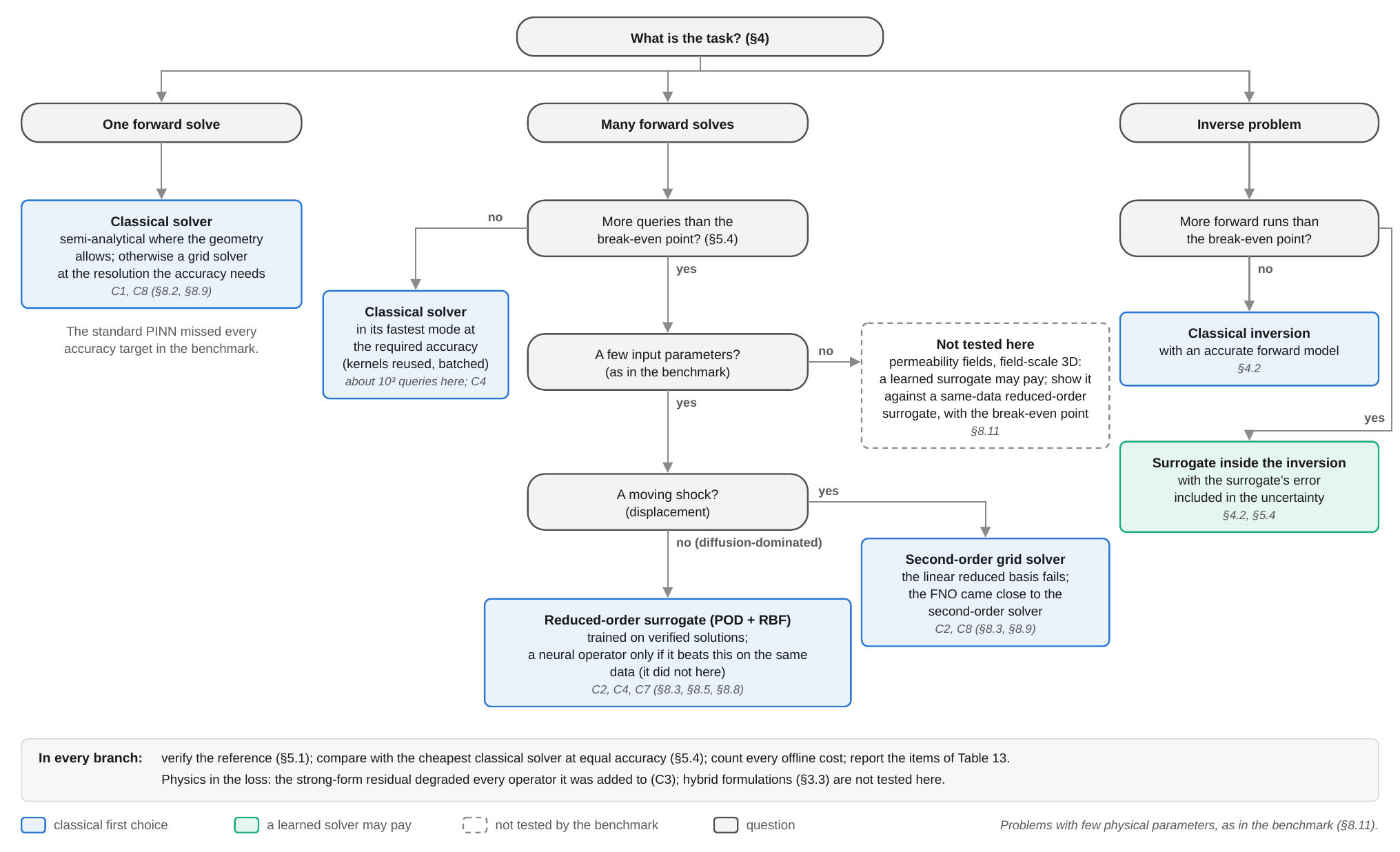}
\caption{Decision guide: Table~\ref{tab:decision} as a flowchart. Blue: the classical first choice; green: where a learned solver may pay; dashed: a regime the benchmark did not test. The break-even point is that of Section~\ref{fair-comparison}.}
\label{fig:10}
\end{figure}

Table~\ref{tab:decision} and Figure~\ref{fig:10} turn this into a first choice for each task, with the condition
under which a learned solver may do better.

\begin{longtable}{@{}
  >{\raggedright\arraybackslash}p{(\columnwidth - 6\tabcolsep) * \real{0.2881}}
  >{\raggedright\arraybackslash}p{(\columnwidth - 6\tabcolsep) * \real{0.2881}}
  >{\raggedright\arraybackslash}p{(\columnwidth - 6\tabcolsep) * \real{0.2881}}
  >{\raggedright\arraybackslash}p{(\columnwidth - 6\tabcolsep) * \real{0.1356}}@{}}
\caption{Which solver for which task (problems with few physical parameters, as in the benchmark).}\label{tab:decision}\tabularnewline
\toprule\noalign{}
\begin{minipage}[b]{\linewidth}\raggedright
task (Section~\ref{forward-and-inverse-problems})
\end{minipage} & \begin{minipage}[b]{\linewidth}\raggedright
first choice
\end{minipage} & \begin{minipage}[b]{\linewidth}\raggedright
when a learned solver may pay
\end{minipage} & \begin{minipage}[b]{\linewidth}\raggedright
evidence
\end{minipage} \\
\midrule\noalign{}
\endfirsthead
\toprule\noalign{}
\begin{minipage}[b]{\linewidth}\raggedright
task (Section~\ref{forward-and-inverse-problems})
\end{minipage} & \begin{minipage}[b]{\linewidth}\raggedright
first choice
\end{minipage} & \begin{minipage}[b]{\linewidth}\raggedright
when a learned solver may pay
\end{minipage} & \begin{minipage}[b]{\linewidth}\raggedright
evidence
\end{minipage} \\
\midrule\noalign{}
\endhead
\bottomrule\noalign{}
\endlastfoot
one forward solve & a classical solver: semi-analytical where the geometry allows, otherwise a grid solver at the resolution the accuracy needs & not shown: the standard PINN missed every accuracy target & P1, P5 (Sections~\ref{sec:cs-p1}, \ref{sec:cs-p5}) \\
many forward solves, diffusion-dominated (pressure transients, consolidation) & a classical solver up to about 10\(^{3}\) queries; beyond, a reduced-order surrogate (POD + RBF) trained on verified solutions & a neural operator only if it beats the reduced-order surrogate built from the same data; it did not here & P1, P2 (Sections~\ref{sec:cs-p1}, \ref{sec:cs-p2}) \\
many forward solves with a moving shock (displacement) & a second-order grid solver; the linear reduced basis fails & the FNO came close to the second-order solver & P2, P5 (Sections~\ref{sec:cs-p2}, \ref{sec:cs-p5}) \\
many forward solves with high-dimensional inputs (permeability fields, field-scale 3D) & not tested here & neural operators and other surrogates may gain, since reduced bases degrade with the number of parameters and a classical solve costs more; show it against a same-data reduced-order surrogate and with the break-even point & Section~\ref{sec:cs-limits} \\
inverse problem & a classical inversion with an accurate forward model & a surrogate inside the inversion, once the number of forward runs passes break-even, with the surrogate's error included in the uncertainty & Sections~\ref{inverse-problems}, \ref{what-the-task-means-for-evaluation} \\
\end{longtable}

Two further points apply to every row. The first concerns physics in the loss: the strong-form residual degraded
the DeepONet it was added to (P3; Section~\ref{sec:cs-p3}), while better-conditioned ways of adding physics (the
hybrid branch of Section~\ref{hybrid-solvers}: discrete residuals, integral formulations, hard constraints) are not
tested here and remain open. The second concerns thin moving features and wide time scales (fronts, shocks, √t
behaviour over many decades): most errors of the learned solvers sit at them, so the row of a problem that has
them should be read with the failures of Section~\ref{sec:cs-p5} in mind (P5).

\hypertarget{why-evidence}{%
\subsection{Why the evidence base looks as it does}\label{sec:why-evidence}}

Section~\ref{audit-findings} suggested three reasons for the patterns of the audit, which we offer as
interpretation, not as findings: the convenient comparison, against the simulator that produced the training data,
is the weak one (Section~\ref{baselines-and-fair-comparison-rq2-rq3}); the reference is taken on trust
(Section~\ref{references-and-their-verification}); and there is no shared, verified benchmark for porous-media flow
(Section~\ref{differences-between-groups}). The three have one thing in common: a fair evaluation costs the author
extra work and expertise, while its benefit goes to the reader. McGreivy and Hakim reach a similar diagnosis for
fluid mechanics, tracing weak baselines and reporting biases to researcher degrees of freedom and a bias towards
positive results, and call for changes in incentives as well as in practice \citep{mcgreivy2024weak}. For this
reason the implications below are addressed to reviewers and editors as well as to the authors of new studies.

\hypertarget{reporting-checklist}{%
\subsection{Implications for practitioners, researchers and reviewers}\label{reporting-checklist}}

The evidence of this review points to one rule for all three groups: a claim should not go further than the
evaluation behind it. A comparison with other networks supports the claim that a new component improves a network.
Timing a trained model against the simulator that produced its training data supports the claim that it is faster
per prediction than that simulator. Only an evaluation with a verified reference, an efficient classical baseline, a
comparison at equal accuracy and every cost counted (items 1--4 and 6 of Table~\ref{tab:checklist}) supports the
claim that a learned solver does better than classical methods. In our reading, much of what the audit found is not
wrong evaluation but claims that outrun it (Section~\ref{baselines-and-fair-comparison-rq2-rq3}).

The three groups apply the rule to different decisions. A practitioner decides whether to adopt a learned solver
for one workflow, so the baseline that matters is their own simulator, on their own model and hardware, at the
accuracy their decision needs. A published break-even point rarely carries over, because the cost of a classical
solve at equal accuracy varies by orders of magnitude between solvers and settings
(Section~\ref{c1-pinns-are-mesh-free-and-efficient-solvers-solvers-at-equal-accuracy}); it has to be measured again
for the task, and in well testing and rate-transient analysis on the derivative rather than the pressure
(Section~\ref{sec:cs-p4}). A researcher proposing a method needs comparisons within machine learning to show what
the new component does, and these remain legitimate; the rule asks only that a claim of practical superiority rest
on the classical comparison, and that a learned surrogate face a reduced-order model built from the same data,
because in our benchmark that model, not the simulator, was the hardest competitor (Section~\ref{sec:cs-p2}). A
reviewer or editor need not demand the full checklist from every paper, only evidence in proportion to the claim: a
study that claims to be faster or more accurate than classical methods should state its reference and how it was
verified, its classical baseline and why that baseline is efficient, the accuracy of the comparison and the costs
counted.

The rule has costs, and they fall unevenly. Stating the baseline, its resolution and the costs counted costs almost
nothing. Verifying a reference and building an efficient classical baseline or a same-data reduced-order model take
work, and often expertise from numerical methods that machine-learning groups may not have; this is the
convenient-comparison problem of Section~\ref{sec:why-evidence}, and collaboration between the two communities is
its most direct remedy. The expensive items are also the ones that changed our conclusions: verification caught a
reference error that would have reversed the ranking of the methods, and the same-data reduced-order model
outperformed the default-configured neural operators in every diffusion-dominated family.

\begin{longtable}{@{}
  >{\raggedright\arraybackslash}p{(\columnwidth - 6\tabcolsep) * \real{0.0492}}
  >{\raggedright\arraybackslash}p{(\columnwidth - 6\tabcolsep) * \real{0.4426}}
  >{\raggedright\arraybackslash}p{(\columnwidth - 6\tabcolsep) * \real{0.0656}}
  >{\raggedright\arraybackslash}p{(\columnwidth - 6\tabcolsep) * \real{0.4426}}@{}}
\caption{Reporting checklist for learned PDE solvers.}\label{tab:checklist}\tabularnewline
\toprule\noalign{}
\begin{minipage}[b]{\linewidth}\raggedright
\#
\end{minipage} & \begin{minipage}[b]{\linewidth}\raggedright
report
\end{minipage} & \begin{minipage}[b]{\linewidth}\raggedright
why (Section)
\end{minipage} & \begin{minipage}[b]{\linewidth}\raggedright
audited papers that do (n = 394)
\end{minipage} \\
\midrule\noalign{}
\endfirsthead
\toprule\noalign{}
\begin{minipage}[b]{\linewidth}\raggedright
\#
\end{minipage} & \begin{minipage}[b]{\linewidth}\raggedright
report
\end{minipage} & \begin{minipage}[b]{\linewidth}\raggedright
why (Section)
\end{minipage} & \begin{minipage}[b]{\linewidth}\raggedright
audited papers that do (n = 394)
\end{minipage} \\
\midrule\noalign{}
\endhead
\bottomrule\noalign{}
\endlastfoot
1 & how the reference was verified: a convergence study or an independent solution & \ref{a-verified-reference}, \ref{sec:cs-p4} & 8.1 \% \\
2 & the classical baseline: the cheapest classical solver adequate for the problem, its resolution, mode (e.g.~kernels reused, batched) and hardware & \ref{fair-comparison}, \ref{sec:cs-p1} & 43.7 \% have a classical baseline; of these, 0.6 \% (1 of 172) argue that it is efficient \\
3 & a comparison at equal accuracy or equal runtime & \ref{fair-comparison} & 2.0 \% \\
4 & for surrogates: a reduced-order surrogate trained on the same data & \ref{fair-comparison}, \ref{sec:cs-p2} & none \\
5 & every offline cost (training data, operator assembly, training, tuning) and the cost per query, measured from scratch & \ref{cost-offline-and-per-query} & 29.4 \% report the training time, 36.5 \% the inference time \\
6 & speed-ups with training and data counted, and the break-even number of queries & \ref{fair-comparison}, \ref{sec:cs-p1} & 5.6 \% of the speed-up claims count both \\
7 & the maximum error, over the worst of several seeds & \ref{accuracy-what-the-engineer-reads} & 5.3 \% report a maximum error \\
8 & errors in the derived quantities the engineer reads (e.g.~the log-derivative in well testing) & \ref{accuracy-what-the-engineer-reads}, \ref{sec:cs-p4} & 4 of 15 well-test papers \\
9 & a fluctuation measure, with its threshold & \ref{accuracy-what-the-engineer-reads}, \ref{sec:cs-p4} & not coded \\
10 & conservation errors & \ref{accuracy-what-the-engineer-reads} & 3.8 \% \\
11 & a held-out test, and an out-of-distribution test where the model is used beyond its training range & \ref{generalisation-uncertainty-and-reproducibility} & 95.2 \% and 19.8 \% \\
12 & for inverse problems: the uncertainty of the result, including the surrogate's error & \ref{inverse-problems} & 58.1 \% of the inverse papers report any uncertainty \\
13 & code, data and settings & \ref{generalisation-uncertainty-and-reproducibility} & 12.2 \% code, 10.2 \% data, 5.8 \% both \\
\end{longtable}

The checklist has limits of its own. It records what is reported, not how well it was done, and like any checklist
it can be satisfied formally without changing practice; it also leaves the incentives of
Section~\ref{sec:why-evidence} in place. It is most useful when editors and reviewers ask for it, for example as a
supplementary file with each submission, so that the cost of a fair evaluation is expected of every study rather
than borne only by those that choose to pay it.

\hypertarget{limitations}{%
\subsection{Limitations}\label{sec:limitations}}

The audit codes what the studies report: a check that was done but not reported counts as not
done, so the shares describe reporting, not practice. It rests on a random sample of the eligible literature, and
its shares are estimates with confidence intervals. Independent double screening was limited to a blind 10 \%
sample, with a first pass by one author and every final decision by another, and the coding was checked on a
random 20 \% sample (Section~\ref{selection-process}). The coding was verified, not independently double-coded, so
for the rare fields behind the strongest statements (a verified reference, a comparison at matched accuracy, an
efficient baseline) a missed positive would go unnoticed outside the check sample, and the true shares may be
somewhat higher than reported. The search strings do not name conventional regression surrogates, so that group
may be under-represented (Section~\ref{selection-process}). Conference papers from EAGE and ECMOR are under-represented,
because most could not be retrieved, and the search was limited to English-language studies from 2019 onwards. The
sensitivity analyses suggest that none of these changes the direction of the findings
(Section~\ref{differences-between-groups}).

The scope of the audit is limited to flow in porous media at continuum scale. Drilling and geomechanics
without flow were excluded because their governing equations differ, although learned solvers are spreading there
too: of the 466 records on these topics excluded at title and abstract screening, 76 mention physics-informed
networks or neural operators, 66 of them from 2025 onwards (a trend, not a census, since they were not screened
further). The evaluation rules of Section~\ref{effectiveness-and-efficiency-how-to-evaluate-a-solver} carry over to
them unchanged, and verified references such as the stresses around a circular hole \citep{kirsch1898theorie} should
be the first test of a learned solver there.

The case studies are limited in size and configuration. The benchmark has one to three physical parameters and low-dimensional domains. For
high-dimensional inputs and field-scale models, where learned surrogates are most likely to pay, its verdicts have
to be tested again. It covers the standard formulations of each method family; better-conditioned physics-informed
formulations and compositional, thermal and reactive physics are not tested (Section~\ref{sec:cs-limits}). The
neural operators were default-configured, while the classical reduced-order surrogate was tuned on validation data,
and the physics-informed DeepONet differs from the data-driven one in more than the residual
(Section~\ref{sec:cs-p3}); tuning and a controlled ablation could narrow the gaps reported.
All runs were made on one machine. The benchmark suite is released so that these gaps can be filled.

\hypertarget{future-directions}{%
\section{Research Gaps and Future Directions}\label{sec:future}}

The directions below follow from the answers to RQ2--RQ5: from the gaps in how learned solvers are evaluated
(Section~\ref{effectiveness-and-efficiency-how-to-evaluate-a-solver}), from what the case studies showed
(Section~\ref{case-study-a-verified-benchmark-across-pde-types}), and from what they did not test
(Section~\ref{sec:limitations}). Each subsection states the gap and the evidence for it, and then what future
research should do.

\hypertarget{fd-physics}{%
\subsection{Building physics into learned solvers}\label{sec:fd-physics}}

The standard way of adding physics, the strong-form residual computed by automatic differentiation, made the
DeepONet it was added to worse by one to three orders of magnitude in every family of our case studies, and the standard
PINN missed every accuracy target (Sections~\ref{sec:cs-p1} and~\ref{sec:cs-p3}). The literature is nevertheless
moving towards physics in the model: the share of studies with physics in the loss or the architecture rose from
12.9 \% in 2019--2021 to 38.8 \% in 2026--2027, and hybrids make up 16.1 \% of the studies since 2025, against
9.5 \% before
(Sections~\ref{hybrid-solvers} and~\ref{differences-between-groups}). The better-conditioned formulations of that
branch, discrete residuals (29 studies), integral formulations (2) and hard constraints (5), keep properties of the
classical solver they build on, such as conservation, upwinding and the exact treatment of wells. None has yet been
tested on verified problems against a classical baseline. The branch that puts a learned model inside a classical
solver is the one that already shows fair comparisons, with real but modest gains: 14 \% fewer Newton iterations,
a compositional simulation more than 40 \% faster, and one learned linear solver slower than GMRES
(Section~\ref{baselines-and-fair-comparison-rq2-rq3}).

Future work should test the better-conditioned formulations on cases that contain the features that defeated the
strong form (thin moving fronts, shocks, many decades of time), against the cheapest classical solver of equal
accuracy and a reduced-order surrogate built from the same data. For learned components inside classical solvers,
the useful measure is the end-to-end time of the whole simulation at the solver's own tolerance, compared with the
unmodified solver over many cases, including cases outside the training range of the learned component. This is
the route by which machine learning can enter reservoir simulators without giving up their error control
(Section~\ref{sec:methods-assessment}).

\hypertarget{fd-benchmarks}{%
\subsection{Verified benchmarks at scale and for more physics}\label{sec:fd-benchmarks}}

Our case studies have one to three physical parameters and low-dimensional domains. Most of the literature,
however, is about many-query surrogates of three-dimensional field models with heterogeneous inputs: 188 of the
289 multiphase studies are three-dimensional, and 87 use models of real fields or the benchmarks derived from them
(Section~\ref{multiphase-flow}). This is the regime in which learned surrogates are most likely to pay, because
interpolation-based reduced bases degrade as the number of parameters grows and each classical run costs more
(Section~\ref{sec:cs-limits}). It is also the regime with the least evidence. In the multiphase class,
8.7 \% of the studies verify their reference and 18.7 \% test out of distribution, and no audited study compares with a
reduced-order surrogate built from the same simulations (Table~\ref{tab:classes};
Section~\ref{sec:same-data}). Compositional, thermal and reactive transport, faults and discrete fracture networks
add features that our case studies do not test.

The most useful next step is a set of verified benchmarks in this regime: heterogeneous permeability fields as
inputs, three-dimensional domains, and references whose convergence under grid and time-step refinement is
documented. On such benchmarks, a learned surrogate should be compared with a reduced-order surrogate built from
the same runs, with the cheapest classical solver of equal accuracy, and with the break-even number of queries.
Where a moving front makes linear reduced bases fail, the fair classical competitor is a reduced-order method
designed for transport-dominated problems \citep{hesthaven2026nonlinear}, such as the shifted proper orthogonal
decomposition \citep{reiss2018shifted}, not a linear basis. The protocol of
Section~\ref{sec:cs-limits} and the released suite are a starting point.

\hypertarget{fd-coupled}{%
\subsection{Coupled flow and geomechanics}\label{sec:fd-coupled}}

The coupled class has the weakest evidence: 2 of 44 studies verify their reference, none of the 25 on fracture
propagation does, and 6 test outside the training range (Section~\ref{flow-coupled-with-geomechanics}). In our
consolidation cases, the coupled PINN was 30--60 times less accurate than the pressure-only form of the same
problem, while a classical reduced-order surrogate was the most accurate method
(Section~\ref{sec:cs-p5}). One study reports an error that grew about tenfold once injection stopped
\citep{qiao2025coupled}, which points to changes of regime as a weak spot of surrogates trained mostly on one
phase of operation.

Verified coupled references should come first: analytical consolidation solutions such as those of Terzaghi and
Mandel for the poroelastic part, and documented convergence studies for fracture propagation. Sequential training
of the coupled equations has been reported to help physics-informed networks \citep{haghighat2022physics} but has
not been tested against a classical baseline. Surrogates for injection should be tested across the changes of
regime they will meet in use, such as shut-in and the post-injection period. The hybrid route, a learned model
that replaces only the mechanical module of a coupled simulator \citep{wang2022deep}, deserves the same end-to-end
evaluation as other learned components inside classical solvers (Section~\ref{sec:fd-physics}).

\hypertarget{fd-inverse}{%
\subsection{Inverse problems and well-test interpretation}\label{sec:fd-inverse}}

A fifth of the studies address an inverse problem, including 13 of the 15 well-test studies, and inverse studies
report uncertainty far more often than forward ones (58.1 \% against 10.7 \%; Section~\ref{inverse-problems}).
Whether that uncertainty includes the surrogate's own error is not known, and none of the five comparisons at
matched accuracy in the audit concerns an inverse problem. In well testing, the engineer reads the log-derivative,
yet 4 of the 15 studies report its error. Interpreters are trained on curves generated by analytical models, and
in our case studies a low average error hid spurious flow-regime transitions in the derivative
(Section~\ref{sec:cs-p4}).

For inversion with a learned surrogate, future work should propagate the surrogate's error into the posterior and
compare the result with a classical inversion that uses the same observations and an accurate forward model, at a
number of forward runs beyond break-even (Section~\ref{what-the-task-means-for-evaluation}). For well-test
interpretation, studies should report the derivative error and a fluctuation measure alongside average errors, test
interpreters on curves from reservoir models outside their training set, for example stress-sensitive or composite
reservoirs, and, where possible, on field tests with an independent interpretation.

\hypertarget{fd-standards}{%
\subsection{Community standards for evaluation and reporting}\label{sec:fd-standards}}

The practices that decide whether a claim can be checked have not improved on their own. The share of studies that
verify the reference and the share that test out of distribution have not changed since 2019; 5.8 \% release both
code and data; and no audited study reports energy (Sections~\ref{generalisation-uncertainty-and-reproducibility-1}
and~\ref{differences-between-groups}). Energy matters too: in our case studies, training the standard PINN and
the physics-informed operator took 40--500 times more GPU energy than training the data-driven operators, for
results that missed the accuracy target (Section~\ref{sec:cs-p1}). There is no shared, verified benchmark for
porous-media flow on which methods can be compared (Section~\ref{sec:why-evidence}).

Three steps would change this. Shared benchmark suites with verified references, released with code and data,
would let new methods be compared on the same footing; the suite released with this review is one contribution.
Journals and conferences could ask for the minimum items of the reporting checklist (Table~\ref{tab:checklist})
whenever a study claims to be faster or more accurate than classical methods. And reporting the full cost of a
method, including training data, training and, where it can be measured, energy, would let users judge whether a
learned solver is worth its offline cost.

\hypertarget{conclusions}{%
\section{Conclusions and Outlook}\label{conclusions}}

Our answer to the question of this review is conditional. In petroleum engineering and the adjacent
subsurface-energy fields, learned solvers of the porous-media flow equations help when a task needs many forward
solves, beyond the point at which their offline cost is repaid, and where classical surrogates fail, as at moving
fronts; they probably also help at field scale with high-dimensional inputs, which our cases did not reach. They do
not help for a single forward solve that a classical solver can do, and learned components inside classical solvers
offer modest but credible gains. Whether a learned solver helps is therefore a property of the task, the competitor
and the costs counted rather than of the method alone, and the way to tell is to score it against a verified
reference and the cheapest adequate classical solver, at equal accuracy, on the quantities the engineer reads. The
published literature cannot yet support that judgement: more than half of the audited studies compare with no
classical solver, and none combines an efficient classical baseline with a comparison at equal accuracy or runtime,
so its claims of superiority are best read as upper bounds.

The verified case studies show where these conditions come from, within their scope of one to three parameters in
one- and two-dimensional domains and neural operators in a default configuration. The hardest competitor for a
learned surrogate was not the simulator but a classical reduced-order model built from the same data, which was at
least as accurate, and cheaper, in every diffusion-dominated family; the neural operators did better only on a
moving shock, where linear reduced bases fail (P2, P5). Measured against the cheapest equally accurate classical
solver rather than the one that produced their training data, the operators repaid their offline cost only after
thousands to tens of thousands of queries (P1). Physics added to the loss did not help in the formulations tested:
the standard physics-informed network missed every accuracy target, and the strong-form residual made a DeepONet
worse in every family (P3). The evaluation itself changed the conclusions: a grossly wrong reference was enough to
reverse the ranking of the methods, and average errors hid spurious flow-regime transitions in the pressure
derivative (P4).

For these conditions to be recognised in practice, evaluations have to change. We recommend that every claim of
superiority over classical methods be made against a verified reference and against the cheapest classical solver
adequate for the problem, at equal accuracy or runtime; that surrogates also be compared with a reduced-order model
built from the same data; and that every offline cost be counted and the break-even number of queries stated.
Errors should include the quantities engineers read, such as the pressure derivative in well testing. The decision
framework and the 13-item reporting checklist of this review put these requirements in a form that practitioners,
researchers and reviewers can use.

The most pressing research needs are verified benchmarks at field scale with heterogeneous inputs, tests of
better-conditioned ways of building physics into learned solvers, verified references for coupled flow and
geomechanics, and inversion workflows that carry the surrogate's error into the uncertainty. The benchmark suite
released with this review, with verified references for parabolic, hyperbolic and coupled problems, is offered as
a common starting point, so that new learned solvers can be judged on the same footing as the classical methods
they aim to replace.

\hypertarget{credit-authorship-contribution-statement}{%
\section*{CRediT authorship contribution statement}\label{credit-authorship-contribution-statement}}
\addcontentsline{toc}{section}{CRediT authorship contribution statement}

\textbf{Yingchao Huang:} Conceptualization, Methodology, Software, Investigation, Data curation, Formal analysis,
Funding acquisition, Visualization, Writing -- original draft, Writing -- review \& editing. \textbf{Mengyuan Peng:} Conceptualization,
Methodology, Investigation, Data curation, Validation, Writing -- original draft, Writing -- review \& editing.
\textbf{Shanshan Yao:} Funding acquisition, Validation, Formal analysis, Visualization, Writing -- review \&
editing. \textbf{Fanhua Zeng:} Validation, Writing -- review \& editing.

\hypertarget{acknowledgements}{%
\section*{Acknowledgements}\label{acknowledgements}}
\addcontentsline{toc}{section}{Acknowledgements}

This research was supported by funding from Saskatchewan Polytechnic, Faculty of Digital Innovation, Arts and
Sciences, the 2026 Applied Research Release Time (ARRT) Fund from Saskatchewan Polytechnic, and the NSERC
Discovery Grant Program (RGPIN-2025-05186).

\hypertarget{declaration-of-competing-interest}{%
\section*{Declaration of Competing Interest}\label{declaration-of-competing-interest}}
\addcontentsline{toc}{section}{Declaration of Competing Interest}

The authors declare that they have no known competing financial interests or personal relationships that could have
appeared to influence the work reported in this paper.

\hypertarget{data-and-code-availability}{%
\section*{Data and Code Availability}\label{data-and-code-availability}}
\addcontentsline{toc}{section}{Data and Code Availability}

The benchmark suite will be released on GitHub on acceptance, with the code under the MIT licence and the data under CC BY 4.0. It contains:

\begin{itemize}
\tightlist
\item
  the code for every method;
\item
  the reference solutions and their verification scripts;
\item
  the job specifications and per-run metrics of all 507 runs;
\item
  the tables and scripts behind every number and figure in Section~\ref{case-study-a-verified-benchmark-across-pde-types}.
\end{itemize}

The review material released with it:

\begin{itemize}
\tightlist
\item
  the search protocol and the codebook, with all their dated versions (S12);
\item
  the search strings and the search log;
\item
  the screening and coding sheets, with identifiers, decisions and codes (Tables S10 and S11);
\item
  the known-item list.
\end{itemize}

Before acceptance, the code is available to the editor and reviewers on request.

\hypertarget{declaration-of-generative-ai}{%
\section*{Declaration of generative AI and AI-assisted technologies in the manuscript preparation process}\label{declaration-of-generative-ai}}
\addcontentsline{toc}{section}{Declaration of generative AI and AI-assisted technologies in the manuscript preparation process}

Before submission, the authors used Claude Opus 5.5 (Anthropic) to conduct a critical review of the manuscript and
to help restructure and edit its text, and addressed the issues raised at their own discretion. The authors also used Claude Opus 4.8 and Claude Opus 5.5 to assist in writing and testing the code of the benchmark suite
(Section~\ref{case-study-a-verified-benchmark-across-pde-types}). The code was reviewed and tested by the authors,
the reference solutions were verified independently of that code (Section~\ref{reference-solutions-and-their-verification}, Table~\ref{tab:verification}), and every number reported was produced by the released scripts. After using these tools, the authors reviewed and edited the content as needed and take full responsibility for the content of the published article. The authors accept sole responsibility for the integrity of the research.

\bibliographystyle{elsarticle-num}
\bibliography{pde_bib}
\end{document}


\begin{center}{\Large\bfseries Supplementary Material}\\[4pt]AI-Based, Hybrid and Classical PDE Solvers for Porous-Media Flow in Petroleum Engineering: A Critical Systematic Review with Verified Case Studies\end{center}
\hypertarget{s1.-case-settings}{%
\subsection*{S1. Case settings}\label{s1.-case-settings}}
\addcontentsline{toc}{subsection}{S1. Case settings}

\hypertarget{cases-13}{%
\subsubsection*{Cases 1--3}\label{cases-13}}
\addcontentsline{toc}{subsubsection}{Cases 1--3}

\textbf{Table S1a. The three fractured-well families.}

\begin{longtable}{@{}
  >{\raggedright\arraybackslash}p{(\columnwidth - 12\tabcolsep) * \real{0.1129}}
  >{\raggedright\arraybackslash}p{(\columnwidth - 12\tabcolsep) * \real{0.1774}}
  >{\raggedright\arraybackslash}p{(\columnwidth - 12\tabcolsep) * \real{0.1935}}
  >{\raggedright\arraybackslash}p{(\columnwidth - 12\tabcolsep) * \real{0.1935}}
  >{\raggedright\arraybackslash}p{(\columnwidth - 12\tabcolsep) * \real{0.1452}}
  >{\raggedright\arraybackslash}p{(\columnwidth - 12\tabcolsep) * \real{0.0484}}
  >{\raggedright\arraybackslash}p{(\columnwidth - 12\tabcolsep) * \real{0.1290}}@{}}
\toprule\noalign{}
\begin{minipage}[b]{\linewidth}\raggedright
\end{minipage} & \begin{minipage}[b]{\linewidth}\raggedright
Case 1
\end{minipage} & \begin{minipage}[b]{\linewidth}\raggedright
Case 2
\end{minipage} & \begin{minipage}[b]{\linewidth}\raggedright
Case 3A
\end{minipage} & \begin{minipage}[b]{\linewidth}\raggedright
Case 3B / 3B-low
\end{minipage} & \begin{minipage}[b]{\linewidth}\raggedright
\end{minipage} & \begin{minipage}[b]{\linewidth}\raggedright
\end{minipage} \\
\midrule\noalign{}
\endhead
\bottomrule\noalign{}
\endlastfoot
source & \citet{yao2013modeling}, Section 4.1, Fig. 4.4 & \citet{yao2019modeling}, Ch. 4, Table 4.2a, Fig. 4.6 & \citet{yao2019modeling}, Ch. 5, Fig. 5.8 & \citet{yao2019modeling}, Ch. 5, Fig. 5.9 & & \\
reservoir & 600 × 300 × 50 m, closed & 1400 × 300 × 100 m, closed & 1600 × 300 × 50 m, closed, two permeability zones & 160 × 300 × 50 m, closed, inner and outer zones & & \\
fractures & 4, \(x_{f}\) = 50 m & 10, \(x_{f}\) = 100 m & 10, \(x_{f}\) = 70 m, spacing 160 m & 1, \(x_{f}\) = 70 m & & \\
zones & --- & --- & background k\(_{1}\) = 0.01 md; strip 160 ≤ x ≤ 320 m (the drainage area of fracture 2) with k\(_{2}\) & inner band between the fracture tips, \textbar y − 150 m\textbar{} ≤ 70 m, with k\(_{2}\); outer zone k\(_{1}\) = 0.01 md & & \\
fracture conductivity & constant, \(C_{fD}\) = 30 398 & stress-dependent, \(C_{fD}\),i = 40: \(F_{c}\)/\(F_{ci}\) = exp{[}−\(d_{fi}\)(1 − e\^{}(−β K\(_{0}\) Δp))/β{]} & constant, \(C_{fD}\) = 85.7 & constant, \(C_{fD}\) = 85.7 (relative to k\(_{1}\)) & & \\
well control & constant rate & constant bottomhole pressure (Δp\_w = 40 MPa) & constant rate & constant rate & & \\
output & wellbore \(p_{D}\)(\(t_{D}\)) & rate q(t) & wellbore \(p_{D}\)(\(t_{D}\)) & wellbore \(p_{D}\)(\(t_{D}\)) & & \\
reference point & \(C_{fD}\) = 30 398 & \(d_{fi}\) = 5.5×10\(^{-8}\), β = 10\(^{-8}\) Pa\(^{-1}\) & k\(_{2}\)/k\(_{1}\) = 10, \(C_{fD}\) = 85.7 & k\(_{2}\)/k\(_{1}\) = 10 (3B) or 0.1 (3B-low), \(C_{fD}\) = 85.7 & & \\
operator problem: parameters and box & log\(_{10}\) \(C_{fD}\) ∈ {[}1, 5{]}, number of fractures ∈ \{1, 2, 4, 6, 8\} & log\(_{10}\) \(d_{fi}\) ∈ {[}−8.5, −6.5{]}, log\(_{10}\) β ∈ {[}−9.5, −7.0{]} & log\(_{10}\) k\(_{2}\)/k\(_{1}\) ∈ {[}−1, 2{]}, log\(_{10}\) \(C_{fD}\) ∈ {[}1, 3{]} & log\(_{10}\) k\(_{2}\)/k\(_{1}\) ∈ {[}−1.5, 1.5{]}, log\(_{10}\) \(C_{fD}\) ∈ {[}1, 3{]} & & \\
training curves (SA) & 400 (80 \% training, 20 \% held out) & 320 & 800 (32 contrasts × 25 \(C_{fD}\)) & 1000 (40 contrasts × 25 \(C_{fD}\)) & & \\
time window & \(t_{D}\) 10\(^{-4}\)--10\(^{2}\) & 1--6000 d & \(t_{D}\) 10\(^{-4}\)--10\(^{2}\) & \(t_{D}\) 10\(^{-4}\)--10\(^{2}\) & & \\
\end{longtable}
\addtocounter{table}{-1}

\textbf{Notes on the settings:}

\begin{itemize}
\tightlist
\item
  \textbf{Reference length and dimensionless groups:} \(L_{r}\) = \(x_{f}\). The constant-rate cases report \(p_{D}\); Case 2 reports
  the rate.
\item
  \textbf{Case 3:} the zones differ only in permeability (φc\_t uniform), so the diffusivity contrast equals the
  permeability contrast. \(t_{D}\) and \(C_{fD}\) use the background permeability k\(_{1}\).
\item
  \textbf{Case 2:}

  \begin{itemize}
  \tightlist
  \item
    \(c_{t}\) is the formation compressibility, as in the source; \(c_{t}\) Δp\_w = 5.8×10\(^{-3}\), so the slightly
    compressible reservoir equation holds to about 0.6 \%.
  \item
    Only the fracture conductivity is stress-sensitive. Matrix permeability and porosity are constant, so the
    reservoir equation stays linear.
  \end{itemize}
\item
  \textbf{None of the cases} includes wellbore storage, skin or direct reservoir inflow to the wellbore, as in
  their sources.
\end{itemize}

\hypertarget{cases-45}{%
\subsubsection*{Cases 4--5}\label{cases-45}}
\addcontentsline{toc}{subsubsection}{Cases 4--5}

\textbf{Table S1b. Buckley--Leverett displacement and poroelastic consolidation.}

\begin{longtable}{@{}
  >{\raggedright\arraybackslash}p{(\columnwidth - 6\tabcolsep) * \real{0.1148}}
  >{\raggedright\arraybackslash}p{(\columnwidth - 6\tabcolsep) * \real{0.2951}}
  >{\raggedright\arraybackslash}p{(\columnwidth - 6\tabcolsep) * \real{0.2951}}
  >{\raggedright\arraybackslash}p{(\columnwidth - 6\tabcolsep) * \real{0.2951}}@{}}
\toprule\noalign{}
\begin{minipage}[b]{\linewidth}\raggedright
\end{minipage} & \begin{minipage}[b]{\linewidth}\raggedright
Case 4: Buckley--Leverett
\end{minipage} & \begin{minipage}[b]{\linewidth}\raggedright
Case 5a: Terzaghi
\end{minipage} & \begin{minipage}[b]{\linewidth}\raggedright
Case 5b: Mandel
\end{minipage} \\
\midrule\noalign{}
\endhead
\bottomrule\noalign{}
\endlastfoot
problem & 1-D incompressible two-phase displacement, no gravity or capillarity: ∂S/∂t + ∂f(S)/∂x = 0, S(x, 0) = 0, S(0, t) = 1; x in pore volumes, t in pore volumes injected (PVI) & a column of height H loaded by σ\(_{0}\) at its drained top at t = 0\(^{+}\); fixed, impermeable base & a plane-strain slab of half-width a squeezed at t = 0\(^{+}\) between rigid, frictionless, impermeable plates; lateral faces drained and traction-free \\
constitutive law & Corey fractional flow f(S) = S\^{}nw / (S\^{}nw + (1 − S)\^{}no / R), R the viscosity ratio & Biot, small strain, constant coefficients \citep{detournay1993fundamentals} & as Terzaghi \\
reduced equation & --- & \(\tilde{p}\)\_t = c* \(\tilde{p}\)\_xx & \(\tilde{p}\)\_t + γ d⟨\(\tilde{p}\)⟩/dt = c* \(\tilde{p}\)\_xx (non-local), γ = (ν\_u − ν)/(1 − ν\_u) \\
parameters and box & (log\(_{10}\) R, \(n_{w}\), \(n_{o}\)) ∈ {[}0, 2{]} × {[}1.5, 4{]} × {[}1.5, 4{]} & (ν, ν\_u − ν, log\(_{10}\) c*) ∈ {[}0.1, 0.3{]} × {[}0.05, 0.18{]} × {[}−1, 0.5{]} & as Terzaghi (γ = 0.06--0.35) \\
reference point & R = 10, \(n_{w}\) = \(n_{o}\) = 2 & ν = 0.2, ν\_u = 0.35, c* = 1 & as Terzaghi \\
output & saturation profiles at t = 0.1, 0.2, 0.3, 0.5, 0.8, 1.2 PVI, cell averages on 200 cells & \(\tilde{p}\) = p/p\(_{0}\) on 101 nodes × 21 times (t = 0.01--1, 10 per decade) & as Terzaghi \\
measures & profile L1 (mean over times); front position (where S crosses S*/2); breakthrough time & field maximum; pressure at the no-flow end; settlement & as Terzaghi, plus the Mandel--Cryer peak \\
exact solution & entropy solution: Welge tangent for the shock saturation S*, rarefaction x/t = f′(S) behind it & series in cos(α\_n x) with α\_n = (n − ½)π, 400 terms & the same series with tan α\_n = ((1 + γ)/γ) α\_n \citep{mandel1953consolidation, abousleiman1996mandel} \\
grid solvers & first-order upwind and MUSCL-minmod finite volumes with SSP-RK2, 100 / 200 / 400 cells & coupled FEM (P2 displacement, P1 pressure, monolithic) and cell-centred FVM of the pressure form, 50 / 100 / 200 elements; variable-step BDF2 & as Terzaghi; FEM carries the global vertical strain as one extra unknown \\
data for the surrogates & 400 Latin-hypercube samples (training pool), 100 test samples drawn separately & 400 / 100 & 400 / 100 (one model per problem) \\
\end{longtable}
\addtocounter{table}{-1}

\begin{itemize}
\tightlist
\item
  \textbf{In the consolidation problems} Skempton's B and the shear modulus scale out of \(\tilde{p}\) and of the normalised
  displacements; only ν and ν\_u remain, through η = \(M_{d}\)/\(M_{u}\) and γ. Terzaghi is the γ = 0 member of the
  Mandel family.
\item
  \textbf{Verification} of the exact solutions and of the grid solvers is summarised in Table 5 of the main text; the grid solvers
  converge at second order in space and time (Case 5) and at the expected sub-first order with a shock
  (Case 4).
\end{itemize}

\hypertarget{s2.-the-standard-strong-form-pinn}{%
\subsection*{S2. The standard strong-form PINN}\label{s2.-the-standard-strong-form-pinn}}
\addcontentsline{toc}{subsection}{S2. The standard strong-form PINN}

The problem is the same as the SA's, in dimensionless strong form:

\begin{itemize}
\tightlist
\item
  \textbf{reservoir:} ∂u/∂t = ∇·(κ∇u) for the drawdown u in a closed rectangle (half domain by symmetry about the
  well line), with κ piecewise constant in Case 3;
\item
  \textbf{fractures:} lines of zero storage and conductivity \(C_{fD}\), with u continuous across them;
\item
  \textbf{boundaries:} no flow on the outer box;
\item
  \textbf{well:} equal drawdown at every fracture--well junction and unit total rate in the rate cases; u = 1 at
  every junction in Case 2, with the rate read from the junction fluxes;
\item
  \textbf{initial condition:} u = 0.
\end{itemize}

\textbf{Ingredients} (established ones only, with no problem-specific tricks):

\begin{itemize}
\tightlist
\item
  \textbf{domain decomposition} (XPINN; \citep{jagtap2020extended}): one tanh MLP (4 × 64) per rectangular
  subdomain, cut at fracture planes and permeability edges, with continuity of u and of the normal flux at the
  interfaces;
\item
  \textbf{inputs and scaling:} log-time input, with residuals written in ln t and scaled by the solution's own
  magnitude;
\item
  \textbf{collocation:} resampled every step, uniform plus clustered toward fracture planes and tips;
\item
  \textbf{fracture equations in mixed form:} a second network gives the flux along each fracture, zero at the tip.
  Darcy's law is written as a gradient condition, the leak-off balance links it to the reservoir flux, and the
  total rate is imposed exactly (softmax over the fractures);
\item
  \textbf{loss weights:} constraints 10, well conditions 100, adapted by learning-rate annealing \citep{wang2021understanding};
\item
  \textbf{training:} Adam with cosine decay (50 000 steps), then L-BFGS (1000 iterations), in float64, 3 seeds.
\end{itemize}

\textbf{Verification on an exact solution.} One fracture spans the full height of a closed half box (the ``slab''),
for which the drawdown is known in closed form.

\begin{itemize}
\tightlist
\item
  \textbf{Every loss term vanishes on the exact solution:} the PDE residual is 10\(^{-18}\), and the interface, fracture,
  tip, junction and rate terms are 10\(^{-46}\)--0.
\item
  \textbf{One implementation fault was found this way and fixed:} clustered collocation points had been clipped
  onto subdomain edges.
\item
  \textbf{Two conditioning faults of the textbook form were removed:}

  \begin{itemize}
  \tightlist
  \item
    the junction rate as \(C_{fD}\) times a small gradient, which amplifies gradient errors 10\(^{4}\) times;
  \item
    a soft total-rate term that loses to the constraint weights.
  \end{itemize}

  Together they improved the slab error from 78 \% to 40 \% (3000 steps).
\end{itemize}

\textbf{The remaining failure is the multiscale one:}

\begin{itemize}
\tightlist
\item
  \textbf{Fronts of very different widths:} the √t diffusion front is 0.01 wide at \(t_{D}\) = 10\(^{-4}\) in a box of size 1,
  so one network over six decades of time must represent fronts three orders of magnitude apart in width;
\item
  \textbf{then a boundary-dominated period,} with u ∝ t, added by the closed box;
\item
  \textbf{documented before:} this is the failure class of spectral bias and loss imbalance \citep{krishnapriyan2021characterizing, wang2021understanding}.
\end{itemize}

\textbf{Table S2. Strong-form PINN on Cases 1--3, by loss weighting} (maximum error, mean / worst of 3 seeds;
best checkpoint during training, seed 0, the checkpoint with the lowest median error).

\begin{longtable}{@{}
  >{\raggedright\arraybackslash}p{(\columnwidth - 8\tabcolsep) * \real{0.0678}}
  >{\raggedright\arraybackslash}p{(\columnwidth - 8\tabcolsep) * \real{0.2712}}
  >{\raggedright\arraybackslash}p{(\columnwidth - 8\tabcolsep) * \real{0.1525}}
  >{\raggedright\arraybackslash}p{(\columnwidth - 8\tabcolsep) * \real{0.3390}}
  >{\raggedright\arraybackslash}p{(\columnwidth - 8\tabcolsep) * \real{0.1695}}@{}}
\toprule\noalign{}
\begin{minipage}[b]{\linewidth}\raggedright
case
\end{minipage} & \begin{minipage}[b]{\linewidth}\raggedright
weights
\end{minipage} & \begin{minipage}[b]{\linewidth}\raggedright
max error
\end{minipage} & \begin{minipage}[b]{\linewidth}\raggedright
best checkpoint: median / max
\end{minipage} & \begin{minipage}[b]{\linewidth}\raggedright
largest weight
\end{minipage} \\
\midrule\noalign{}
\endhead
\bottomrule\noalign{}
\endlastfoot
1 & learning-rate annealing & 98.6 / 99.9 \% & 5.9 / 59 \% (step 3000) & 4×10\(^{19}\) \\
1 & fixed & 77.2 / 77.8 \% & 12.9 / 44 \% (step 3000) & 100 \\
2 & annealing & 100 / 100 \% & --- (non-positive values) & 2×10\(^{7}\) \\
2 & fixed & 99.1 / 99.3 \% & --- & 100 \\
3A & annealing & 99.9 / 99.9 \% & 17 / 74 \% (step 4500) & 8×10\(^{19}\) \\
3A & fixed & 87.5 / 89.3 \% & 17 / 72 \% (step 7000) & 100 \\
3B & annealing & 99.8 / 100 \% & 28 / 88 \% (step 1000) & 4×10\(^{26}\) \\
3B & fixed & 94.1 / 95.2 \% & 14 / 94 \% (step 4500) & 100 \\
3B-low & annealing & 99.9 / 100 \% & 32 / 52 \% (initial network) & 3×10\(^{65}\) \\
3B-low & fixed & 65.3 / 68.4 \% & 32 / 52 \% (initial network) & 100 \\
\end{longtable}
\addtocounter{table}{-1}

\textbf{Capped and frozen annealing} (seed 0): Case 1 78.8 \% and 77.6 \%; Case 3B 90.3 \% and 92.2 \%.

\begin{itemize}
\tightlist
\item
  \textbf{How the weighting was chosen:} on the slab control and the physics residual only, never on the
  reference.
\item
  \textbf{What changes with fixed weights:} the PDE loss ends 10--3000 times lower than with annealing (Cases 1, 2
  and 3B-low), yet the solution stays wrong.
\end{itemize}

\hypertarget{s3.-additional-checks-of-the-classical-baselines}{%
\subsection*{S3. Additional checks of the classical baselines}\label{s3.-additional-checks-of-the-classical-baselines}}
\addcontentsline{toc}{subsection}{S3. Additional checks of the classical baselines}

\textbf{BIE direct solve: refinement} (maximum error against the converged SA; base resolution in bold).

\begin{longtable}{@{}
  >{\raggedright\arraybackslash}p{(\columnwidth - 4\tabcolsep) * \real{0.0667}}
  >{\raggedright\arraybackslash}p{(\columnwidth - 4\tabcolsep) * \real{0.5000}}
  >{\raggedright\arraybackslash}p{(\columnwidth - 4\tabcolsep) * \real{0.4333}}@{}}
\toprule\noalign{}
\begin{minipage}[b]{\linewidth}\raggedright
case
\end{minipage} & \begin{minipage}[b]{\linewidth}\raggedright
segments per wing: 5 / 10 / 20 / 40 / 80
\end{minipage} & \begin{minipage}[b]{\linewidth}\raggedright
nodes per decade: 10 / 20 / 40 / 80
\end{minipage} \\
\midrule\noalign{}
\endhead
\bottomrule\noalign{}
\endlastfoot
1 & 0.76 / 0.22 / \textbf{0.32} / 0.64 / 0.68 \% & 0.55 / \textbf{0.32} / 0.18 / 0.096 \% \\
2 & 4.1 / 1.1 / \textbf{0.20} / 1.4 / 1.6 \% & 0.21 / \textbf{0.20} / 0.17 / 0.15 \% \\
3A & 1.3 / \textbf{0.36} / 0.086 / 0.016 / --- \% & 0.34 / \textbf{0.36} / 0.36 / 0.36 \% \\
3B & 3.1 / 0.84 / \textbf{0.17} / 0.028 / 0.006 \% & 0.13 / \textbf{0.17} / 0.18 / 0.19 \% \\
3B-low & 4.1 / 1.1 / \textbf{0.29} / 0.078 / 0.024 \% & 0.28 / \textbf{0.29} / 0.29 / 0.29 \% \\
\end{longtable}
\addtocounter{table}{-1}

\begin{itemize}
\tightlist
\item
  \textbf{Case 3:} second order in the segment size; the Richardson-extrapolated solution matches the SA to
  0.005--0.018 \%.
\item
  \textbf{Case 1:} the late-time step systems grow more ill-conditioned with more segments. With a smoothness
  penalty whose weight is chosen by flux admissibility, the 20-segment solve reaches 0.08 \%.
\item
  \textbf{Case 2:} the error after 1000 d, where the rate is below 0.2 \% of its initial value, grows at 40 and 80
  segments; before 1000 d it stays at or below 0.25 \%.
\end{itemize}

\textbf{SA with kernels reused (Case 1).} Only \(C_{fD}\) changes between Case 1 queries, so the Laplace-domain
reservoir kernels can be computed once and reused (median of 20 repeats, same machine):

\begin{longtable}{@{}
  >{\raggedright\arraybackslash}p{(\columnwidth - 6\tabcolsep) * \real{0.4333}}
  >{\raggedright\arraybackslash}p{(\columnwidth - 6\tabcolsep) * \real{0.1500}}
  >{\raggedright\arraybackslash}p{(\columnwidth - 6\tabcolsep) * \real{0.3167}}
  >{\raggedright\arraybackslash}p{(\columnwidth - 6\tabcolsep) * \real{0.1000}}@{}}
\toprule\noalign{}
\begin{minipage}[b]{\linewidth}\raggedright
SA resolution
\end{minipage} & \begin{minipage}[b]{\linewidth}\raggedright
from scratch
\end{minipage} & \begin{minipage}[b]{\linewidth}\raggedright
kernels reused (setup once)
\end{minipage} & \begin{minipage}[b]{\linewidth}\raggedright
max error
\end{minipage} \\
\midrule\noalign{}
\endhead
\bottomrule\noalign{}
\endlastfoot
training data (20 segments per wing) & 6.4 s & 18 ms (7.6 s) & 0.041 \% \\
converged (40 segments per wing) & 26 s & 69 ms (31 s) & reference \\
\end{longtable}
\addtocounter{table}{-1}

In Cases 2 and 3 no such reuse exists, because the parameters enter a nonlinear time march (Case 2) or the
kernel itself (Case 3).

\textbf{FNO capacity.} The FNO retrained at width 64 (0.22--0.28 M parameters, 12--16 modes; everything else
unchanged):

\begin{itemize}
\tightlist
\item
  \textbf{Accuracy:} 0.20 / 0.54 / 0.68 / 0.60 / 0.26 \% maximum error (worst seed; Cases 1, 2, 3A, 3B, 3B-low),
  against 0.22 / 0.55 / 0.73 / 1.12 / 0.61 \% at width 32.
\item
  \textbf{Smoothness:} extra curvature-sign changes 4 / 14 / 1 / 5 / 6 (τ = 10\(^{-4}\)).
\item
  \textbf{Training cost:} about the same, 59--65 s per seed.
\end{itemize}

\hypertarget{s4.-settings-of-the-learned-methods}{%
\subsection*{S4. Settings of the learned methods}\label{s4.-settings-of-the-learned-methods}}
\addcontentsline{toc}{subsection}{S4. Settings of the learned methods}

Every learned method was trained with 3 seeds (0, 1, 2) on the same machine. Settings were fixed before
scoring and tuned only on data or controls that exclude the test set.

\textbf{POD+RBF} (all cases):

\begin{itemize}
\tightlist
\item
  \textbf{Basis:} proper orthogonal decomposition of the centred training outputs (log values in Cases 1--3).
\item
  \textbf{Interpolation:} each coefficient is interpolated over the scaled parameters by radial basis functions.
\item
  \textbf{Tuning:} the number of modes (4--48), the kernel (thin-plate spline, cubic, quintic or linear) and the
  smoothing were chosen on a random 20 \% validation split inside the training set, then refit on the whole
  training set.
\end{itemize}

\textbf{FNO} (all cases):

\begin{itemize}
\tightlist
\item
  \textbf{Network:} a one-dimensional Fourier neural operator \citep{li2021fourier}, width 32, 16 modes, 4 Fourier
  layers.
\item
  \textbf{Training:} Adam, learning rate 10\(^{-3}\) with cosine decay, batch 32, 20 000 steps.
\item
  \textbf{Cases 1--3:}

  \begin{itemize}
  \tightlist
  \item
    \textbf{Input and output:} the parameters, broadcast over a log-time grid; the output is log y.
  \item
    \textbf{Loss:} the data misfit, plus three penalties from the training curves' own properties:

    \begin{itemize}
    \tightlist
    \item
      monotonicity (weight 10);
    \item
      smoothness, a third-difference term (weight 10\(^{-5}\) in Cases 1--2, 3×10\(^{-5}\) in 3A, 3×10\(^{-6}\) in 3B);
    \item
      the pseudo-steady material-balance slope (weight 1; Cases 1 and 3).
    \end{itemize}
  \end{itemize}

  These penalties need no governing equation, so the FNO stays a data-driven operator.
\item
  \textbf{Cases 4--5:} the operator maps along x (the parameters broadcast, plus x) to the output times as
  channels, with a mean-squared-error loss on S or \(\tilde{p}\) only.
\item
  \textbf{Capacity check:} width 64, Table S3.
\end{itemize}

\textbf{DeepONet} (all cases; \citep{lu2021learning}):

\begin{itemize}
\tightlist
\item
  \textbf{Networks:} branch and trunk MLPs, 4 × 128 tanh, with 64 basis functions.
\item
  \textbf{Cases 1--3:} the trunk input is the scaled log time; the losses and weights are the FNO's, so the FNO and
  DeepONet differ only in architecture.
\item
  \textbf{Cases 4--5:} the trunk input is (x, t), or (x, log t) in Case 5; mean-squared-error loss.
\item
  \textbf{Training:} as the FNO's.
\end{itemize}

\textbf{Standard PINN:}

\begin{itemize}
\tightlist
\item
  \textbf{Cases 1--3:} S2.
\item
  \textbf{Case 4:}

  \begin{itemize}
  \tightlist
  \item
    \textbf{Network:} an MLP (6 × 64, tanh) for S(x, t), in float64.
  \item
    \textbf{Loss:} the residual of \(S_{t}\) + f(S)\_x − εS\_xx at 4096 random interior points resampled every step,
    plus the initial and inlet conditions (weight 10 each).
  \item
    \textbf{Viscosity:} ε = 0, 0.0025 (the value used by \citep{fuks2020limitations}) and 0.01.
  \item
    \textbf{Training:} Adam with cosine decay, 20 000 steps.
  \end{itemize}
\item
  \textbf{Case 5:}

  \begin{itemize}
  \tightlist
  \item
    \textbf{Network:} an MLP (6 × 64, tanh), float64, in two forms. The coupled form outputs displacement and
    pressure and enforces equilibrium and flow; the pressure-only form solves the reduced (non-local)
    equation.
  \item
    \textbf{Loss:} residuals at 64 random times × 64 random positions, resampled every step; the non-local mean
    pressure by 32-point Gauss--Legendre quadrature; plus the initial and boundary conditions (weight 10
    each).
  \item
    \textbf{Training:} as Case 4.
  \end{itemize}
\end{itemize}

\textbf{PI-DeepONet} \citep{wang2021learning}:

\begin{itemize}
\tightlist
\item
  \textbf{Cases 1--3:} the strong-form physics and fracture form of S2, on the same subdomains, with a shared branch
  network over the scaled parameters and one trunk network per subdomain. Each step takes the strong-form
  losses at 2 random parameter sets plus 4 SA training curves of the corresponding FNO; 20 000 steps.
\item
  \textbf{Cases 4--5:} the DeepONet above, trained on the PINN's residual at 4 random parameter sets per step
  (Case 4 with ε = 0.0025) plus 8 training samples per step (data weight 1); 20 000 steps.
\end{itemize}

\hypertarget{s5.-search-strings-all-searched-on-13-november-2026}{%
\subsection*{S5. Search strings (all searched on 13 November 2026)}\label{s5.-search-strings-all-searched-on-13-november-2026}}
\addcontentsline{toc}{subsection}{S5. Search strings (all searched on 13 November 2026)}

\textbf{Scopus} (Advanced document search; the limits are part of the string).

Tier 1 (Q-S1):

\begin{verbatim}
TITLE-ABS-KEY( "physics-informed neural network*" OR "physics informed neural network*" OR pinn OR pinns
 OR "physics-informed machine learning" OR "physics-informed deep learning"
 OR "physics-informed neural operator*" OR "neural operator*" OR "Fourier neural operator*"
 OR deeponet* OR "deep operator network*" OR "theory-guided neural network*"
 OR "physics-guided neural network*" OR "physics-constrained neural network*"
 OR "physics-constrained deep learning" OR "boundary integral neural network*" )
AND TITLE-ABS-KEY( reservoir* OR "porous media" OR "porous medium" OR subsurface OR darcy
 OR "well test*" OR "pressure transient*" OR "rate transient*" OR "multiphase flow" OR "two-phase flow"
 OR "Buckley-Leverett" OR poroelastic* OR "history match*" OR waterflood* OR "fractured well*"
 OR "horizontal well*" OR "hydraulic fractur*" OR shale OR "tight gas" OR "tight oil" OR "stress-sensitiv*"
 OR "CO2 storage" OR "CO2 sequestration" OR "carbon storage" OR "carbon sequestration"
 OR "geological storage" OR "hydrogen storage" OR "underground hydrogen" OR geothermal )
AND NOT TITLE-ABS-KEY( "reservoir computing" OR "reservoir operation*" )
AND PUBYEAR > 2018
AND ( LIMIT-TO ( LANGUAGE , "English" ) )
AND ( LIMIT-TO ( DOCTYPE , "ar" ) OR LIMIT-TO ( DOCTYPE , "cp" ) OR LIMIT-TO ( DOCTYPE , "re" ) )
\end{verbatim}

Tier 2 (Q-S2):

\begin{verbatim}
TITLE-ABS-KEY( "graph neural network*" OR "deep learning" OR "deep neural network*"
 OR "convolutional neural network*" OR "U-Net" OR "encoder-decoder" OR "recurrent neural network*" OR lstm )
AND TITLE-ABS-KEY( "surrogate model*" OR "proxy model*" OR "partial differential equation*"
 OR "reservoir simulat*" OR "numerical simulat*" OR "flow simulat*" OR emulator* )
AND TITLE-ABS-KEY( reservoir* OR "porous media" OR "porous medium" OR subsurface OR darcy
 OR "well test*" OR "pressure transient*" OR "rate transient*" OR "multiphase flow" OR "two-phase flow"
 OR "Buckley-Leverett" OR poroelastic* OR "history match*" OR waterflood* OR "fractured well*"
 OR "horizontal well*" OR "hydraulic fractur*" OR shale OR "tight gas" OR "tight oil" OR "stress-sensitiv*"
 OR "CO2 storage" OR "CO2 sequestration" OR "carbon storage" OR "carbon sequestration"
 OR "geological storage" OR "hydrogen storage" OR "underground hydrogen" OR geothermal )
AND NOT TITLE-ABS-KEY( "reservoir computing" OR "reservoir operation*" )
AND PUBYEAR > 2018
AND ( LIMIT-TO ( LANGUAGE , "English" ) )
AND ( LIMIT-TO ( DOCTYPE , "ar" ) OR LIMIT-TO ( DOCTYPE , "cp" ) OR LIMIT-TO ( DOCTYPE , "re" ) )
\end{verbatim}

\textbf{Web of Science Core Collection} (Advanced Search; all ten editions of the subscription: SCI-EXPANDED,
SSCI, AHCI, CPCI-S, CPCI-SSH, BKCI-S, BKCI-SSH, ESCI, CCR-EXPANDED, IC). Refined to the document types
Article, Proceedings Paper, Review Article and Early Access, and to English.

Tier 1 (Q-W1):

\begin{verbatim}
TS=("physics-informed neural network*" OR "physics informed neural network*" OR PINN OR PINNs
 OR "physics-informed machine learning" OR "physics-informed deep learning"
 OR "physics-informed neural operator*" OR "neural operator*" OR "Fourier neural operator*"
 OR DeepONet* OR "deep operator network*" OR "theory-guided neural network*"
 OR "physics-guided neural network*" OR "physics-constrained neural network*"
 OR "physics-constrained deep learning" OR "boundary integral neural network*")
AND TS=(reservoir* OR "porous media" OR "porous medium" OR subsurface OR Darcy OR "well test*"
 OR "pressure transient*" OR "rate transient*" OR "multiphase flow" OR "two-phase flow" OR "Buckley-Leverett"
 OR poroelastic* OR "history match*" OR waterflood* OR "fractured well*" OR "horizontal well*"
 OR "hydraulic fractur*" OR shale OR "tight gas" OR "tight oil" OR "stress-sensitiv*" OR "CO2 storage"
 OR "CO2 sequestration" OR "carbon storage" OR "carbon sequestration" OR "geological storage"
 OR "hydrogen storage" OR "underground hydrogen" OR geothermal)
NOT TS=("reservoir computing" OR "reservoir operation*")
AND PY=(2019-2026)
\end{verbatim}

Tier 2 (Q-W2):

\begin{verbatim}
TS=("graph neural network*" OR "deep learning" OR "deep neural network*"
 OR "convolutional neural network*" OR "U-Net" OR "encoder-decoder" OR "recurrent neural network*" OR LSTM)
AND TS=("surrogate model*" OR "proxy model*" OR "partial differential equation*"
 OR "reservoir simulat*" OR "numerical simulat*" OR "flow simulat*" OR emulator*)
AND TS=(reservoir* OR "porous media" OR "porous medium" OR subsurface OR Darcy OR "well test*"
 OR "pressure transient*" OR "rate transient*" OR "multiphase flow" OR "two-phase flow" OR "Buckley-Leverett"
 OR poroelastic* OR "history match*" OR waterflood* OR "fractured well*" OR "horizontal well*"
 OR "hydraulic fractur*" OR shale OR "tight gas" OR "tight oil" OR "stress-sensitiv*" OR "CO2 storage"
 OR "CO2 sequestration" OR "carbon storage" OR "carbon sequestration" OR "geological storage"
 OR "hydrogen storage" OR "underground hydrogen" OR geothermal)
NOT TS=("reservoir computing" OR "reservoir operation*")
AND PY=(2019-2026)
\end{verbatim}

\textbf{OnePetro} (Advanced Search; journal articles and proceedings papers; 01/01/2019 to 13/11/2026). Each term
is searched in Title OR Abstract OR Keyword, as an exact phrase. The terms of one block are joined with OR;
blocks are joined with AND.

\begin{longtable}{@{}
  >{\raggedright\arraybackslash}p{(\columnwidth - 8\tabcolsep) * \real{0.1167}}
  >{\raggedright\arraybackslash}p{(\columnwidth - 8\tabcolsep) * \real{0.3833}}
  >{\raggedright\arraybackslash}p{(\columnwidth - 8\tabcolsep) * \real{0.0500}}
  >{\raggedright\arraybackslash}p{(\columnwidth - 8\tabcolsep) * \real{0.1167}}
  >{\raggedright\arraybackslash}p{(\columnwidth - 8\tabcolsep) * \real{0.3333}}@{}}
\toprule\noalign{}
\begin{minipage}[b]{\linewidth}\raggedright
query
\end{minipage} & \begin{minipage}[b]{\linewidth}\raggedright
blocks
\end{minipage} & \begin{minipage}[b]{\linewidth}\raggedright
\end{minipage} & \begin{minipage}[b]{\linewidth}\raggedright
\end{minipage} & \begin{minipage}[b]{\linewidth}\raggedright
\end{minipage} \\
\midrule\noalign{}
\endhead
\bottomrule\noalign{}
\endlastfoot
Q-O1 & physics-informed & & & \\
Q-O2 & PINN & & & \\
Q-O3 & neural operator & & & \\
Q-O4 & DeepONet & & & \\
Q-O5 & theory-guided OR physics-guided OR physics-constrained & & & \\
Q-O6 & graph neural network & & & \\
Q-O7 (tier 2) & (deep learning) AND (surrogate OR proxy) AND (simulation) & & & \\
Q-O8a--d (tier 2) & (convolutional neural network \textbar{} U-Net \textbar{} encoder-decoder \textbar{} LSTM, one per sub-query) AND (surrogate OR proxy) & & & \\
\end{longtable}
\addtocounter{table}{-1}

Q-O8 was run as four sub-queries, one per method term, whose union is the full query: the 18-row form
exceeded the search form's limit.

\textbf{arXiv} (public API, abstract field, submitted from 1 January 2019). Each of the 15 tier-1 method terms
(the phrases of Q-S1's first block) was combined with the domain terms, excluding ``reservoir computing''. The
records of all 15 queries were merged. Tier 2 was not run on arXiv.

\hypertarget{s6.-search-validation-known-papers}{%
\subsection*{S6. Search validation: known papers}\label{s6.-search-validation-known-papers}}
\addcontentsline{toc}{subsection}{S6. Search validation: known papers}

Papers known to be in scope before the search, checked against the merged records by DOI (or by exact
title where there is no DOI). All 21 were retrieved. The out-of-domain control, a study of machine learning
for fluid PDEs in general, was correctly not retrieved.

\begin{longtable}{@{}
  >{\raggedright\arraybackslash}p{(\columnwidth - 12\tabcolsep) * \real{0.1186}}
  >{\raggedright\arraybackslash}p{(\columnwidth - 12\tabcolsep) * \real{0.2373}}
  >{\raggedright\arraybackslash}p{(\columnwidth - 12\tabcolsep) * \real{0.2373}}
  >{\raggedright\arraybackslash}p{(\columnwidth - 12\tabcolsep) * \real{0.1695}}
  >{\raggedright\arraybackslash}p{(\columnwidth - 12\tabcolsep) * \real{0.0847}}
  >{\raggedright\arraybackslash}p{(\columnwidth - 12\tabcolsep) * \real{0.0678}}
  >{\raggedright\arraybackslash}p{(\columnwidth - 12\tabcolsep) * \real{0.0847}}@{}}
\toprule\noalign{}
\begin{minipage}[b]{\linewidth}\raggedright
paper
\end{minipage} & \begin{minipage}[b]{\linewidth}\raggedright
title
\end{minipage} & \begin{minipage}[b]{\linewidth}\raggedright
venue
\end{minipage} & \begin{minipage}[b]{\linewidth}\raggedright
DOI
\end{minipage} & \begin{minipage}[b]{\linewidth}\raggedright
group
\end{minipage} & \begin{minipage}[b]{\linewidth}\raggedright
retrieved
\end{minipage} & \begin{minipage}[b]{\linewidth}\raggedright
found in
\end{minipage} \\
\midrule\noalign{}
\endhead
\bottomrule\noalign{}
\endlastfoot
Liu et al.~2025 & Boundary-Integral Type Neural Network (BINN) for Flow Problems in Homogeneous Reservoirs & SPE Middle East Oil and Gas Show and Conference, MEOS, Proceedings & 10.2118/226989-ms & tier 1 & yes & OnePetro, Scopus \\
Rao et al.~2025 & Boundary-Integral Type Neural Network (BINN) for Flow Problems in Anisotropic Reservoirs & SPE Middle East Oil and Gas Show and Conference, MEOS, Proceedings & 10.2118/227536-ms & tier 1 & yes & OnePetro, Scopus \\
Balakrishna et al.~2021 & Physics informed deep learning for well test analysis & CEUR Workshop Proceedings & --- & tier 1 & yes & Scopus \\
Fan et al.~2025 & A framework of parallel physics-informed neural network with Laplace transform for well testing interpretation & Physics of Fluids & 10.1063/5.0245547 & tier 1 & yes & Scopus, WoS \\
Zhou et al.~2026 & ProxyInvNet: A Decoupled, Physics-Informed Inversion Framework for Well Test Interpretation of Carbonate Reservoirs & SPE Journal & 10.2118/232806-pa & tier 1 & yes & OnePetro, Scopus, WoS \\
Li et al.~2024 & Learning a CNN with the finite volume method for modelling fluid seepage flow under closed boundary & Geoenergy Science and Engineering & 10.1016/j.geoen.2024.213388 & tier 1 & yes & Scopus, WoS \\
Fuks and Tchelepi 2020 & Limitations of physics informed machine learning for nonlinear two-phase transport in porous media & Journal of Machine Learning for Modeling and Computing & 10.1615/jmachlearnmodelcomput.2020033905 & tier 1 & yes & Scopus \\
Fraces and Tchelepi 2021 & Physics Informed Deep Learning for Flow and Transport in Porous Media & SPE Reservoir Simulation Symposium Proceedings & 10.2118/203934-ms & tier 1 & yes & arXiv, OnePetro, Scopus \\
Haghighat et al.~2022 & Physics-informed neural network simulation of multiphase poroelasticity using stress-split sequential training & COMPUTER METHODS IN APPLIED MECHANICS AND ENGINEERING & 10.1016/j.cma.2022.115141 & tier 1 & yes & arXiv, Scopus, WoS \\
Wang et al.~2020 & Deep learning of subsurface flow via theory-guided neural network & Journal of Hydrology & 10.1016/j.jhydrol.2020.124700 & tier 1 & yes & arXiv, Scopus, WoS \\
Almajid and Abu-Al-Saud 2022 & Prediction of porous media fluid flow using physics informed neural networks & Journal of Petroleum Science and Engineering & 10.1016/j.petrol.2021.109205 & tier 1 & yes & Scopus, WoS \\
Kuang et al.~2023 & Fast and Robust Prediction of Multiphase Flow in Complex Fractured Reservoir Using a Fourier Neural Operator & Energies & 10.3390/en16093765 & tier 1 & yes & Scopus, WoS \\
Wen et al.~2022 & U-FNO---An enhanced Fourier neural operator-based deep-learning model for multiphase flow & Advances in Water Resources & 10.1016/j.advwatres.2022.104180 & tier 1 & yes & arXiv, Scopus, WoS \\
Wen et al.~2023 & Real-time high-resolution CO2 geological storage prediction using nested Fourier neural operators & Energy and Environmental Science & 10.1039/d2ee04204e & tier 1 & yes & arXiv, Scopus, WoS \\
Latrach et al.~2024 & A critical review of physics-informed machine learning applications in subsurface energy systems & Geoenergy Science and Engineering & 10.1016/j.geoen.2024.212938 & review & yes & arXiv, Scopus, WoS \\
Davoodi et al.~2026 & Emerging applications of physics-informed and physics-guided machine learning in geoenergy science: A review & Communications in Nonlinear Science and Numerical Simulation & 10.1016/j.cnsns.2025.109551 & review & yes & Scopus, WoS \\
Liu et al.~2025 & Pressure Transient Analysis in Geothermal Reservoirs Using Deep Learning Techniques & Society of Petroleum Engineers - ADIPEC 2025 & 10.2118/229207-ms & tier 2 & yes & OnePetro, Scopus \\
Mo et al.~2019 & Deep Convolutional Encoder-Decoder Networks for Uncertainty Quantification of Dynamic Multiphase Flow in Heterogeneous Media & Water Resources Research & 10.1029/2018wr023528 & tier 2 & yes & Scopus, WoS \\
Tang et al.~2020 & A deep-learning-based surrogate model for data assimilation in dynamic subsurface flow problems & JOURNAL OF COMPUTATIONAL PHYSICS & 10.1016/j.jcp.2020.109456 & tier 2 & yes & Scopus, WoS \\
Jin et al.~2020 & Deep-learning-based surrogate model for reservoir simulation with time-varying well controls & Journal of Petroleum Science and Engineering & 10.1016/j.petrol.2020.107273 & tier 2 & yes & Scopus, WoS \\
Nguyen et al.~2024 & Embed-to-Control-Based Deep-Learning Surrogate for Robust Nonlinearly Constrained Life-Cycle Production Optimization: A Realistic Deepwater Application & Proceedings - SPE Annual Technical Conference and Exhibition & 10.2118/220783-ms & tier 2 & yes & Scopus \\
McGreivy and Hakim 2024 & Weak baselines and reporting biases lead to overoptimism in machine learning for fluid-related partial differential equations & Nature Machine Intelligence & 10.1038/s42256-024-00897-5 & control (out of domain) & \textbf{no} (expected) & --- \\
\end{longtable}
\addtocounter{table}{-1}

\hypertarget{s7.-exclusion-reasons-at-title-and-abstract}{%
\subsection*{S7. Exclusion reasons at title and abstract}\label{s7.-exclusion-reasons-at-title-and-abstract}}
\addcontentsline{toc}{subsection}{S7. Exclusion reasons at title and abstract}

Each excluded record received one code: the first that applies, checked in the order below (codebook
version 2).

\begin{longtable}{@{}
  >{\raggedright\arraybackslash}p{(\columnwidth - 6\tabcolsep) * \real{0.0500}}
  >{\raggedright\arraybackslash}p{(\columnwidth - 6\tabcolsep) * \real{0.0500}}
  >{\raggedright\arraybackslash}p{(\columnwidth - 6\tabcolsep) * \real{0.3833}}
  >{\raggedright\arraybackslash}p{(\columnwidth - 6\tabcolsep) * \real{0.5167}}@{}}
\toprule\noalign{}
\begin{minipage}[b]{\linewidth}\raggedright
order
\end{minipage} & \begin{minipage}[b]{\linewidth}\raggedright
code
\end{minipage} & \begin{minipage}[b]{\linewidth}\raggedright
reason
\end{minipage} & \begin{minipage}[b]{\linewidth}\raggedright
typical examples
\end{minipage} \\
\midrule\noalign{}
\endhead
\bottomrule\noalign{}
\endlastfoot
1 & TA-E7 & outside the time window & published before 2019 \\
2 & TA-E6 & publication type & editorial, JPT ``Technology Focus'', erratum, correction, thesis, book chapter, abstract only, non-English \\
3 & TA-E4 & no AI / ML method & classical numerical or analytical work \\
4 & TA-E5 & AI without a governing PDE in the loop & production or decline forecasting from data alone; well-log, lithology or seismic interpretation; PVT correlations; supply-chain or economic models; ODE-only physics (decline, material balance, CRM) \\
5 & TA-E3 & drilling or standalone geomechanics & rate of penetration, mechanical specific energy, drill-string dynamics, wellbore stability without flow, rock fracture toughness, fault mechanics without flow \\
6 & TA-E1 & the physics is not flow in porous media & seismic or wave-equation inversion, electromagnetics, pipeline and wellbore flow, surface facilities, fluidised beds, water waves, atmospheric transport, volcano elasticity, epidemiology, dam ``reservoirs'', reservoir computing, batteries and fuel cells \\
7 & TA-E8 & pore-scale flow only & flow simulated inside the pore geometry, digital rock, pore-network or lattice-Boltzmann surrogates \\
8 & TA-E2 & porous-media flow in another application field & groundwater flow and contamination, soil science, geotechnical consolidation, biomedical porous media, filtration (even though the PDE is the same) \\
\end{longtable}
\addtocounter{table}{-1}

At full text, six further codes apply:

\begin{itemize}
\tightlist
\item
  FT-E1: no quantitative results for the learned model (version 2.7: a comparison that tests only a non-learned
  part of the workflow, or a stated but unmeasured speed-up, does not count);
\item
  FT-E2: the PDE is not actually in the loop;
\item
  FT-E3: full text not obtainable;
\item
  FT-E4: duplicate content;
\item
  FT-E5: a conference paper or preprint superseded by its journal version (rule A, S14: the kept version takes
  its place in the sample);
\item
  FT-E6: a generic method with no application field (codebook version 2.5): the full text shows no petroleum,
  CO\(_{2}\), H\(_{2}\) or geothermal application, only generic porous-media benchmarks.
\end{itemize}

\hypertarget{s8.-prisma-2020-and-prisma-s-checklists}{%
\subsection*{S8. PRISMA 2020 and PRISMA-S checklists}\label{s8.-prisma-2020-and-prisma-s-checklists}}
\addcontentsline{toc}{subsection}{S8. PRISMA 2020 and PRISMA-S checklists}

In \texttt{prisma\_checklists.md} (draft); the completed official forms are submitted as a separate file.

\hypertarget{s9.-coding-fields}{%
\subsection*{S9. Coding fields}\label{s9.-coding-fields}}
\addcontentsline{toc}{subsection}{S9. Coding fields}

Each included paper was coded on the 42 fields below (codebook Section 4). Several values in one field are separated by
``;''. In every field, ``unclear'' means the paper does not say and ``NA'' that the field does not apply; neither is
imputed. The rules for borderline cases are in codebook Section 4.1 (Q1--Q20).

\begin{longtable}{@{}
  >{\raggedright\arraybackslash}p{(\columnwidth - 6\tabcolsep) * \real{0.0656}}
  >{\raggedright\arraybackslash}p{(\columnwidth - 6\tabcolsep) * \real{0.3115}}
  >{\raggedright\arraybackslash}p{(\columnwidth - 6\tabcolsep) * \real{0.3115}}
  >{\raggedright\arraybackslash}p{(\columnwidth - 6\tabcolsep) * \real{0.3115}}@{}}
\toprule\noalign{}
\begin{minipage}[b]{\linewidth}\raggedright
group
\end{minipage} & \begin{minipage}[b]{\linewidth}\raggedright
field
\end{minipage} & \begin{minipage}[b]{\linewidth}\raggedright
values
\end{minipage} & \begin{minipage}[b]{\linewidth}\raggedright
meaning
\end{minipage} \\
\midrule\noalign{}
\endhead
\bottomrule\noalign{}
\endlastfoot
source & \texttt{venue\_type} & journal / SPE conference / other conference / preprint & of the version coded; SPE conference includes URTeC, IPTC, OTC and ARMA \\
problem & \texttt{field} & petroleum / CO2 / H2 / geothermal & the application, not the venue \\
& \texttt{problem\_class} & 6.1 / 6.2 / 6.3 & single-phase flow and well testing; multiphase flow; flow coupled with geomechanics (main text, Sections 3.1 and 5.1--5.3; the codes are those of the released audit table) \\
& \texttt{subclass} & well testing, rate-transient, single-phase reservoir flow, two-phase displacement, three-phase or compositional, CO2 plume, thermal, poroelastic consolidation, fracture propagation with flow, stress-sensitive flow, other & \\
& \texttt{pde\_type} & elliptic / parabolic / hyperbolic / mixed / coupled elliptic-parabolic & of the governing system \\
& \texttt{nonlinear}; \texttt{time\_dependent} & yes / no & \\
& \texttt{dimension} & 1D / 2D / 3D & of the solved problem; radial and axisymmetric problems count as 1D or 2D \\
& \texttt{singularities} & none / wells / fractures / shocks / other & \\
& \texttt{heterogeneity} & homogeneous / layered or zoned / random field / channelised / real field model & \\
& \texttt{task} & forward / inverse / both & \\
& \texttt{query\_regime} & single query / many query / both & single: one PDE solve per training run; many: a surrogate over inputs or parameters \\
method & \texttt{method\_family} & PINN / PINO / FNO / DeepONet / other neural operator / GNN / CNN surrogate / RNN surrogate / transformer / hybrid solver / other & the main method \\
& \texttt{method\_variant} & free text & e.g.~XPINN, U-FNO, TgNN \\
& \texttt{physics\_enforcement} & strong residual / weak or variational / integral / discrete residual (FV, FD) / hard constraint / none & \\
& \texttt{data\_use} & none / sparse observations / full simulation fields / both & the training data only \\
reference & \texttt{reference\_type} & analytical / semi-analytical / commercial simulator / research simulator / own code / field data / none & what the method is scored against \\
& \texttt{reference\_named} & free text & e.g.~Eclipse, CMG, MRST, OPM \\
& \texttt{reference\_verified} & yes / no & yes: a convergence study or a check against an independent solution is reported \\
baseline & \texttt{baseline\_type} & none / classical solver / ML only / classical and ML & a competing method whose accuracy and cost are compared \\
& \texttt{baseline\_classical} & free text & the classical baseline \\
& \texttt{equal\_accuracy} & yes / no / NA & cost compared at matched accuracy (\citet{mcgreivy2024weak}, rule 1) \\
& \texttt{equal\_runtime} & yes / no / NA & accuracy compared at matched cost \\
& \texttt{baseline\_efficient} & yes / no / NA & the classical baseline is a reasonably efficient solver for the problem (rule 2) \\
metrics & \texttt{m\_l2}, \texttt{m\_mape}, \texttt{m\_r2}, \texttt{m\_max}, \texttt{m\_derivative}, \texttt{m\_conservation} & yes / no & accuracy metrics reported; derivative: pressure-derivative or gradient error; conservation: a mass-balance check \\
& \texttt{m\_train\_time}, \texttt{m\_infer\_time}, \texttt{m\_memory}, \texttt{m\_energy} & yes / no & cost metrics reported \\
speed-up & \texttt{speedup\_claimed} & factor / no & the headline speed-up, converted to a factor (S16) \\
& \texttt{speedup\_includes\_training}; \texttt{speedup\_includes\_data} & yes / no / NA & whether the claim counts training and the generation of the training data \\
evaluation & \texttt{generalisation} & none / in-distribution held-out / out-of-distribution & the strongest test reported \\
& \texttt{uq} & none / ensemble / Bayesian / other & \\
availability & \texttt{code\_available}; \texttt{data\_available} & public / on request / no & \\
claim & \texttt{headline\_claim} & quotation & the main performance claim, one sentence verbatim (S11) \\
\end{longtable}
\addtocounter{table}{-1}

\hypertarget{s10.-full-text-exclusions}{%
\subsection*{S10. Full-text exclusions}\label{s10.-full-text-exclusions}}
\addcontentsline{toc}{subsection}{S10. Full-text exclusions}

Every paper of the full-text sample excluded at full text is listed with its reason code in
\texttt{S10\_fulltext\_exclusions.xlsx} (and \texttt{.csv}; generated by \texttt{review/tools/supplement.py}), with its title, venue,
DOI, source and, for duplicates and superseded versions, the record kept. Codes TA-E\ldots{} were applied at full text
when the full text showed a title / abstract reason (Table S7).

\begin{longtable}{@{}
  >{\raggedright\arraybackslash}p{(\columnwidth - 8\tabcolsep) * \real{0.0667}}
  >{\raggedright\arraybackslash}p{(\columnwidth - 8\tabcolsep) * \real{0.6000}}
  >{\raggedright\arraybackslash}p{(\columnwidth - 8\tabcolsep) * \real{0.0833}}
  >{\raggedright\arraybackslash}p{(\columnwidth - 8\tabcolsep) * \real{0.1833}}
  >{\raggedright\arraybackslash}p{(\columnwidth - 8\tabcolsep) * \real{0.0667}}@{}}
\toprule\noalign{}
\begin{minipage}[b]{\linewidth}\raggedright
code
\end{minipage} & \begin{minipage}[b]{\linewidth}\raggedright
reason
\end{minipage} & \begin{minipage}[b]{\linewidth}\raggedright
databases
\end{minipage} & \begin{minipage}[b]{\linewidth}\raggedright
citation searching
\end{minipage} & \begin{minipage}[b]{\linewidth}\raggedright
total
\end{minipage} \\
\midrule\noalign{}
\endhead
\bottomrule\noalign{}
\endlastfoot
FT-E6 & generic method; porous-media cases are benchmark problems only, no application field & 55 & 14 & 69 \\
TA-E5 & AI without a governing PDE in the loop (e.g.~forecasting from data alone) & 17 & 24 & 41 \\
FT-E2 & PDE not actually in the loop (physics only an input feature or a name) & 3 & 16 & 19 \\
TA-E2 & other application field & 14 & 3 & 17 \\
FT-E5 & superseded: a later or journal version is kept (linked\_record) & 7 & 5 & 12 \\
TA-E4 & no AI / ML method & 3 & 6 & 9 \\
FT-E1 & no quantitative results (no error number or comparison with a reference) for the learned component & 4 & 4 & 8 \\
TA-E8 & pore scale & 3 & 2 & 5 \\
TA-E1 & not porous-media flow & 2 & 2 & 4 \\
FT-E4 & duplicate content: the study is reported more fully elsewhere & 3 & 0 & 3 \\
TA-E3 & drilling or standalone geomechanics & 3 & 0 & 3 \\
TA-E6 & publication type (e.g.~report, thesis) or language & 1 & 2 & 3 \\
& \textbf{total} & 115 & 78 & \textbf{193} \\
\end{longtable}
\addtocounter{table}{-1}

\hypertarget{s11.-audit-table}{%
\subsection*{S11. Audit table}\label{s11.-audit-table}}
\addcontentsline{toc}{subsection}{S11. Audit table}

One row per included paper (394) with its bibliographic data, the source that found it, the 41 coded fields of
Table S9, whether the author checked it in the coding check (121 papers), and its headline claim:
\texttt{S11\_audit\_table.xlsx} (and \texttt{.csv}). The headline claim is one sentence quoted verbatim from the paper, checked word
for word against its full text; ``\ldots{}'' marks a sentence that continues and ``{[}\ldots{]}'' an omitted symbol, and mathematical
notation is written in line where the paper's text allows (R2 for R\(^{2}\), CO2 for CO\(_{2}\)). The coders' notes are not
released.

\hypertarget{s12.-protocol-codebook-and-version-log}{%
\subsection*{S12. Protocol, codebook and version log}\label{s12.-protocol-codebook-and-version-log}}
\addcontentsline{toc}{subsection}{S12. Protocol, codebook and version log}

The search protocol (\texttt{review/search\_protocol.md}, first version 12 October 2026) and the codebook
(\texttt{review/codebook.md}) with the screening rules, the coding fields, the coding rules for borderline cases (Q1--Q20)
and the version log of the eight revisions (versions 2 to 2.7; S17). Every dated version of both files is
included in the release, in place of a protocol registration (main text, Section 2).

\textbf{Table S12. Eligibility criteria} (moved from main text, Section 2.1; full rules and edge cases in the codebook).

\begin{longtable}{@{}
  >{\raggedright\arraybackslash}p{(\columnwidth - 4\tabcolsep) * \real{0.16}}
  >{\raggedright\arraybackslash}p{(\columnwidth - 4\tabcolsep) * \real{0.43}}
  >{\raggedright\arraybackslash}p{(\columnwidth - 4\tabcolsep) * \real{0.41}}@{}}
\toprule\noalign{}
criterion & included & excluded \\
\midrule\noalign{}
\endhead
\bottomrule\noalign{}
\endlastfoot
method & a neural network or another machine-learning model is part of the solution method: physics-informed
networks, neural operators, graph, convolutional and recurrent surrogates, hybrid solvers, and regression
surrogates fitted to simulator runs (response surfaces, polynomial chaos, kriging) & a coarse model or flow
network whose parameters are only calibrated to data \\
problem & the solution of, or a surrogate for, a PDE-governed flow problem in porous media at continuum (Darcy)
scale, or the inverse problem for its parameters & other physics, even in the subsurface (seismic and
electromagnetic inversion, pipeline and wellbore flow); pore-scale flow; drilling and standalone geomechanics \\
field & petroleum engineering, CO\(_{2}\) storage, H\(_{2}\) storage, geothermal energy & porous-media flow in
other fields (groundwater, geotechnics) \\
physics in the loop & the model is trained on simulations of the PDE, constrained by it (residual, weak, integral
or discrete form), or replaces a step of a PDE solver & a model fitted to field data alone, with no governing
equation (production forecasting from data, log and seismic interpretation, fluid-property correlations) \\
results & quantitative results for the learned model: an error number, or a plotted comparison with a reference
or data & a comparison that tests only a non-learned part of the workflow; a speed-up stated but not measured \\
publication & 2019 or later, in English; journal article, conference paper, or preprint without a peer-reviewed
version & editorials, errata, theses and book chapters \\
\end{longtable}
\addtocounter{table}{-1}

Every exclusion was given one reason code, in a fixed order (Table S7).


\hypertarget{s13.-search-details}{%
\subsection*{S13. Search details}\label{s13.-search-details}}
\addcontentsline{toc}{subsection}{S13. Search details}

The databases were searched on 13 November 2026 (main text, Section 2.2; records in Table S13):

\begin{itemize}
\tightlist
\item
  \textbf{Scopus} (Elsevier), advanced search in titles, abstracts and keywords;
\item
  \textbf{Web of Science Core Collection} (Clarivate), topic search, all ten editions of the institutional
  subscription, including the Conference Proceedings and the Emerging Sources Citation Indexes;
\item
  \textbf{OnePetro} (the SPE, URTeC, IPTC, OTC and ARMA literature), advanced search, journal articles and proceedings
  papers;
\item
  \textbf{arXiv}, abstract field, through its public API.
\end{itemize}

\textbf{Table S13. Searches and records} (moved from main text, Section 2.2).

\begin{longtable}{@{}lll@{}}
\toprule\noalign{}
source & queries & records \\
\midrule\noalign{}
\endhead
\bottomrule\noalign{}
\endlastfoot
Scopus & tier 1; tier 2 & 1260; 1509 \\
Web of Science Core Collection & tier 1; tier 2 & 905; 1071 \\
OnePetro & 6 tier-1 and 5 tier-2 queries & 863 \\
arXiv & 15 method terms (tier 1) & 263 \\
\textbf{total identified} & & \textbf{5871} \\
duplicates removed & & 2694 \\
\textbf{unique records screened} & & \textbf{3177} \\
\end{longtable}
\addtocounter{table}{-1}

\textbf{The search strings} combine three blocks (full strings in S5):

\begin{itemize}
\tightlist
\item
  a \textbf{method} block: physics-informed networks and machine learning, neural operators, DeepONet,
  theory-guided and physics-constrained networks;
\item
  a \textbf{domain} block: reservoirs, porous media, well and rate-transient testing, multiphase flow, poroelasticity,
  history matching, hydraulic fracturing, CO\(_{2}\) and H\(_{2}\) storage, geothermal energy;
\item
  a \textbf{task} block, used only with broad deep-learning terms: surrogate and proxy models, PDEs, reservoir and flow
  simulation.
\end{itemize}

The physics-informed and operator-learning terms are specific enough to be combined with the domain block alone
(tier 1). Broad deep-learning terms (graph, convolutional and recurrent networks, U-Net, encoder--decoder,
``deep learning'') also needed the task block, to keep out data-driven work without a PDE (tier 2). ``Reservoir
computing'' and ``reservoir operation'' were excluded in the strings.

\textbf{Database-specific choices:}

\begin{itemize}
\tightlist
\item
  \textbf{Limits:} publication year 2019 or later, English, and the document types of the eligibility criteria,
  applied in the query or by the database's refinement.
\item
  \textbf{OnePetro} cannot run long nested strings, and its basic search matches full texts. Each method term was
  therefore searched in titles, abstracts and keywords (exact phrase) with OnePetro's advanced search, without
  the domain block, since every OnePetro record is in the domain. The longest tier-2 query exceeded the search
  form's limit and was run as four sub-queries, one per method term, whose union is the same set.
\item
  \textbf{arXiv:} only the tier-1 terms were searched, since without subject filters the tier-2 terms are too broad.
\end{itemize}

\textbf{Pre-set rule for tier 2:} if, after duplicate removal, tier 2 added more than about 1500 records, its method
terms would be restricted to titles. It added 1302, so it was kept as run.

\textbf{Search validation:} 21 in-scope papers known beforehand were all retrieved (Table S6). They cover
physics-informed networks, neural operators and simulator surrogates from tiers 1 and 2, journal and SPE
conference papers, and two reviews.

\textbf{Development of the strings.} The search strings were written for this review; the method terms were collected
from earlier reviews of the field, and the strings were tested against the list of 21 known papers. No published
search filters were used, and the strategy was not peer reviewed by an information specialist.

\hypertarget{s14.-record-management-and-selection}{%
\subsection*{S14. Record management and selection}\label{s14.-record-management-and-selection}}
\addcontentsline{toc}{subsection}{S14. Record management and selection}

\textbf{Record management.} The exports were merged with a Python script:

\begin{itemize}
\tightlist
\item
  \textbf{Duplicates:} records were matched on DOI, then on the normalised title and year (within one year). An arXiv
  preprint and its published version were matched by title up to three years apart. Of each group, the
  published record was kept rather than the preprint, then the one with the longest abstract, with the union of
  the group's sources.
\item
  \textbf{Conference/journal pairs:} a conference paper and its later journal version have different DOIs and often
  different titles, so they were not merged automatically. They were linked at full text, and the conference
  paper was excluded as superseded (FT-E5).
\end{itemize}

Of the 3177 unique records, 1979 were journal articles, 936 conference papers, 141 preprints and 114 reviews;
5 had no abstract.

\textbf{Reviewers.} Screening and coding had two human reviewers (the first and second authors). The second author made
a first pass on every record against the written criteria (the codebook), with a decision, a reason code and a
one-line justification. The first author made every final decision. Agreement between the two was measured where
the authors decided blind. Table S14 summarises the stages and checks.

\textbf{Calibration.} Before screening, both screened two pilot samples independently (50 and 30 records).

\begin{itemize}
\tightlist
\item
  \textbf{First pilot:} low agreement (κ = 0.26), almost entirely over scope. The criteria were sharpened (codebook
  version 2): the excluded physics, scale and fields, a reason code for pore-scale work, and a fixed order of
  the reason codes.
\item
  \textbf{Second pilot:} κ = −0.04, showing two remaining readings of the scope. Both were resolved: a
  physics-informed method on another problem is out of scope, and a plain surrogate trained on simulations of a
  porous-media flow PDE is in.
\item
  \textbf{Before the blind sample:} edge cases were written down without changing the scope (version 2.2), for
  reinforcement learning, ML inside a simulator, generic methods with no stated field, and physics-constrained
  forecasting.
\end{itemize}

\textbf{Title and abstract.}

\begin{itemize}
\tightlist
\item
  \textbf{Blind sample:} after the first pass, a random 10 \% of the records were screened without
  seeing the first-round decisions: 309 records, stratified by the first-round decision (seed 2026), with the 80
  pilot records left out. Agreement on include versus exclude (with ``maybe'' and ``review'' counted as include) was
  89.3 \%, Cohen's κ = 0.78 (before resolution). Of the 33 disagreements, 22 were excluded in the first round and
  kept by the first author, and 11 the reverse. The first author decided all 33: 21 went to full text and 12 were excluded.
\item
  \textbf{Systematic errors} found in the disagreements were corrected across all records before the first author's check:

  \begin{itemize}
  \tightlist
  \item
    generic physics-informed or operator-learning papers with a Darcy-flow example that had been excluded as
    out of scope (149 such exclusions re-read, 96 changed to ``maybe'');
  \item
    journal synopses that had been excluded by publication type (19 re-read on content).
  \end{itemize}

  A third re-reading targeted exclusions for ``no governing PDE'' whose abstract mentions simulation (130 records;
  4 changed by the first author).
\item
  \textbf{Author's check:} the first author then checked every remaining decision (2788 records), reading the title and
  abstract of every include, ``maybe'' and review, and the titles of every exclusion, grouped by reason code. The
  author changed 22 decisions: 18 exclusions became includes or ``maybe'', and 4 ``maybe'' became exclusions.
\item
  \textbf{Result:} 1788 records were excluded (reasons in Table S7) and 55 were reviews, which were used only for
  citation searching. 1334 went to full text: 790 includes and 544 uncertain (``maybe'').
\end{itemize}

\textbf{Full-text sample.} Full-text screening and coding were done on a stratified random sample of 400 of the 1334
records:

\begin{itemize}
\tightlist
\item
  the strata were year group (2019--2021, then each year to 2025, then 2026 and later) crossed with document type (article,
  conference paper, preprint or review), with proportional allocation (seed 2026);
\item
  the sample was drawn from all 1334 before further full texts were sought, so access played no part in
  selection;
\item
  the sample is self-weighting, so shares are estimated without weights; every audit share is reported with its
  95 \% confidence interval (main text, Section 2.3);
\item
  \textbf{replacement versions (rule A):} when a sampled record was excluded as a duplicate of, or superseded by, a
  version that had not been drawn (FT-E4, FT-E5), the kept version took its place in the sample. Otherwise every
  such pair would drop the paper from the sample, although it was eligible. This added 8 records (5 from the
  databases, 3 from citation searching and other sources; main text, Figure 1).
\end{itemize}

\textbf{Full-text retrieval.}

\begin{itemize}
\tightlist
\item
  \textbf{Sought:} full texts were sought for all 400 sampled records. 169 came from open-access copies (OpenAlex,
  arXiv, Semantic Scholar and publisher pages) and 206 through the University of Alberta Library.
\item
  \textbf{Not retrieved:} 25 (6 \%), 24 for lack of institutional access (interlibrary loan was not attempted) and one
  whose preprint record could not be resolved.
\item
  \textbf{Bias:} every journal article was retrieved. The missing records are conference papers, 19 of them from EAGE
  conferences (19 of the 22 sampled EAGE and ECMOR papers), so EAGE conference papers are under-represented in
  the audit.
\end{itemize}

\textbf{Full-text screening.}

\begin{itemize}
\tightlist
\item
  \textbf{First pass and check:} each retrieved paper was read and given a decision with a reason code
  (Table S7, codes FT-E1 to FT-E6). The first author checked all 375 decisions against the papers.
\item
  \textbf{Rules added:} the check produced codebook version 2.5, with full-text rules for generic methods with no
  application field (a new code, FT-E6), pore-scale models inside a continuum simulation, shallow geothermal
  systems, learned reduced operators, and the line between ``no governing PDE'' and ``PDE only as an input''.
\item
  \textbf{Agreement:} against the original first pass, 5 of the 375 decisions changed (98.7 \%, κ = 0.97).
  This is not an independent measure, since the first author saw the decisions.
\item
  \textbf{Later changes:} three database papers were excluded after the check, when the first author read them in full
  during coding: one trained on field data only (TA-E5), one extended abstract (TA-E6) and one generic benchmark
  (FT-E6). They are logged with their reasons (\texttt{check/ft\_changes\_after\_check.csv}).
\item
  \textbf{Result (database records):} of 405 sampled records (400 drawn and 5 added by rule A), 25 were not
  retrieved, 380 were assessed, 265 were included and 115 excluded. The largest exclusion group was generic
  methods whose only porous-media cases are benchmark problems (FT-E6, 55 papers).
\end{itemize}

\textbf{Table S14. Selection stages, decisions and checks.}

\begin{longtable}{@{}
  >{\raggedright\arraybackslash}p{(\columnwidth - 8\tabcolsep) * \real{0.1695}}
  >{\raggedright\arraybackslash}p{(\columnwidth - 8\tabcolsep) * \real{0.1017}}
  >{\raggedright\arraybackslash}p{(\columnwidth - 8\tabcolsep) * \real{0.0508}}
  >{\raggedright\arraybackslash}p{(\columnwidth - 8\tabcolsep) * \real{0.3390}}
  >{\raggedright\arraybackslash}p{(\columnwidth - 8\tabcolsep) * \real{0.3390}}@{}}
\toprule\noalign{}
stage & records & first pass & author & agreement \\
\midrule\noalign{}
\endhead
\bottomrule\noalign{}
\endlastfoot
pilot & 50 + 30 & second author & first-author blind, then resolved & κ = 0.26; −0.04 \\
title / abstract, blind sample & 309 & second author & first-author blind & 89.3 \%, κ = 0.78 \\
title / abstract, the rest & 2788 & second author & checked every decision & 22 changed \\
full-text sample, databases & 405 (380 retrieved) & second author & checked every decision & 98.7 \%, κ = 0.97 (not blind) \\
snowball, title / abstract & 4446 + 3106 & second author & every include / maybe / review; 20 \% of exclusions & 97.0 \% and 98.1 \% (not blind); 1.8 \% and 0.4 \% of exclusions wrong \\
snowball, full text & 215 (207 retrieved) & second author & checked every decision & 95.9 \%, 7 of 8, 59 of 59 (not blind) \\
coding & 394 included & second author & 20 \% random per batch, recoded fields rechecked, quoted values & 86.5--100 \% per audit field \\
\end{longtable}
\addtocounter{table}{-1}

\hypertarget{s15.-citation-searching}{%
\subsection*{S15. Citation searching}\label{s15.-citation-searching}}
\addcontentsline{toc}{subsection}{S15. Citation searching}

One round of backward and forward citation searching (snowballing) was done, as planned:

\begin{itemize}
\tightlist
\item
  \textbf{Seeds:} the 264 included papers of the full-text sample and the 55 reviews.
\item
  \textbf{Backward:} the works cited by every seed.
\item
  \textbf{Forward:} the works citing each included paper.
\end{itemize}

\textbf{Sources.}

\begin{itemize}
\tightlist
\item
  \textbf{Semantic Scholar} (Graph API, 20 November 2026) found 308 of the 319 seeds. It gave 7107 unique candidate
  works. Of these, 214 were the seeds themselves, 731 were already among the screened records, 35 were duplicates
  within the round, and 1677 were published before 2019.
\item
  \textbf{OpenAlex} supplied the backward references, because Semantic Scholar returned no reference list for 195 of
  the 308 seeds. It found 315 of the 319 seeds, which cite 11106 works (metadata returned for 10853). Of these, 3107
  were new and published in 2019 or later. Missing abstracts were taken from Semantic Scholar where available; 712
  records were screened on title and metadata alone.
\item
  \textbf{Merge:} after the same duplicate rules as the database records, and one repository copy removed by hand,
  4446 + 3106 = 7552 new records were added (source ``snowball'').
\end{itemize}

\textbf{Screening of the snowball records.} The first pass was made on every record with the same codebook,
with no keyword prefilter. The two sources were screened and checked as two batches.

\begin{itemize}
\tightlist
\item
  \textbf{Author's check:} the first author checked every include, ``maybe'' and review, and a random 20 \% of the exclusions
  (stratified by reason code, seed 2026):

  \begin{itemize}
  \tightlist
  \item
    Semantic Scholar batch: 583 non-exclusions and 772 of 3863 exclusions; 41 of these 1355 decisions changed
    (agreement 97.0 \%, not independent);
  \item
    OpenAlex batch: 254 non-exclusions and 569 of 2852 exclusions; 16 of these 823 decisions changed (98.1 \%).
  \end{itemize}
\item
  \textbf{Exclusions not checked:} in the random checks, 14 of 772 exclusions were wrong in the first batch (1.8 \%,
  95 \% CI 1.1--3.0 \%) and 2 of 569 in the second (0.4 \%, 0.1--1.3 \%). Applied to the unchecked exclusions (3091 and
  2283), this predicts about 56 and 8 lost records.
\item
  \textbf{Second looks:} each batch's errors pointed to a pattern, and the unchecked exclusions that fit it were
  re-read; the first author checked every change.

  \begin{itemize}
  \tightlist
  \item
    First batch: generic operator-learning papers whose Darcy benchmark the abstract does not name, and models
    trained on simulator output that were read as data-only. The rules for the second pattern were written down
    (codebook version 2.6). The 83 unchecked exclusions whose abstract names both a
    simulation and an ML method were re-read and revised 15; the first author returned one to exclusion and moved one include to
    ``maybe''.
  \item
    OpenAlex batch: machine-learning well-test interpreters trained on curves from analytical well-test models,
    read as data-only. The unchecked exclusions were re-read on well testing and pressure-transient
    analysis and revised 12 (6 to include, 6 to ``maybe''); the first author moved one ``maybe'' to include.
  \end{itemize}
\item
  \textbf{Result:} first batch 281 includes, 254 ``maybe'', 49 reviews and 3862 exclusions; OpenAlex batch 116 includes,
  136 ``maybe'', 4 reviews and 2850 exclusions.
\end{itemize}

\textbf{Full-text stage of the snowball records.} The 535 + 252 records passing title and abstract screening entered the
full-text stage with the original sampling probability, 400 / 1334 = 0.30, each with an independent draw seeded by
its record identifier, so the full-text sample stays self-weighting. 149 + 63 were drawn, and rule A added 3
(main text, Figure 1).

\begin{itemize}
\tightlist
\item
  \textbf{Retrieval:} 8 were not retrieved (5 EAGE and ECMOR papers on EarthDoc, 3 OnePetro papers). One OpenAlex record
  proved to be in Russian and was excluded as TA-E6 without a full text.
\item
  \textbf{First pass and check:} the first author checked every full-text decision.

  \begin{itemize}
  \tightlist
  \item
    First batch: 139 of 145 agreed (95.9 \%, not independent). The six changes include three
    preprints whose journal versions were then added by rule A.
  \item
    Rule A replacements: 7 of 8 agreed. The change concerns a first-batch paper whose correct full text had to be
    re-obtained (the first copy was a slide deck): its only comparison with a reference tests a non-learned model,
    which became the version 2.7 FT-E1 rule.
  \item
    OpenAlex batch: the first author agreed with all 59.
  \item
    One more paper was excluded later, during coding, under the same rule: its learned model is taken from the
    authors' earlier work, with no new accuracy test.
  \end{itemize}
\item
  \textbf{Result:} of 215 sampled records, 8 were not retrieved, 207 were assessed, 129 were included and 78 excluded,
  most often because no governing PDE was in the loop (TA-E5, 24) or the PDE entered only through a data misfit
  (FT-E2, 16).
\end{itemize}

\hypertarget{s16.-coding-rules-checks-and-statistics}{%
\subsection*{S16. Coding rules, checks and statistics}\label{s16.-coding-rules-checks-and-statistics}}
\addcontentsline{toc}{subsection}{S16. Coding rules, checks and statistics}

\textbf{Data items.} Each included paper was coded on 42 fields (codebook Section 4; Table S9):

\begin{itemize}
\tightlist
\item
  the field, the problem class and subclass, and the PDE type, nonlinearity, dimension, singularities and
  heterogeneity;
\item
  the task (forward or inverse) and the query regime (one solve per training run, or a surrogate over many);
\item
  the method family and variant, how the physics enters, and what data are used for training;
\item
  the reference solution, which code produced it, and whether it was verified;
\item
  the baseline and whether the comparison was at equal accuracy or at equal runtime, and whether the classical
  baseline was an efficient solver for the problem \citep{mcgreivy2024weak};
\item
  the metrics, including derivative and conservation errors;
\item
  the training and inference costs, and whether claimed speed-ups include training and data generation;
\item
  generalisation, uncertainty, and code and data availability, and the paper's headline claim, quoted.
\end{itemize}

\textbf{Coding rules.} A pilot of 12 papers and the first round of coding raised 20 questions on borderline cases. The
author's answers were written into the codebook as rules (version 2.7, Section 4.1) before the coding check. The rules
that matter most for the audit:

\begin{itemize}
\tightlist
\item
  a speed-up against the reference simulator counts as a classical baseline, coded as not at matched accuracy or
  runtime, with the baseline's efficiency unclear unless the paper argues it;
\item
  where a paper gives run times, their ratio is the speed-up, whatever its wording; ``orders of magnitude'' without
  times is coded as 100; savings counted in simulator calls, and speed-ups against other learned models, are not
  speed-ups;
\item
  the reference type is that of a simulator named anywhere in the paper, including the acknowledgements, and
  ``unclear'' when none is named;
\item
  a test on later times, new wells or new configurations is out-of-distribution;
\item
  training data are what the model is trained on; observations used only at inference (in MCMC, ensemble
  smoothers or guided sampling) do not count;
\item
  uncertainty quantification needs an uncertainty estimate that is reported; a learned prior used for one
  inversion is not one.
\end{itemize}

\textbf{Coding and its check.}

\begin{itemize}
\tightlist
\item
  \textbf{Coding:} every included paper was coded from its full text.
\item
  \textbf{Random check:} in each batch (database records, snowball records, rule A replacements, OpenAlex records),
  the first author checked every field of a random 20 \% of the coded papers (stratified by field and venue type;
  seed 2026) against the paper: 74 papers in all.
\item
  \textbf{Targeted check:} the first author also checked every value that this review quotes for a named paper.
\item
  \textbf{Verification rate} (the checker saw the original codes, so this is not independent agreement): per audit field (codebook Section 5; 16 fields), the share of checked papers whose value the first author left
  unchanged was 86.5--100 \% (pooled over the 74 papers); 6.1 \% of the audit-field cells were changed. The lowest
  were the reference type (86.5 \%), the speed-up and the comparison at equal runtime (both 90.5 \%).
\item
  \textbf{Fields below 90 \%:} in a batch, a field below 90 \% had its rule clarified, was re-coded in every unchecked
  paper of the batch and was re-checked on a fresh 10 \% sample:

  \begin{itemize}
  \tightlist
  \item
    database batch (50 papers): reference type (84 \%) and speed-up (88 \%); recheck of 25 papers, 100 \%;
  \item
    snowball batch (17 papers): uncertainty quantification (82 \%); recheck 8 of 9, so a second recode and recheck,
    9 of 9;
  \item
    OpenAlex batch (6 papers): five fields at 83 \%, each from a single change; recheck 3 of 3.
  \end{itemize}
\item
  \textbf{In all,} 121 of the 394 coded papers (30.7 \%) were checked by the first author in full or in the recoded fields.
\end{itemize}

\textbf{Studies discussed by name.} All 394 studies enter the statistics; those discussed by name in the main text
(102 studies) were chosen by a fixed rule, so that the examples are not hand-picked:

\begin{itemize}
\tightlist
\item
  in each subclass and method group, the most-cited study, or the two most-cited where the group has five or more
  studies; and the earliest study of each method in each problem class;
\item
  on each leaf of the taxonomy (main text, Figure 3), the two most-cited studies;
\item
  in each problem class, the two most-cited studies of inverse problems;
\item
  every study that meets one of the rare practices of the audit (a comparison at equal accuracy or runtime, an
  efficient baseline, a speed-up that counts training and data), and the three most-cited studies that verify their
  reference or release code and data;
\item
  the 20 most-cited studies overall.
\end{itemize}

Citation counts are from OpenAlex on 30 November 2026. Every value quoted for these studies was checked against the
paper.

\textbf{Statistics.} Audit shares are proportions of the coded papers. Since the full-text sample is self-weighting,
each share estimates the share in the eligible literature directly. 95 \% confidence intervals are Wilson score
intervals with a finite-population correction for sampling 620 of the 2122 records that passed title and abstract screening (f = 0.292). Shares
within subgroups (problem class, method family) are descriptive and use the same correction.

\hypertarget{s17.-deviations-from-the-protocol}{%
\subsection*{S17. Deviations from the protocol}\label{s17.-deviations-from-the-protocol}}
\addcontentsline{toc}{subsection}{S17. Deviations from the protocol}

\begin{itemize}
\tightlist
\item
  \textbf{Second screener:} independent agreement between the first and second authors was measured on a blind 10 \%
  sample (S14), and the first author checked every decision on the database records.
\item
  \textbf{Full-text sample:} the protocol planned full-text screening and coding of every record passing title /
  abstract screening. With 1334 such records, most behind paywalls, the full-text stage was instead done on a
  stratified random sample of 400 (S14), and snowball records entered it with the same probability (S15). The
  audit's results are therefore estimates of shares in the eligible literature, with sampling error stated as
  confidence intervals, rather than counts over a census. Rule A (S14) was added during the full-text stage.
\item
  \textbf{Full texts not retrieved:} the protocol planned interlibrary loan for papers without library access. It
  was not attempted; the 33 papers concerned (24 of them EAGE and ECMOR papers on EarthDoc, to which the
  university library does not subscribe) are reported as not retrieved (main text, Figure 1).
\item
  \textbf{Snowball exclusions:} the protocol had the first author check every decision. For the 6715 snowball exclusions,
  the first author checked a random 20 \% of each batch, which measured the error rate, and targeted re-readings followed
  for the error patterns found (S15). About 50 wrongly excluded snowball records may remain (about 56 − 14
  corrected in the first batch, about 8 in the second); at the sampling rate of 0.30, about 15 of them would have
  reached the full-text sample.
\item
  \textbf{Coding check:} the protocol planned a check of every coded paper by the first author. With 394 papers included,
  the first author instead checked a random 20 \% sample of each batch plus every value quoted for a named paper, with a
  per-field agreement threshold (S16).
\item
  \textbf{OnePetro:} the protocol planned basic searches. Advanced field-restricted searches were used instead, to
  match the title-abstract-keyword scope of the other databases (S13).
\item
  \textbf{Codebook revisions:} the codebook was revised eight times (versions 2 to 2.7). Version 2 (after the first
  pilot) stated the excluded physics, scale and fields, added a reason code for pore-scale work, excluded
  out-of-scope reviews and fixed the order of the reason codes. Later versions add edge-case rules (generic
  methods with no field, calibrated flow networks, simulator-trained models, regression surrogates, version
  duplicates, the FT-E1 rule for the learned component), the coding rules of S16, or change the check design.
  None widens or narrows the scope. Each is dated and explained in the version log (S12).
\end{itemize}

In summary: the first author made or checked every inclusion and exclusion decision on the database records;
on the snowball records, the first author checked every inclusion, every full-text decision and a random 20 \% of
the title / abstract exclusions; and coded values were checked on a random 20 \% sample of each batch, with
rechecks of recoded fields, and wherever they are quoted for a named paper.

\hypertarget{s18.-sensitivity-analyses}{%
\subsection*{S18. Sensitivity analyses}\label{s18.-sensitivity-analyses}}
\addcontentsline{toc}{subsection}{S18. Sensitivity analyses}

The main shares change by a few points at most under the analyses planned in the protocol
(\texttt{review/audit\_tables.md}):

\begin{itemize}
\tightlist
\item
  \textbf{without the 43 borderline papers} (inclusion or coding flagged for the first author's decision): no classical
  baseline 54.7 \%, verified reference 8.0 \%, speed-up claimed 34.5 \%;
\item
  \textbf{bounds for papers that may be missing} (the 33 full texts not retrieved and about 15 wrongly excluded
  snowball records that would have reached the sample, about 32 papers at the inclusion rate of 0.67), counting
  them all without and all with each property: no classical baseline 52.1--59.6 \%, verified reference 7.5--15.0 \%,
  code and data public 5.4--12.9 \%;
\item
  \textbf{by period} (2019--2022 against 2023 onwards): fewer papers lack a classical baseline after 2022 (66.4 \% and
  52.3 \%), and more claim a speed-up (20.4 \% and 36.7 \%) and report the training time (18.6 \% and 33.8 \%);
\item
  \textbf{by source:} papers found by citation searching report less than the database papers. They lack a classical
  baseline more often (63.6 \% and 52.8 \%), verify the reference less often (3.1 \% and 10.6 \%), and report the
  training time less often (17.8 \% and 35.1 \%). The two groups were coded with the same rules, and their coding
  checks gave similar agreement (S16); the cause of the difference is not established. The direction of every
  finding is the same in both groups.
\end{itemize}

\bibliographystyle{elsarticle-num}
\bibliography{pde_bib}